%% file: paper_ecc20.tex
\documentclass[%
aps,
prd,
amssymb,
amsmath,
amsfonts,
eqsecnum,
showpacs,
nofootinbib,
floatfix,
twocolumn,
twoside,
a4paper,
superscriptaddress,
longbibliography
]{revtex4-2}

\input{UsePackages}
\usepackage{graphicx}
\usepackage{dcolumn}
\usepackage{bm}
\usepackage{tabularx}
\usepackage{multirow}
\usepackage{capt-of}
\usepackage{color}
\usepackage{url}
\usepackage[utf8]{inputenc}
\usepackage{placeins}

\usepackage[normalem]{ulem}

\usepackage{graphicx}
\usepackage{booktabs}
\usepackage{adjustbox}
\usepackage{amsmath}

\usepackage{natbib}

\usepackage[nolist,nohyperlinks]{acronym}
\usepackage{xspace}
\usepackage[colorlinks]{hyperref}

\usepackage[caption=false]{subfig}

\usepackage{float}
\usepackage{orcidlink}

\DeclareMathAlphabet{\mathbfsf}{\encodingdefault}{\sfdefault}{bx}{sl}

\newcommand{\be}{\begin{equation}}
\newcommand{\ee}{\end{equation}}
\newcommand{\bea}{\begin{eqnarray}}
\newcommand{\eea}{\end{eqnarray}}

\definecolor{dodgerblue}{HTML}{1E90FF}
\definecolor{viennared}{HTML}{DA0A14}
\definecolor{ctorange}{HTML}{FF6C0C}
\definecolor{granadagreen}{HTML}{078931}
\definecolor{wales}{HTML}{ff0038}
\definecolor{valenciacfred}{HTML}{ee3524}
\definecolor{barcelonafcgold}{HTML}{edbb00}
\definecolor{jam}{HTML}{A50B5E}
\definecolor{austriawien}{HTML}{441678}

\AtBeginDocument{%
  \hypersetup{
    citecolor=dodgerblue,
    linkcolor=dodgerblue,   
    urlcolor=dodgerblue}}

\def\nr#1{numerical relativity
 (NR)#1\gdef\nr{NR}}
\def\bh#1{black-hole
 (BH)#1\gdef\bh{BH}}
\def\bbh#1{binary black hole#1
 (BBH#1)\gdef\bbh{BBH}}
\def\pn#1{post-Newtonian (PN)#1\gdef\pn{PN}}
\def\imr#1{inspiral-merger--ringdown (IMR)#1\gdef\imr{IMR}}
\def\eob#1{effective-one-body
 (EOB)#1\gdef\eob{EOB}}
\def\td#1{time domain (TD)#1\gdef\td{TD}}
\def\fd#1{frequency-domain (FD)#1\gdef\fd{FD}}

\newcommand{\UIB}{Departament de F\'isica, Universitat de les Illes Balears, IAC3 -- IEEC, Crta. Valldemossa km 7.5, E-07122 Palma, Spain}

\newcommand{\ICE}
{Institut de Ci\`encies de l'Espai (ICE, CSIC), Campus UAB, Carrer de Can Magrans s/n, 08193 Cerdanyola del Vall\`es, Spain}

\allowdisplaybreaks[1]

\begin{document}

\title[ML]
{Eccentric memories: a waveform model for the $(\ell=2,m=0)$ mode of eccentric binary black holes
}
\author{Maria Rosselló-Sastre\,\orcidlink{0000-0002-3341-3480}}
\affiliation{\UIB}

\author{Antoni Ramos-Buades\,\orcidlink{0000-0002-6874-7421}}
\affiliation{\UIB}

\author{Sascha Husa\,\orcidlink{0000-0002-0445-1971}}
\affiliation{\ICE}
\affiliation{\UIB}

\date{\today}

\begin{abstract}

We present {\tt IMRPhenomTEHM\_20}, a phenomenological model for the $(\ell=2,m=0)$ spin-weighted spherical harmonic mode of the gravitational wave signal from eccentric binary black holes with nonprecessing spins, including both its quasinormal-mode ringdown and the displacement (or DC) memory. It extends the eccentric time domain model {\tt IMRPhenomTEHM}, with the $(\ell,|m|)=\{(2,2),(2,1),(3,3),(4,4),(5,5)\}$ multipoles, and we present optimized implementations, with time domain multibanding in all multipoles, of both {\tt IMRPhenomTEHM} and its quasicircular counterpart {\tt IMRPhenomTHM}. We add the instantaneous, tail and oscillatory memory eccentric post-Newtonian corrections to the $(2,0)$ mode of {\tt IMRPhenomTHM\_20}, calibrated to quasi-circular numerical relativity simulations, and compute the DC memory from the eccentric modes through the Bondi--Metzner--Sachs balance laws. Against 186 public numerical relativity simulations from the Simulating eXtreme Spacetimes catalog with initial eccentricities up to $\sim0.8$, its median $(2,0)$ mode mismatches are below $0.5\%$ for $20$--$200\,M_\odot$, and the $(2,0)$ mode adds at most $\sim20\%$ to the cost of the optimized waveform. We perform Bayesian parameter estimation on zero-noise injections of model and numerical relativity waveforms to assess the accuracy and impact of the $(2,0)$ mode on eccentric signals. We also analyze three GWTC-4.0 eccentric candidates, GW230712\_090405, GW231123\_135430 and GW231224\_024321, and find no evidence for the $(2,0)$ mode, nor decisive evidence for eccentricity. Its accuracy and efficiency make {\tt IMRPhenomTEHM\_20} suited to large-catalog analyses and to searches for memory in eccentric binaries.

\end{abstract}


\maketitle

\section{Introduction}
\label{sec:Introduction}

During the fourth observing run 
of the LIGO-Virgo-KAGRA (LVK) Collaboration \cite{Aasi_2015,Acernese_2015,kagra_2021}, several gravitational wave (GW) events were detected with particularly high signal-to-noise ratios (SNRs) \cite{LIGOScientific:2025hdt,LIGOScientific:2025zdk,LIGOScientific:2025slb,ligo_scientific_collaboration_and_virgo_2025_17014085,LIGO:2024kkz}, notably GW250114\_082203 \cite{LIGOScientific:2025rid}, the highest SNR event detected so far by LVK observatories. 
Such loud signals probe the waveform with much greater precision, making the data increasingly sensitive to physical effects that lie beyond the leading quasi-circular (QC), dominant mode description typically used in simplified models. As a result, even relatively small inaccuracies or missing physical contributions in waveform models can become detectable and may lead to systematic biases in parameter estimation (PE). This trend will become even more pronounced as detector sensitivities continue to improve and next generation observatories, such as Einstein Telescope~\cite{Abac:2025saz} and Cosmic Explorer~\cite{CE}, or the space-based detector, LISA~\cite{LISA:2024hlh}, come online. 
The ability of waveform models to faithfully capture subdominant physical effects will play an increasingly important role. Accurate and physically complete multipolar 
waveform models are therefore essential not only to avoid biases in PE but also to fully exploit the rich information content of GW signals for astrophysical inference~\cite{LIGOScientific:2025pvj} and precision tests of general relativity (GR)~\cite{LIGOScientific:2026qni,LIGOScientific:2026fcf,LIGOScientific:2026wpt}. 

Although the majority of compact binaries are expected to have circularized by the time their GWs enter the sensitive band of current detectors~\cite{Peters:1963ux,Peters:1964zz}, 
a nonnegligible subset of sources, such as those formed through dynamical interactions in dense stellar environments~\cite{Samsing:2017xmd,Rodriguez:2017pec,Samsing:2020tda} or through hierarchical triples~\cite{Antonini:2017ash}, can retain measurable orbital eccentricity~\cite{Zevin:2021rtf}. 
Eccentricity modulates both the phasing and amplitude of the signal and can leave characteristic signatures throughout the coalescence. Neglecting eccentricity therefore risks systematic errors in inferred source properties~\cite{Favata:2013rwa, Ramos-Buades:2019uvh, OShea:2021faf, Divyajyoti:2023rht} and in inferences about formation channels~\cite{Zevin:2021rtf, Romero-Shaw:2021ual,Romero-Shaw:2019itr,Romero-Shaw:2020thy,Romero-Shaw:2022xko}, and can even mimic deviations from GR~\cite{Saini:2022igm, Bhat:2022amc, Narayan:2023vhm}. 
These considerations have motivated recent efforts to extend 
QC waveform models to include eccentric dynamics \cite{Gamboa:2024hli, Nagar:2024dzj, Paul:2024ujx, Planas:2025feq, Ramos-Buades:2026kbq, Morras:2025nlp, Nee:2025nmh,Maurya:2025shc}. Several recent studies have reported evidence for nonzero orbital eccentricity in candidate events from the LVK catalogs \cite{Romero-Shaw:2019itr,Romero-Shaw:2020thy,Romero-Shaw:2022xko,Gupte:2024jfe,Morras:2025xfu,Planas:2025jny,Planas:2025plq,Jan:2025fps,Kacanja:2025kpr,Xu:2025ajj,Maurya:2026wly}, highlighting the importance of waveform models capable of accurately capturing eccentric dynamics when analyzing present and future GW observations.

In this work, we develop a waveform model for the $(\ell=2,m=0)$ 
spin-weighted spherical harmonic mode from the coalescence of aligned-spin binary black holes (BBHs) in eccentric orbits. In the QC case, this mode consists of 
the sum of two physically distinct pieces: an oscillatory ringdown component and a secular, nonoscillatory component known as the displacement or ``DC'' (direct-current) memory. 
The DC memory is a permanent offset in the GW strain, predicted by GR, which builds up gradually during the inspiral, grows rapidly at merger and persists after the wave has passed,
\begin{equation}
    \Delta h^{\rm mem}_{+,\times}=\lim_{t\rightarrow +\infty}h_{+,\times}(t)-\lim_{t\rightarrow -\infty}h_{+,\times}(t)\neq0.
\end{equation}
It is sourced by the energy carried away by the GWs themselves (the Christodoulou or nonlinear memory~\cite{Christodoulou:1991cr,Blanchet:1992br,Thorne:1992sdb}). 
When decomposing the GW strain onto a basis of spin-weighted spherical harmonics, its main contribution is contained in the $(2,0)$ mode~\cite{Favata:2008yd,Favata:2009ii,Favata:2010zu,Mitman:2024uss}. 
Therefore, the presence of this effect is more relevant for edge-on oriented systems, for which this mode is enhanced. We denote its contribution to the $(2,0)$ mode by $h^{\rm DC}_{20}$, and its final value by $h^{\rm DC}_{20,\infty}$. Accurately modeling both contributions of this mode provides avenues to improve PE \cite{Xu:2024ybt, Rossello-Sastre:2025gtq} and opens prospects for the eventual detection of memory effects, especially as detector networks and sensitivities advance \cite{Lasky:2016knh,Boersma:2020gxx,Grant:2022bla,Chen:2024ieh,Favata:2009ii,Favata:2010zu,Cogez:2026frh,Zosso:2026czc,Inchauspe:2024ibs}. 
Several waveform models now include the $(2,0)$ mode or its DC memory contribution. Refs.~\cite{Favata:2009ii,Favata:2010zu} describe the memory accumulated over the full coalescence by matching the post-Newtonian (PN) inspiral memory to a quasinormal-mode ringdown, and Ref.~\cite{Cao_2016} builds an inspiral--merger--ringdown model of the $(2,0)$ mode, including both the memory and the oscillatory ringdown, for equal-mass, aligned-spin binaries. Refs.~\cite{Elhashash:2024thm,Elhashash:2025hqi} construct a fit for the final memory offset of nonspinning, QC binaries and extend it to a time and frequency domain model of the $(2,0)$ memory multipole calibrated for mass ratios $1\le q\le 8$. The numerical relativity (NR) surrogate {\tt NRHybSur3dq8\_CCE}~\cite{Yoo:2023spi}, trained on waveforms obtained with Cauchy-characteristic extraction, includes the memory for aligned-spin, QC binaries with $q\le 8$ and $|\chi_{1z}|,|\chi_{2z}|\le 0.8$. Within the effective-one-body (EOB) framework, Ref.~\cite{Albanesi:2024fts} models the oscillatory $m=0$ modes through merger and ringdown and adds the null memory computed from the Bondi--Metzner--Sachs (BMS) balance laws~\cite{Mitman:2020bjf} to {\tt TEOBResumS-GIOTTO}, and Ref.~\cite{Grilli:2024lfh} incorporates the displacement memory into the eccentric model {\tt TEOBResumS-Dal\'i}, using PN memory terms up to 2.5PN order in a small eccentricity expansion to $\mathcal{O}(e^6)$. 

In previous work, we developed waveform models for the complete $(2,0)$ mode of QC binaries, including both the oscillatory ringdown and the DC memory contributions: {\tt IMRPhenomTHM\_20}~\cite{Rossello-Sastre:2024zlr}, for aligned-spin binaries, built as an extension of the time domain model {\tt IMRPhenomTHM}~\cite{Estelles:2020twz}, and {\tt IMRPhenomTPHM\_20}~\cite{Rossello-Sastre:2025dep}, which generalizes it to precessing binaries within {\tt IMRPhenomTPHM}~\cite{Estelles:2021gvs}. The present work continues this effort to extend the parameter space covered by models of the $(2,0)$ mode, now to binaries in eccentric orbits. Building on the aligned-spin model, we develop {\tt IMRPhenomTEHM\_20}, a highly accurate and computationally efficient phenomenological model that combines the physically complete description of the QC $(2,0)$ mode with PN eccentric corrections for the instantaneous, tail and oscillatory memory contributions~\cite{Ebersold:2019kdc,Henry:2023tka}. 
We implement the model for this mode as an extension of the computationally efficient {\tt IMRPhenomTEHM} waveform model \cite{Planas:2025feq}. 
{\tt IMRPhenomTEHM} extends the QC model {\tt IMRPhenomTHM} to aligned-spin binaries in elliptical orbits by adding eccentric PN corrections up to 3PN, expanded in eccentricity up to $\mathcal{O}(e^6)$, and assuming that the binary has circularized by merger. It includes the $(\ell,|m|)=\{(2,2),(2,1),(3,3),(4,4),(5,5)\}$ multipoles. Compared with 28 public eccentric NR simulations from the Simulating eXtreme Spacetimes (SXS) catalog~\cite{Scheel:2025jct,Boyle:2019kee,Ramos-Buades:2022lgf,Islam:2021mha,Hinder:2017sxy} up to $e_0^{\rm NR}\sim0.32$, it reaches unfaithfulness below $2\%$, and it provides a reliable description of binaries with eccentricities $e\lesssim0.40$ at a reference frequency of $10\,$Hz~\cite{Planas:2025feq}. In this work we also present a new, considerably more efficient implementation of {\tt IMRPhenomTEHM} in {\tt phenomxpy}, in which time domain multibanding~\cite{Vinciguerra:2017ngf,Garcia-Quiros:2020qlt} is applied to all the multipoles, not only to the $(2,0)$ mode. Each mode is evaluated on a sparse, adaptively chosen subset of the output time grid and interpolated back onto it, with a step size set by the local phase and amplitude evolution of the mode, including the eccentric harmonics. The tolerance keeps the mismatch with the densely evaluated waveform at the $10^{-6}$ level, while reducing the cost of long signals by up to a factor of $\sim6$.

The model is implemented in the Python package {\tt phenomxpy}~\cite{Garcia-Quiros:2025usi}, a computationally efficient implementation of the phenomenological waveform models, where {\tt IMRPhenomTHM\_20} and {\tt IMRPhenomTPHM\_20} are also available, so that the complete $(2,0)$ mode can now be used for aligned-spin, precessing and eccentric binaries within a single framework.

The paper is organized as follows: In Sec.~\ref{sec:ConstructionModel}, we describe how the waveform model is constructed. In Sec.~\ref{sec:accuracy}, we validate 
the QC limit with the eccentric model and we assess 
the accuracy of the model by comparing it with NR simulations. In Sec.~\ref{sec:benchmarks}, we 
describe the new optimizations implemented in the model and evaluate its 
computational efficiency. 
In Sec.~\ref{sec:PE}, we perform Bayesian PE studies to investigate the biases induced when neglecting the presence of the $(2,0)$ mode, or orbital eccentricity both in zero-noise injections and real GW events. Finally, in Sec.~\ref{sec:conclusions}, we conclude by discussing the main results of this work and prospects for future work. Throughout this paper we use geometric units, $G=c=1$, unless stated otherwise.

\section{Eccentric (2, 0) mode model: Building blocks}
\label{sec:ConstructionModel}
In {\tt IMRPhenomTEHM}, the orbital motion is described in the quasi-Keplerian parameterization~\cite{Damour:1985,Damour:1988,Schafer:1993}, where the orbital phase is $\phi=\lambda+W(l)$, with $l$ the mean anomaly, $\lambda$ the part growing linearly with $l$ (including the periastron advance) and $W$ a $2\pi$-periodic function of $l$~\cite{Boetzel:2019nfw}. The orbital elements, namely $x$, the temporal eccentricity $e\equiv e_t$, $l$ and $\lambda$, are evolved with the orbit-averaged secular evolution equations driven by radiation reaction, including 3PN nonspinning and spinning contributions~\cite{Arun:2009mc,Ebersold:2019kdc,Henry:2023tka}. In the evolution equation for $x$, the QC PN terms are replaced by the NR-calibrated frequency evolution of the $(2,2)$ mode of {\tt IMRPhenomTHM}, expressed as a function of $x$, to which only the eccentric PN terms are added. By default, the evolution equations for $x$ and $e$ are solved in EOB coordinates~\cite{Gamboa:2024imd}, and the eccentricity is then transformed to modified-harmonic coordinates. The solution of these equations is used to evaluate the eccentric PN corrections to the amplitudes of each multipole of {\tt IMRPhenomTHM}, namely the $(\ell,|m|)=(2,2),(2,1),(3,3),(4,4)$ and $(5,5)$ modes, which include instantaneous and hereditary (tail and memory) contributions expanded in eccentricity up to $\mathcal{O}(e^6)$~\cite{Ebersold:2019kdc,Henry:2023tka}, together with the eccentric oscillatory contribution to their phases. The binary is assumed to circularize by the time of the merger: the eccentricity is tapered at $t=-20M$, so that all eccentric corrections vanish at merger and the merger--ringdown is that of {\tt IMRPhenomTHM}. For the $(2,0)$ mode we inherit the same dynamics as {\tt IMRPhenomTEHM}, and we leave its eccentric multipoles unchanged. In this section we focus on the extension of the $(2,0)$ mode to eccentric orbits.

In order to construct the eccentric $(2,0)$ mode model, we follow the same strategy: we take the QC $(2,0)$ mode of {\tt IMRPhenomTHM\_20}~\cite{Rossello-Sastre:2024zlr} as a baseline and add eccentric PN corrections to it during the inspiral. Following Eq.~(4.1) from Ref.~\cite{Henry:2023tka}, the $(2,0)$ mode can be written as
\begin{equation}
\label{eq:factorh20pn}
    h_{20}(t;\nu,\chi_{1z},\chi_{2z},e_0,l_0)=\frac{8M\nu x}{R}\sqrt{\frac{\pi}{5}}\,H_{20}(t;\nu,\chi_{1z},\chi_{2z},e_0,l_0),
\end{equation}
where $M$ is the total mass, $\nu$ the symmetric mass ratio, $\chi_{1z,2z}$ the dimensionless spin components along the orbital angular momentum, $e_0$ and $l_0$ the eccentricity and mean anomaly at the reference frequency, and $R$ the distance to the source. To simplify the notation, in the following we omit these arguments and simply write $h_{20}$ and $H_{20}$.
The amplitude $H_{20}$ can be described as the sum of different contributions: 
instantaneous, tail, DC memory and oscillatory memory, 
\begin{equation}
    \label{eq:h20pn}
    H_{20}=H_{20}^{\text{inst}}+H_{20}^{\text{tail}}+H_{20}^{\text{DC}}+H_{20}^{\text{osc}}.
\end{equation}
In this work we include eccentric PN corrections to the instantaneous, tail and oscillatory memory contributions. Separating nonspinning (nS), spin-orbit (SO) and spin-spin (SS) terms, the contributions we implement are
\begin{align}
    H_{20}^{\text{inst}} &= H_{20}^{\text{inst,nS}} + H_{20}^{\text{inst,SO}} + H_{20}^{\text{inst,SS}}, \\
    H_{20}^{\text{tail}} &= H_{20}^{\text{tail,nS}} + H_{20}^{\text{tail,SO}}, \\
    H_{20}^{\text{osc}}  &= H_{20}^{\text{osc,nS}}.
\end{align}

The instantaneous terms are known in closed form for generic orbits, and the hereditary ones (tail and oscillatory memory) for bound orbits in a small eccentricity expansion. In the model, all of them are written as a sum of harmonics of the mean anomaly and expanded up to $\mathcal{O}(e^6)$, and included up to 3PN. Since the $(2,0)$ mode carries no azimuthal phase factor, these terms depend on the orbital motion only through $l$: they oscillate at the radial frequency and its harmonics, i.e., once per periastron passage. Because of periastron advance, the radial frequency is smaller than the orbit-averaged orbital frequency, so the dominant oscillation of the $(2,0)$ mode lies below half the orbit-averaged frequency of the $(2,2)$ mode. We take the nonspinning terms up to 2PN and all the spinning terms from Ref.~\cite{Henry:2023tka}, and the nonspinning 2.5PN and 3PN terms, including the tails-of-tails at 3PN and the oscillatory memory, which enters at 2.5PN, from Ref.~\cite{Ebersold:2019kdc}. As the PN expressions for the DC memory are small-eccentricity expansions that depend on the eccentricity $e_i$ of the binary at early times ($t\to-\infty$)~\cite{Ebersold:2019kdc}, which is not a parameter of the model and limits their validity in parameter space, we compute the DC memory contribution 
from the BMS 
balance laws \cite{Mitman:2020bjf}, 
as described below. 
Consistently with the rest of the multipoles of {\tt IMRPhenomTEHM}, we assume that the binary has circularized by the time of merger, and no tapering specific to the $(2,0)$ mode is needed: all the eccentric terms vanish for $e=0$, and, with the tapering of the eccentricity described above, the PN eccentricity entering the waveform is exactly zero from a few $M$ before the merger. From then on, the $(2,0)$ mode of {\tt IMRPhenomTEHM\_20} coincides with that of its QC baseline, so its merger--ringdown, including the DC memory and the quasinormal mode (QNM) content, is described by the QC model calibrated to NR simulations, {\tt IMRPhenomTHM\_20}~\cite{Rossello-Sastre:2024zlr}.

\begin{figure*}[t]
    \centering
\includegraphics[width=1.\textwidth]{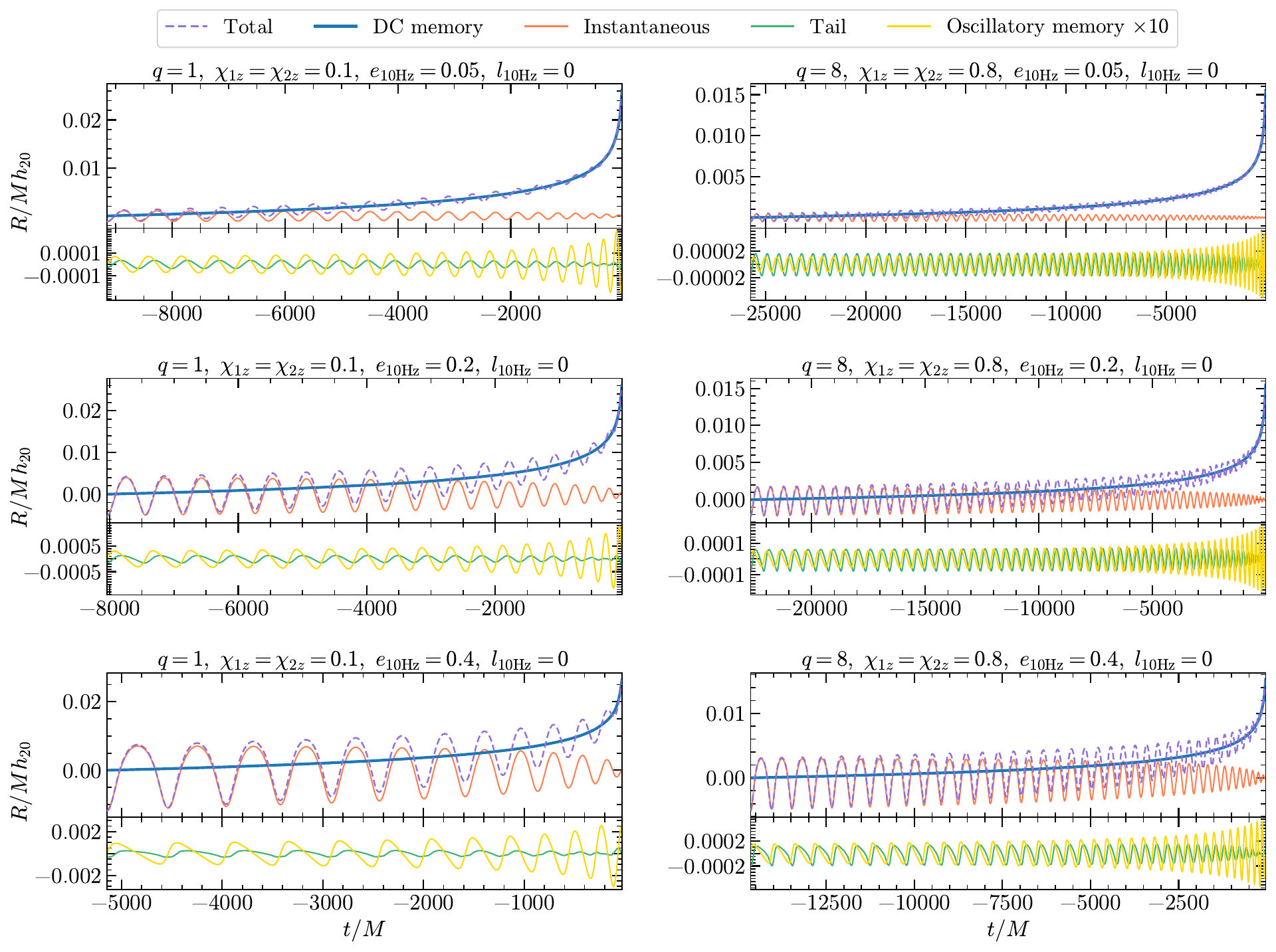}
    \caption{Contributions to the $(2,0)$ mode in Eq.~(\ref{eq:h20pn}) during the inspiral of {\tt IMRPhenomTEHM\_20}, multiplied by the prefactor of Eq.~(\ref{eq:factorh20pn}) and shown as $R\,h_{20}/M$ in the SXS convention (Sec.~\ref{subsec:conventions}), for a total mass $M=80\,M_\odot$ starting at $10\,{\rm Hz}$ with $l_{\rm 10Hz}=0$. Each row corresponds to a different eccentricity, $e_{\rm 10Hz}=0.05,\,0.2,\,0.4$, and each column to a different binary: equal masses with low spins ($q=1$, $\chi_{1z}=\chi_{2z}=0.1$, left) and unequal masses with high spins ($q=8$, $\chi_{1z}=\chi_{2z}=0.8$, right). In each panel, the upper part shows the instantaneous term (orange), the DC memory (blue), computed with Eq.~(\ref{eq:memory_BMS}) from the modes of the model, and the total (dashed purple). The lower part shows the tail term (green) and the oscillatory memory multiplied by a factor $\times10$ (yellow). The curves end at $t=-30\,M$, with $t=0$ at the peak amplitude of the $(2,2)$ mode.}
    \label{fig:h20_pn}
\end{figure*}

Figure~\ref{fig:h20_pn} shows each contribution in Eq.~(\ref{eq:h20pn}) during the inspiral, converted to the strain with the prefactor in Eq.~(\ref{eq:factorh20pn}), for two binaries with different mass ratios and spins (left column: $q=1$, $\chi_{1z}=\chi_{2z}=0.1$; right column: $q=8$, $\chi_{1z}=\chi_{2z}=0.8$) and three eccentricities (rows, growing from top to bottom: $e_{\rm 10Hz}=0.05,\,0.2,\,0.4$). The instantaneous term dominates the oscillations of the $(2,0)$ mode. Its amplitude grows with the eccentricity and, through the prefactor of Eq.~(\ref{eq:factorh20pn}), scales with the symmetric mass ratio. As pointed out in Ref.~\cite{Henry:2023tka}, the $(2,0)$ mode can therefore be relevant for highly eccentric binaries, since its oscillating part is proportional to the eccentricity and starts at the same PN order as the $(2,2)$ mode. As the binary circularizes, these oscillations are damped, while the DC memory accumulates, mostly during the last $\sim10^3\,M$ before merger. For $e_{\rm 10Hz}=0.05$, the DC memory exceeds the instantaneous oscillations during most of the inspiral, while for $e_{\rm 10Hz}=0.4$ the oscillations dominate during a large part of it. The tail term is a few percent of the instantaneous one and grows toward merger. The oscillatory memory carries an additional factor $\nu x^{5/2}$: it grows with the orbital frequency while the instantaneous oscillations are damped, peaks $\sim 100$--$200M$ before merger, and then goes smoothly to zero together with the eccentricity. Because of the extra factor of $\nu$, its relative contribution is even smaller for $q=8$.

The modularity of the {\tt IMRPhenomTEHM} model 
allows the 
option to include the oscillatory memory contribution 
in every mode, including also the $(2,0)$ mode. The $(2,0)$ mode of {\tt IMRPhenomTEHM\_20} is the sum of two parts. The first part provides the DC memory and the ringdown and, as in {\tt IMRPhenomTHM\_20}, it can include only the oscillatory QNM contribution, only the DC memory, or both. The second part consists of the eccentric PN corrections described above, which are evaluated on the eccentric secular dynamics $x(t)$, $e(t)$ and $l(t)$, vanish for $e=0$, and are added to the first part with any of the three options. The options differ in how the DC memory is obtained. With the full mode or only its oscillatory contribution, the first part is the $(2,0)$ mode of {\tt IMRPhenomTHM\_20} for the same masses and spins, described by its phenomenological Ans\"atze (see Ref.~\cite{Rossello-Sastre:2024zlr} for the details) and evaluated on the QC frequency evolution of {\tt IMRPhenomTHM}. In the full mode, the DC memory is therefore that of the QC baseline: a PN expression during the inspiral and an Ansatz calibrated to the $(2,0)$ mode of QC NR simulations in the merger--ringdown. In the memory-only option, instead, the DC memory is computed from the other modes of the model, as in {\tt IMRPhenomTHM\_20}, by integrating in time the leading terms of the expression that follows from the BMS balance laws~\cite{Mitman:2020bjf,Rossello-Sastre:2024zlr},
\begin{equation}
\label{eq:memory_BMS}
\begin{split}
    &h_{20}^{\mathrm{DC}} = \frac{1}{7}\sqrt{\frac{5}{6\pi}}\int_{u_1}^{u}\left|\dot{h}_{22}\right|^2 du'
    -\frac{1}{14}\sqrt{\frac{5}{6\pi}}\int_{u_1}^{u}\left|\dot{h}_{21}\right|^2 du' \\
    &+\frac{5}{2\sqrt{42\pi}}\int_{u_1}^{u}\left(\dot{h}_{22}^{\mathrm{Re}}\dot{h}_{32}^{\mathrm{Re}}
    +\dot{h}_{22}^{\mathrm{Im}}\dot{h}_{32}^{\mathrm{Im}}\right) du'
    -\frac{2}{11}\sqrt{\frac{2}{15\pi}}\int_{u_1}^{u}\left|\dot{h}_{44}\right|^2 du',
\end{split}
\end{equation}
where $u$ is the retarded time, dots denote derivatives with respect to $u$, $u_1$ is the initial time of the waveform, and the superscripts Re and Im denote real and imaginary parts. Equation~(\ref{eq:memory_BMS}) is not the complete expression for the DC memory component of the $(2,0)$ mode. The BMS balance laws give it as a sum over the products $\dot h_{\ell' m}\dot h^*_{\ell'' m}$ of all pairs of modes with the same $m$ and $|\ell'-\ell''|\le 2$~\cite{Favata:2008yd,Mitman:2020bjf}. We keep only the terms built from the modes described by current phenomenological models: the $(2,\pm2)$, $(2,\pm1)$ and $(4,\pm4)$ modes, included in both {\tt IMRPhenomXHM}~\cite{Garcia-Quiros:2020qpx} and {\tt IMRPhenomTHM}~\cite{Estelles:2020twz}, and the $(3,\pm2)$ mode, included only in {\tt IMRPhenomXHM}. The $(3,\pm3)$ mode, also present in both models, does not contribute, since its coefficient vanishes for the $(2,0)$ mode. We neglect the terms with the $(5,\pm5)$ mode of {\tt IMRPhenomTHM} and with the $(2,0)$ mode itself, together with those involving modes that are not modeled. 

In {\tt IMRPhenomTEHM\_20}, the integrand is built from the eccentric $(2,\pm2)$, $(2,\pm1)$ and $(4,\pm4)$ modes, so the DC memory automatically carries the effects of eccentricity, with no separate PN expression needed. For $e_0=0$ these modes reduce to those of {\tt IMRPhenomTHM}, and the memory to that of {\tt IMRPhenomTHM\_20}, as we verify in Sec.~\ref{sec:QClimit}. We compute the memory only option from Eq.~(\ref{eq:memory_BMS}) in both the QC and the eccentric models, rather than from a fit to NR simulations, because the memory then follows from the modes themselves. Its accuracy is set by that of the modes the model already describes, dominated by the $(2,\pm2)$ mode, and it inherits their dependence on the mass ratio, the spins and the eccentricity. A fit, by contrast, is limited by the NR simulations available to calibrate it, which are scarce in some parts of the parameter space, such as high aligned spins~\cite{Rossello-Sastre:2024zlr}, and for eccentric binaries it would also have to cover two additional parameters, $e_0$ and $l_0$. The approach is currently limited by the mode content of the model: the $(3,\pm2)$ mode, which enters Eq.~(\ref{eq:memory_BMS}), is not modeled. We quantify how this affects the memory amplitude in Sec.~\ref{subsec:32mode}. Once this mode is included, the memory computed from the modes will provide the most accurate description of the DC memory, consistent with the rest of the multipoles, for both QC and eccentric binaries.

\subsection{Contribution of the $(3,\pm2)$ mode to the DC memory}
\label{subsec:32mode}
The DC memory of the model is computed with Eq.~(\ref{eq:memory_BMS}). However, the phenomenological time domain models do not include the $(3,\pm2)$ mode. Both {\tt IMRPhenomTHM} and {\tt IMRPhenomTEHM} contain the $(\ell,|m|)=\{(2,2),(2,1),(3,3),(4,4),(5,5)\}$ multipoles, to which {\tt IMRPhenomTHM\_20} and {\tt IMRPhenomTEHM\_20} add the $(2,0)$ mode. Therefore, of the modes that enter Eq.~(\ref{eq:memory_BMS}), the models provide the $(2,\pm2)$, $(2,\pm1)$ and $(4,\pm4)$ modes, but not the $(3,\pm2)$ mode, which contributes through its cross term with the $(2,\pm2)$ mode. This term does not average to zero: both modes have $m=2$ and therefore oscillate at the same frequency during the inspiral. As a consequence, the memory computed from these models systematically misses part of the DC memory. Of all the terms not included in the computation of Eq.~(\ref{eq:memory_BMS}), the $(3,\pm2)$ term is the most relevant one. Each term is the product of two modes with the same $m$. The dominant $(2,\pm2)$ mode can therefore only be paired with the other $m=\pm2$ modes, and these cross terms are the only ones that contain a single subdominant mode. All the other omitted terms are products of two subdominant modes and are therefore much smaller. We have verified this by evaluating the complete expression~\cite{Favata:2008yd,Mitman:2020bjf} with all the SXS modes up to $\ell=8$ for the 186 NR simulations described below. The $(3,\pm2)$ term contributes 3--18\% of the DC memory , while all the other omitted terms together contribute at most 3\%. We therefore restrict the analysis to the $(3,\pm2)$ mode. This mode is already included in the frequency-domain model {\tt IMRPhenomXHM}~\cite{Garcia-Quiros:2020qpx}, but not in the time domain {\tt IMRPhenomTHM}~\cite{Estelles:2020twz} one. Quantifying its contribution motivates its inclusion in {\tt IMRPhenomTHM} and {\tt IMRPhenomTEHM}: with it, the memory computed from the modes of the model would miss only terms that amount to less than $3\%$ of the DC memory.

\begin{figure}[htp]
\includegraphics[width=\columnwidth]{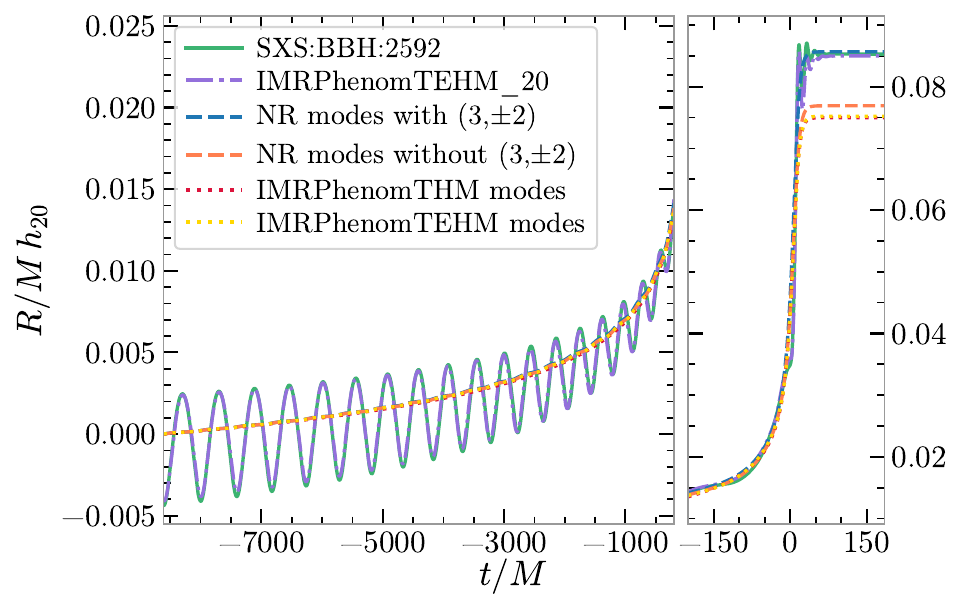}
    \caption{Full $(2,0)$ mode of the NR simulation SXS:BBH:2592 (solid green) and of {\tt IMRPhenomTEHM\_20} (dash-dotted purple), compared with the DC memory obtained by integrating Eq.~(\ref{eq:memory_BMS}) over different sets of modes. The dashed curves use the SXS modes with (blue) and without (orange) the $(3,\pm2)$ mode. The dotted curves use the modes of {\tt IMRPhenomTHM} (red) and {\tt IMRPhenomTEHM} (yellow), which do not include the $(3,\pm2)$ mode. SXS:BBH:2592 is a nonspinning, equal-mass simulation ($q=1$, $\chi_{1z}=\chi_{2z}=0$), with eccentricity $e_0^{\rm NR}=0.17$ and mean anomaly $l_0^{\rm NR}=0.08$ at its reference time. The model curves are evaluated at the eccentricity and mean anomaly that minimize the $(2,0)$ mode mismatch with the NR waveform. See Sec.~\ref{sec:accuracy} for the details on the optimizations. The left panel shows the inspiral and the right panel zooms into the merger--ringdown. The two panels use different vertical scales, and the values for the right panel are given on its right axis. All curves are shifted to zero at $t_0$; for the full $(2,0)$ modes, which oscillate, we subtract their average over the first orbital period after the start of the NR data, $t_0$.}
    \label{fig:memory_20mode}
\end{figure}

To illustrate this effect, and for the accuracy assessment in Sec.~\ref{sec:accuracy}, we use a set of 186 eccentric, nonprecessing NR simulations from the public SXS 
catalog~\cite{Scheel:2025jct,Boyle:2019kee,Ramos-Buades:2022lgf,Islam:2021mha,Hinder:2017sxy},
produced with the Spectral Einstein Code (SpEC)~\cite{SpECwebsite}, listed in Ref.~\cite{Ramos-Buades:2026kbq}. 
Figure~\ref{fig:memory_20mode} shows SXS:BBH:2592, a nonspinning, equal-mass simulation with $e_0^{\rm NR}=0.17$ and $l_0^{\rm NR}=0.08$ at its reference time. 
It shows the full $(2,0)$ mode, with all contributions included, from NR (solid green) and from {\tt IMRPhenomTEHM\_20} (dash-dotted purple). It also shows the DC memory computed with Eq.~(\ref{eq:memory_BMS}) from four sets of modes: the SXS modes with (dashed blue) and without (dashed orange) the $(3,\pm2)$ mode, and the modes of {\tt IMRPhenomTHM} (dotted red) and {\tt IMRPhenomTEHM} (dotted yellow), neither of which includes the $(3,\pm2)$ mode. 

\begin{figure*}[t]
    \centering
\includegraphics[width=1.\textwidth]{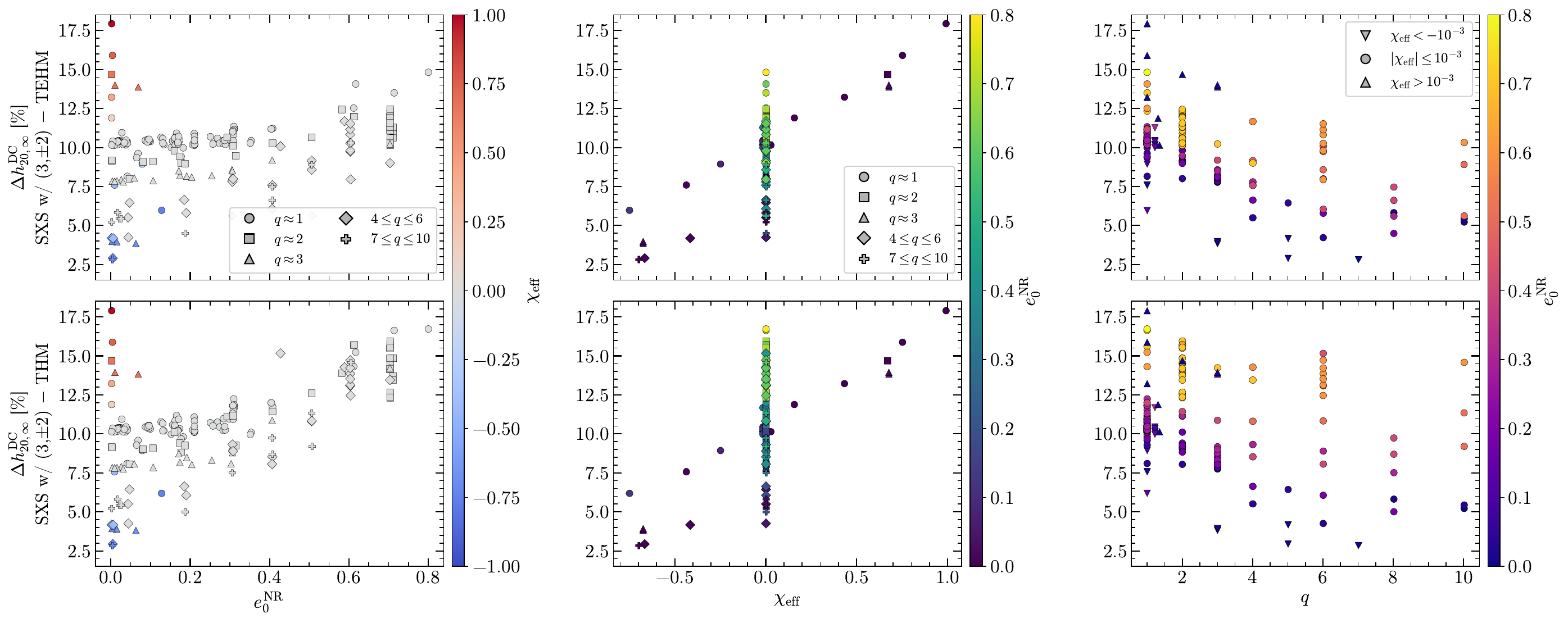}
    \caption{Relative difference, Eq.~(\ref{eq:delta_mem}), between the final DC memory amplitude computed from the SXS modes including the $(3,\pm2)$ mode and the one computed from the modes of {\tt IMRPhenomTEHM} (top row) and {\tt IMRPhenomTHM} (bottom row), which do not include it. Left: as a function of the initial 
    eccentricity $e_0^{\rm NR}$ 
    as reported in the metadata of the NR simulations, color-coded by the effective spin $\chi_{\rm eff}$. Middle: as a function of $\chi_{\rm eff}$, color-coded by $e_0^{\rm NR}$. In both, the marker shape indicates the mass ratio. Right: as a function of the mass ratio $q$, color-coded by $e_0^{\rm NR}$, with the marker shape indicating the sign of $\chi_{\rm eff}$.}
    \label{fig:memory_32}
\end{figure*}

Most of the memory is accumulated during the merger--ringdown, and this is where the curves without the $(3,\pm2)$ mode fall below the NR memory. To quantify this across parameter space, we compare the final DC memory obtained by integrating Eq.~(\ref{eq:memory_BMS}) over two sets of modes: the SXS modes, including the $(3,\pm2)$ mode, and the modes of {\tt IMRPhenomTHM} and {\tt IMRPhenomTEHM}, which lack it. The difference measures how much memory is lost by not modeling the $(3,\pm2)$ mode, and comparing the two models shows how much of it comes from neglecting eccentricity. 

So that the comparison does not depend on the length of each simulation, all modes are integrated over the same time window, $[t_0,t_{\rm f}]$, set by the NR data. With times measured from the peak amplitude of the $(2,2)$ mode, $t_0$ is the start of the NR data once the junk radiation is removed, i.e., the relaxation time given in the SXS metadata.\footnote{For SXS:BBH:2527 and SXS:BBH:2536, whose eccentricity at that time lies outside the range of the model or cannot be measured, we use $t_0=-10^4\,M$.} The end of the window, $t_{\rm f}$, is the end of the shortest of the NR and model signals, between $\sim100\,M$ and $\sim500\,M$ after the peak, when all the curves have settled to their final values. 

The integral over this window gives only the memory accumulated during the simulation, 
\begin{equation}
    h^{\rm DC,X}_{20}(t_{\rm f})-h^{\rm DC,X}_{20}(t_0),
\end{equation}
where X denotes the set of integrated modes: X$\,=\,$SXS,32 for the SXS modes with the $(3,\pm2)$ mode, and X$\,=\,$model for the modes of {\tt IMRPhenomTEHM} or {\tt IMRPhenomTHM}. Equation~(\ref{eq:memory_BMS}) determines the DC memory only up to an integration constant, which is fixed by requiring that the memory vanishes as $t\to-\infty$. The final memory therefore also contains the memory accumulated during the earlier inspiral, from $t=-\infty$ to $t_0$, which is absent from the NR data. We estimate it with the $(2,0)$ mode of the QC model {\tt IMRPhenomTHM\_20} for the same masses and spins. During the inspiral, the DC memory of this mode is given by a PN expression that vanishes as $t\to-\infty$, so its value at $t_0$ is the memory accumulated up to that time. We take as this value the average over one orbital period after $t_0$, $P=2/f_{22}(t_0)$, with $f_{22}$ the orbit-averaged frequency of the NR $(2,2)$ mode, and denote it by $\langle h^{\rm THM}_{20}\rangle_{t_0}$. This is the same definition that we use for the $(2,0)$ modes in Fig.~\ref{fig:h20_pn}: for the eccentric modes, this average removes the oscillations, so that the DC level does not depend on where $t_0$ falls within the orbit. The QC mode does not oscillate, so for it the average is essentially its value at $t_0$. Adding it to every curve, the final memory is
\begin{equation}
\label{eq:final_memory}
h^{\rm DC,X}_{20,\infty}=\Big[h^{\rm DC,X}_{20}(t_{\rm f})-h^{\rm DC,X}_{20}(t_0)\Big]+\big\langle h^{\rm THM}_{20}\big\rangle_{t_0}.
\end{equation}
This term is the same for all sets of modes and cancels in their difference. It only sets the normalization, so that the relative difference refers to the total final memory rather than to the part accumulated within the NR window, which depends on the length of each simulation. Then, the quantity that we compute and show in Fig.~\ref{fig:memory_32} is the following
\begin{equation}
\label{eq:delta_mem}
\begin{split}
    &\Delta h^{\rm DC}_{20,\infty}=\frac{h^{\rm DC,SXS,32}_{20,\infty}-h^{\rm DC,model}_{20,\infty}}{h^{\rm DC,SXS,32}_{20,\infty}}\times 100,\\
    &{\rm model}\in\{\text{TEHM w/o}\;(3,\pm2),\ \text{THM w/o}\;(3,\pm2)\}.
\end{split}
\end{equation}
Figure~\ref{fig:memory_32} shows that neglecting the $(3,\pm2)$ mode leads in all cases to an underestimation of the final DC memory, $\Delta h^{\rm DC}_{20,\infty}>0$. The deficit is typically $\sim10\%$ and ranges from $\sim3\%$ to $\sim18\%$ across the set. For QC and mildly eccentric simulations, both models give practically the same difference. In this regime, $\Delta h^{\rm DC}_{20,\infty}$ is therefore dominated by the missing $(3,\pm2)$ contribution rather than by inaccuracies in the modes that the models do include. The largest differences are found for equal mass binaries with positive aligned spins. The difference decreases as the mass ratio increases and for anti-aligned spins, reaching a few percent for unequal mass systems with negative $\chi_{\rm eff}$.

This behavior is not explained by the power radiated in the $(3,\pm2)$ mode, which is in fact relatively large for unequal masses, but by the spin of the remnant black hole. Since the $(3,\pm2)$ mode enters Eq.~(\ref{eq:memory_BMS}) only through its product with the $(2,\pm2)$ mode, only the part of the $(3,\pm2)$ signal that oscillates in phase with the $(2,2)$ mode contributes to the memory. During the ringdown, the spherical harmonic $(3,\pm2)$ mode contains a component of the $(2,2,0)$ QNM due to spherical–spheroidal mode mixing~\cite{Berti:2014fga}, whose amplitude grows with the remnant spin. This component remains in phase with the $(2,\pm2)$ mode and adds to the memory. In contrast, the $(3,2,0)$ QNM oscillates at a different frequency and does not contribute. Comparable mass, aligned-spin binaries produce the most rapidly spinning remnants and therefore the largest $(3,\pm2)$ contribution.

Checking the dependence on the eccentricity, we notice that for {\tt IMRPhenomTEHM}, the difference grows only mildly with 
the initial eccentricity, $e_0^{\rm NR}$, from the metadata of the NR simulations. 
The growth is visible mainly for the higher mass ratios, in the rightmost 
column of Fig.~\ref{fig:memory_32}. For {\tt IMRPhenomTHM}, the difference increases much faster with eccentricity, and the two models depart from each other for $e_0^{\rm NR}\gtrsim0.40$. This extra deficit comes from the DC memory accumulated during the inspiral increased by the orbital eccentricity, which the QC model does not capture. The eccentric modes of {\tt IMRPhenomTEHM} thus account for most of the eccentricity dependence of the memory, and the remaining discrepancy is largely due to the missing $(3,\pm2)$ mode.

In summary, computing the DC memory from the modes of the models through Eq.~(\ref{eq:memory_BMS}) underestimates the final memory by $\sim10\%$ for typical configurations, and by up to $\sim18\%$ for comparable mass binaries with high aligned spins. The deficit is driven mainly by the remnant spin, and it is not significantly enhanced by eccentricity when the eccentric model is used. Including the $(3,\pm2)$ mode, or at least its contribution to the memory, would therefore be the main improvement to the memory computed from the model modes, in particular for systems with rapidly spinning remnants. 
This limitation applies only when the DC memory is computed from the modes of the model, i.e., to the memory only option of {\tt IMRPhenomTHM\_20} and {\tt IMRPhenomTEHM\_20}. As already explained, the full $(2,0)$ mode of {\tt IMRPhenomTHM\_20}, which {\tt IMRPhenomTEHM\_20} inherits in the merger--ringdown, is described by phenomenological Ansätze calibrated to the $(2,0)$ mode of NR simulations, whose memory includes the $(3,\pm2)$ contribution~\cite{Rossello-Sastre:2024zlr}. In particular, the parameter estimation analyses of Sec.~\ref{sec:PE}, which use the full mode, are not affected by the missing $(3,\pm2)$ mode. The model is implemented in the Python package for phenomenological models, {\tt phenomxpy} \cite{Garcia-Quiros:2025usi}.

\subsection{Model conventions}
\label{subsec:conventions}
{\tt IMRPhenomTEHM\_20} returns the $(2,0)$ mode in the same convention as the rest of the modes in the model, as do the previously developed QC models {\tt IMRPhenomTHM\_20} and {\tt IMRPhenomTPHM\_20}. In this convention, the DC memory of the $(2,0)$ mode has a negative final amplitude, as required by the relative signs between the modes predicted by PN theory~\cite{Kidder:2007rt,Blanchet:2008je,Blanchet:2023sbv}. See Refs.~\cite{Estelles:2020twz,Estelles:2021gvs} for the model conventions of {\tt IMRPhenomTHM} and {\tt IMRPhenomTPHM}, respectively.

The SXS waveforms, instead, follow a convention in which the DC memory settles at a positive final value, as is common in the literature. Up to a rotation that is absorbed in the coalescence phase, the two conventions differ by an overall sign of all the modes, $h_{\ell m}^{\rm TEHM}=-h_{\ell m}^{\rm SXS}$. Such a global sign is equivalent to a rotation of the polarization angle, $\psi\to\psi+\pi/2$, and has no physical consequences. For an easier comparison with NR and with previous work, we show the waveforms in the SXS convention. The mismatches in Sec.~\ref{sec:accuracy} are computed with both waveforms in the same convention and are not affected by this choice.

\section{Model accuracy}
\label{sec:accuracy}
In this section we assess the accuracy of the $(2,0)$ mode of {\tt IMRPhenomTEHM\_20}. After defining the mismatch used throughout, we check that the model reduces to its QC baseline, {\tt IMRPhenomTHM\_20}, for vanishing eccentricity. We then compare it with the 186 eccentric NR simulations from the SXS Catalog introduced in Sec.~\ref{sec:ConstructionModel}, both for the $(2,0)$ mode alone and for the polarizations that include it, and quantify the impact of the oscillatory memory.

\subsection{Mismatch calculation}
\label{subsec:mismatch}
We quantify the agreement between two waveforms, $h$ and $g$, with the mismatch~\cite{Bruegmann:2007bri}, defined as one minus their overlap maximized over a set of parameters $\theta$:
\begin{equation}
\label{mismatch}
    1-\mathcal{M}=1-\underset{\theta}{\max}\frac{\langle h|g\rangle}{\sqrt{\langle h|h\rangle \langle g|g\rangle}},
\end{equation}
where the usual definition of the inner product between two waveforms 
weighted by the noise estimate from the power spectral density (PSD) of the detector, is given by
\begin{equation}
    \langle h|g\rangle\equiv 4 \text{Re}\left[\int_{f_{\text{min}}}^{f_{\text{max}}}\frac{\tilde{h}(f)\tilde{g}^*(f)}{S_n(f)}df\right].
\end{equation}

\begin{figure*}[t]
    \centering
    \includegraphics[width=0.33\textwidth]{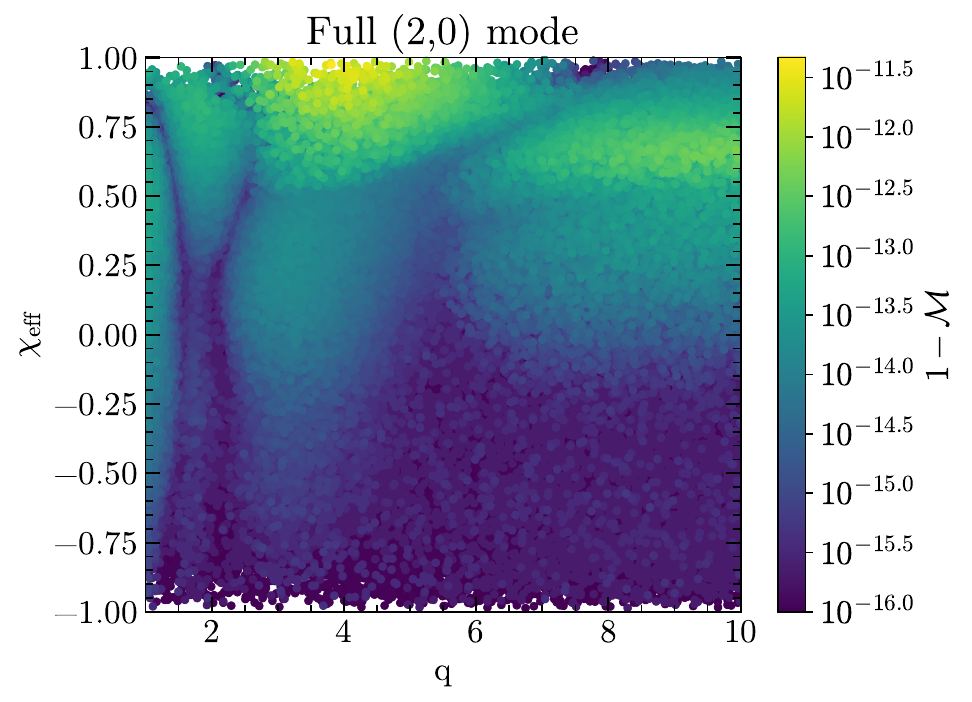}
    \hfill
    \includegraphics[width=0.33\textwidth]{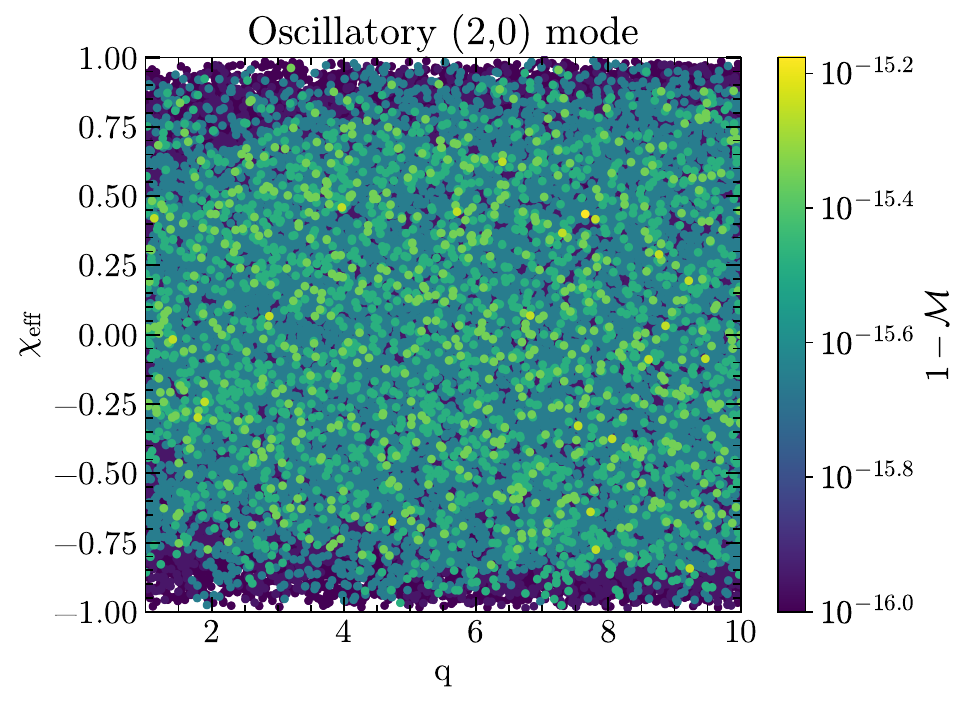}
    \hfill
    \includegraphics[width=0.33\textwidth]{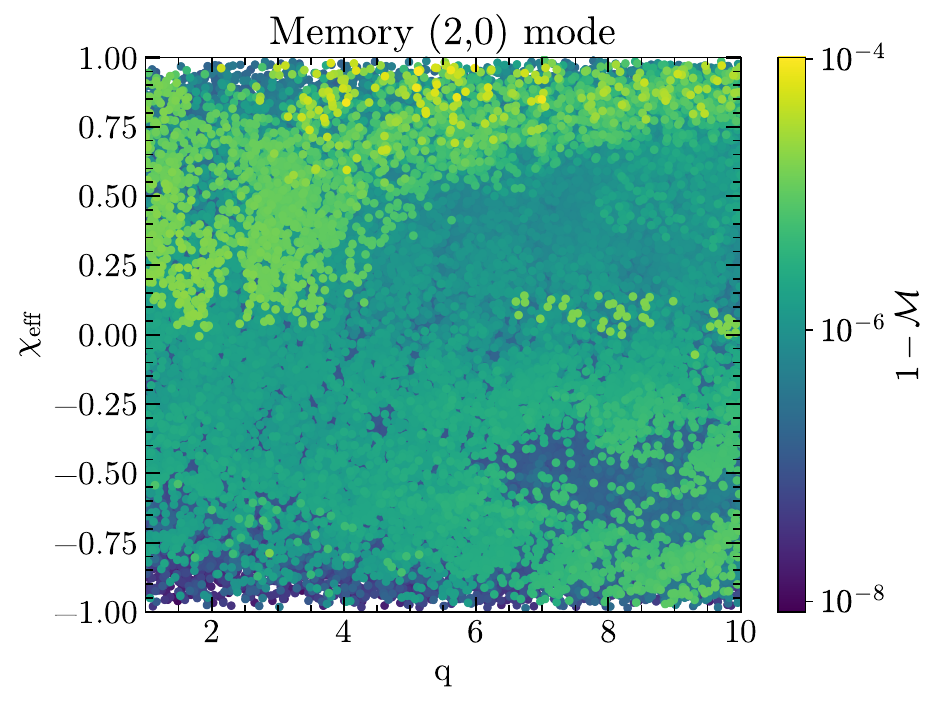}

    \caption{Mismatches in the QC limit, comparing {\tt IMRPhenomTEHM\_20} with $e_0=0,l_0=0$ to {\tt IMRPhenomTHM\_20} for the three possible contributions in the $(2,0)$ mode: the full mode (left panel), only the oscillatory component (middle panel) and only the memory component (right panel), as a function of the mass ratio $q\in[1,10]$ and the effective spin computed from the dimensionless individual spin components $\chi_{iz}\in[-0.99,0.99]$, for a total mass of $M=100M_{\odot}$. The values of the mismatch are shown in the colorbars for each of the plots.}
    \label{fig:QClimit}
\end{figure*}
For a single $(\ell,m)$ mode with $m\neq0$, these parameters are the coalescence time and phase, $\theta=\{t_c,\varphi_c\}$. Since the $(2,0)$ mode is real and does not depend on the azimuthal angle, it is maximized only over $\theta=\{t_c\}$ performed for all shifts at once with a fast Fourier transform (FFT). 
Besides the $(2,0)$ mode alone, we compare the plus polarization of the strain, which combines the $(2,0)$ mode with the rest of the multipoles of the model. This tests the $(2,0)$ mode as it enters the signal seen by a detector, including its amplitude and sign relative to the other modes, which the single mode comparison cannot probe. We evaluate the polarization at an inclination $\iota=\pi/2$, where the $(2,0)$ mode is maximal according to the dependence of its spin-weighted spherical harmonic on the inclination,
\begin{equation}
\label{Y20}
    ^{-2}Y_{20}(\iota)=\frac{1}{4}\sqrt{\frac{15}{2\pi}}\sin^2\iota.
\end{equation}
We maximize the match over $\theta=\{t_c,\varphi_c\}$. We take the absolute value of the overlap to account for the polarization rotation $\psi\to\psi+\pi/2$, which only flips the overall sign of the waveform. The time shift is restricted to $|t_c|\leq100\,M$, and the maximization over $t_c$ is performed as in the single-mode case with an FFT. The maximization over $\varphi_c$ is performed on a grid followed by a bounded one-dimensional refinement.

When comparing the model waveforms with eccentric NR simulations, we also maximize over the eccentricity and mean anomaly of the model, $\theta=\{t_c,\varphi_c,\,e_0,l_0\}$, defined at the orbit-averaged 
reference frequency 
measured from the NR waveform with {\tt gw\_eccentricity}~\cite{Shaikh:2023ypz}. The measured eccentricity sets the center of the window, $e_0\pm0.05$, and $l_0$ is searched over $[0,2 \pi)$. If the best fit lies on the boundary of the eccentricity window, the window is shifted and the optimization is repeated. The optimization is carried out by evaluating the mismatch on a 
grid in $\{e_0,l_0\}$ and refining the best grid points with the Nelder--Mead method from {\tt scipy}~\cite{2020SciPy-NMeth}. This is more robust than global stochastic optimizers, given the narrow and elongated shape of the mismatch minimum in this plane.

We use the PSD of Advanced LIGO at design sensitivity~\cite{Sensitivitycurves} and integrate between $f_{\rm min}=5$~Hz and $f_{\rm max}=2048$~Hz, which covers the whole sensitive band of the detector. The low cutoff is chosen so that the DC memory is included in the comparison. The memory builds up as a step, whose Fourier transform scales as $1/f$, so most of its power lies at low frequencies, below those of the oscillatory content of the mode. A higher cutoff, such as $20$~Hz, would remove a large part of this contribution, and the mismatch would be almost insensitive to errors in the DC memory. The NR simulations have a finite length, and at low total masses most of them start above $f_{\rm min}$. We do not extend the NR waveforms to lower frequencies. Instead, both waveforms are restricted to their common time interval, which begins at the start of the NR data. In this way the same portion of the signal is compared, and the mismatch does not depend on the arbitrary integration constant of the memory. Below the starting frequency of the NR data, neither waveform has oscillatory content, and the only contribution comes from the low-frequency tail of the DC memory step accumulated within this interval, which is present in both waveforms. 
Finally, the waveforms are not periodic because of the step induced by the DC memory, so a standard discrete Fourier transform would introduce spurious high frequency content. We therefore compute the Fourier transforms with the {\tt gw-foutstep} method~\cite{Valencia:2024zhi}, which decomposes the waveform into a known sigmoid-like component, which captures the persistent offset and transforms it analytically, plus a residual transient part that 
is Fourier transformed numerically without artifacts.

\subsection{Quasi-circular limit}
\label{sec:QClimit}
We validate the QC ($e_0=0$) limit of the $(2,0)$ mode of {\tt IMRPhenomTEHM\_20} by comparing against the QC baseline  {\tt IMRPhenomTHM\_20}, for the three different configurations of this mode: only the oscillatory component, only the DC memory component and both contributions composing the full mode. We maximize the match over coalescence time and we draw $10^5$ random configurations of mass ratio, $q=m_1/m_2\geq1$ and individual spin components, $\chi_{1z},\chi_{2z}$ across the parameter space defined by $q\in[1,10], \chi_{1z},\chi_{2z}\in[-0.99,0.99]$, 
and setting $M=100M_{\odot}$. 
We present the results of these calculations in Fig. \ref{fig:QClimit}, where we enclose the spin dependence through the effective spin parameter, $\chi_{\text{eff}}=\frac{m_1\chi_{1z}+m_2\chi_{2z}}{m_1+m_2}$. In the left and middle panels, the maximum mismatches are below $10^{-11.5}$ and $10^{-15.2}$, respectively for the full mode and the oscillatory contribution, as expected. This behavior arises because these components share identical analytical expressions in {\tt IMRPhenomTEHM\_20} and {\tt IMRPhenomTHM\_20} when $e_0 = 0$. 
In contrast, the rightmost panel shows that the DC memory contribution exhibits larger mismatches, particularly in the region of high positive spins, where values reach $\sim10^{-4}$. As explained in Sec.~\ref{sec:ConstructionModel}, the DC memory contribution is computed via integration over the modes in {\tt IMRPhenomTEHM} and {\tt IMRPhenomTHM}, respectively. Consequently, discrepancies in the resulting DC memory waveform originate from residual mismatches in the underlying modes in the QC limit. This behavior is consistent with Fig.~1 of \cite{Planas:2025feq}, where mismatches between the full set of modes in the QC limit are shown to reach similar levels.

\subsection{Comparison with eccentric NR waveforms}
\label{sec:ComparisonNR}
The model accuracy is assessed by comparing the model to the dataset of 186 eccentric, nonprecessing SXS simulations already introduced in Sec.~\ref{sec:ConstructionModel}. We first perform the comparison of the $(2,0)$ mode alone and then the polarization comparison containing this full mode. 

\subsubsection{Single mode comparison}

\begin{figure}[htp]
\includegraphics[width=\columnwidth]{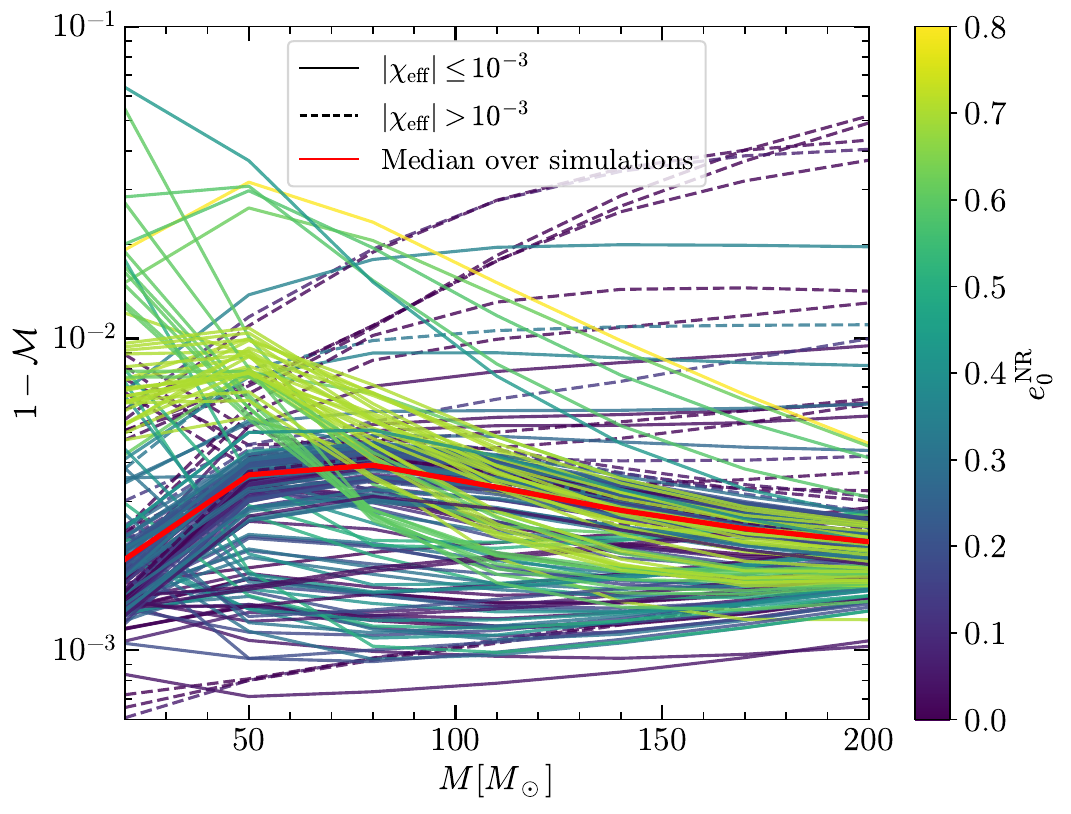}
    \caption{Mismatches of the $(2,0)$ mode from {\tt IMRPhenomTEHM\_20} against 186 eccentric SXS simulations as a function of the total mass in the range $M\in[20,200]\,M_{\odot}$. Each line corresponds to a different simulation, color-coded by the eccentricity given in the SXS metadata, $e_0^{\rm NR}$. Solid lines correspond to nonspinning simulations ($|\chi_{\rm eff}|\leq10^{-3}$), while dashed lines correspond to simulations with $|\chi_{\rm eff}|>10^{-3}$. The red line shows the median mismatch over all the simulations.}
    \label{fig:mismatch_only20}
\end{figure}

We begin by focusing exclusively on the $(2,0)$ mode. In Fig.~\ref{fig:mismatch_only20}, we show the mismatches between the $(2,0)$ mode of {\tt IMRPhenomTEHM\_20}, including all the contributions in the model, and the $(2,0)$ mode extracted from each of the 186 SXS simulations. This analysis is performed over a range of total masses $M\in[20,200]\,M_{\odot}$. Each curve in the figure corresponds to a different SXS simulation and is color-coded according to its initial eccentricity. Most of the simulations are nonspinning, the ones with $|\chi_{\rm eff}|>10^{-3}$ are represented by dashed lines.

For the lowest mass considered, $20\,M_{\odot}$, the match is optimized over the coalescence time, the eccentricity and the mean anomaly, $\theta=\{t_c,e_0,l_0\}$. Since the eccentricity and mean anomaly are defined at a fixed dimensionless reference frequency, their optimal values do not depend on the total mass. We therefore fix them and use them for all higher masses, for which the optimization is performed only over the coalescence time.

The median mismatch over all simulations (red curve) stays below $0.5\%$ over the entire mass range. 
As expected, simulations with higher eccentricity exhibit larger mismatches at low masses, where a larger part of the eccentric inspiral lies in the sensitive band of the detector. For $e_0^{\rm NR}\geq0.50$, the median mismatch is $\sim1\%$ at $20\,M_{\odot}$. No simulation exceeds $10\%$: the largest mismatches, of $\sim7\%$, occur at $20\,M_{\odot}$ for unequal masses, SXS:BBH:2558, with $q=6$ and $e_0^{\rm NR}=0.43$, and SXS:BBH:2568, with $q=10$ and $e_0^{\rm NR}=0.60$. These mismatches drop rapidly with the total mass. As the inspiral moves out of band, the merger--ringdown signal dominates and the eccentricity becomes less relevant, so that the most eccentric simulations reach mismatches of $\sim0.2\%$ at $200\,M_{\odot}$, comparable to the QC ones. For nearly QC, nonspinning simulations, the mismatches mostly remain at the $0.1$--$0.5\%$ level for all masses, with only three equal mass cases reaching $\sim0.6$--$1\%$ at the highest masses. At the highest masses, the largest mismatches, of up to $\sim5\%$, correspond to nearly QC simulations with high aligned spins ($\chi_{\rm eff}\gtrsim0.5$), whose mismatches grow with the total mass. This indicates that, for these configurations, the main source of disagreement is the merger--ringdown part of the $(2,0)$ QC mode rather than the eccentric inspiral. {\tt IMRPhenomTHM\_20} is least accurate for high positive spins, because few reliable NR simulations were available to calibrate it in this region of the parameter space~\cite{Rossello-Sastre:2024zlr}, so the eccentric model inherits such loss of accuracy for these parameters.

\subsubsection{Polarization comparison}
In the following we assess the accuracy of the strain including the $(2,0)$ mode by computing mismatches. For nonprecessing binaries, the reflection symmetry through the orbital plane makes the strain real for an edge-on observer, so that $h_\times=0$ and $h_+$ contains the full signal. The $(2,0)$ mode, which is real and independent of the azimuthal angle, contributes only to $h_+$ for any inclination and is maximal at $\iota=\pi/2$. Therefore, we compare the plus polarization for an edge-on orientation. The comparison includes identical mode content in both the model and the corresponding SXS simulations, namely all modes available in the model: $(\ell,|m|)=\{(2,2), (2,1), (2,0), (3,3), (4,4), (5,5)\}$. 
We restrict the NR waveforms to the modes of the model so that the comparison isolates the errors of the modeled multipoles. The NR multipoles that the model lacks, would otherwise dominate the mismatch and hide the contribution of the $(2,0)$ mode. The effect of the full NR mode content is tested in the NR injections of Sec.~\ref{sec:NRinjections}.

\begin{figure}[htp]
\includegraphics[width=\columnwidth]{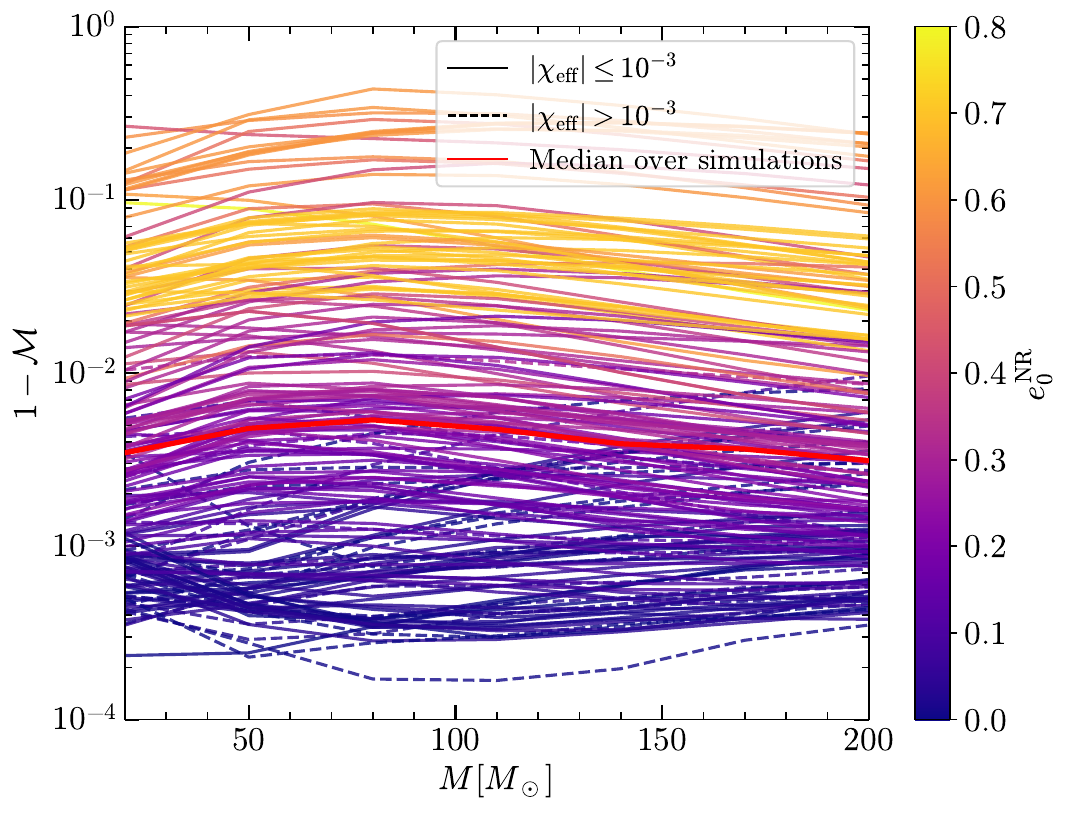}
    \caption{Strain mismatches of 
    {\tt IMRPhenomTEHM\_20} against 186 eccentric SXS simulations as a function of the total mass in the range $M\in[20,200]\,M_{\odot}$, for an inclination $\iota=\pi/2$. Each line corresponds to a different simulation, color-coded by the eccentricity given in the SXS metadata, $e_0^{\rm NR}$. Solid lines correspond to nonspinning simulations ($|\chi_{\rm eff}|\leq10^{-3}$), while dashed lines correspond to simulations with $|\chi_{\rm eff}|>10^{-3}$. The red line shows the median mismatch over all the simulations.}
    \label{fig:mismatch_strain}
\end{figure}

This analysis is performed over the same range of total masses as in the single-mode comparisons. 
For the lowest mass, the match is optimized over the coalescence time, the coalescence phase, the eccentricity and the mean anomaly, $\theta=\{t_c,\varphi_c,e_0,l_0\}$. The polarization angle enters only through the overall sign of the waveform, which we account for by taking the absolute value of the overlap. As for the $(2,0)$ mode only mismatches, the optimal values of the eccentricity and mean anomaly are computed only for the lowest mass in the set, and then fixed and used for all higher masses. Therefore, for those masses, the optimization is carried out only over the coalescence time and phase.

In Fig.~\ref{fig:mismatch_strain}, we present the full strain mismatches between the model and the same set of 186 NR simulations as above. In this case, an even clearer ordering of increasing mismatch with eccentricity is observed over the whole mass range. In contrast to the $(2,0)$ mode, the mismatches depend only weakly on the total mass. The median mismatch across all simulations remains at the $0.3$--$0.5\%$ level over the full range of total masses considered. For $e_0^{\rm NR}<0.40$ the median is $\sim0.2\%$, and the largest mismatch is $\sim4\%$. Mismatches above $10\%$ appear only for $e_0^{\rm NR}\geq0.40$, and mainly for unequal mass binaries: the simulations with $q=6$ and $q=10$ and $e_0^{\rm NR}\geq0.5$ reach mismatches of $\sim10$--$40\%$. In contrast, for comparable masses, the mismatches at these eccentricities mostly remain at the few-percent level. This behavior is expected, as the validity of the model is only assured up to $e_{\rm 10Hz}=0.40$.

\begin{figure}[htp]
\includegraphics[width=\columnwidth]{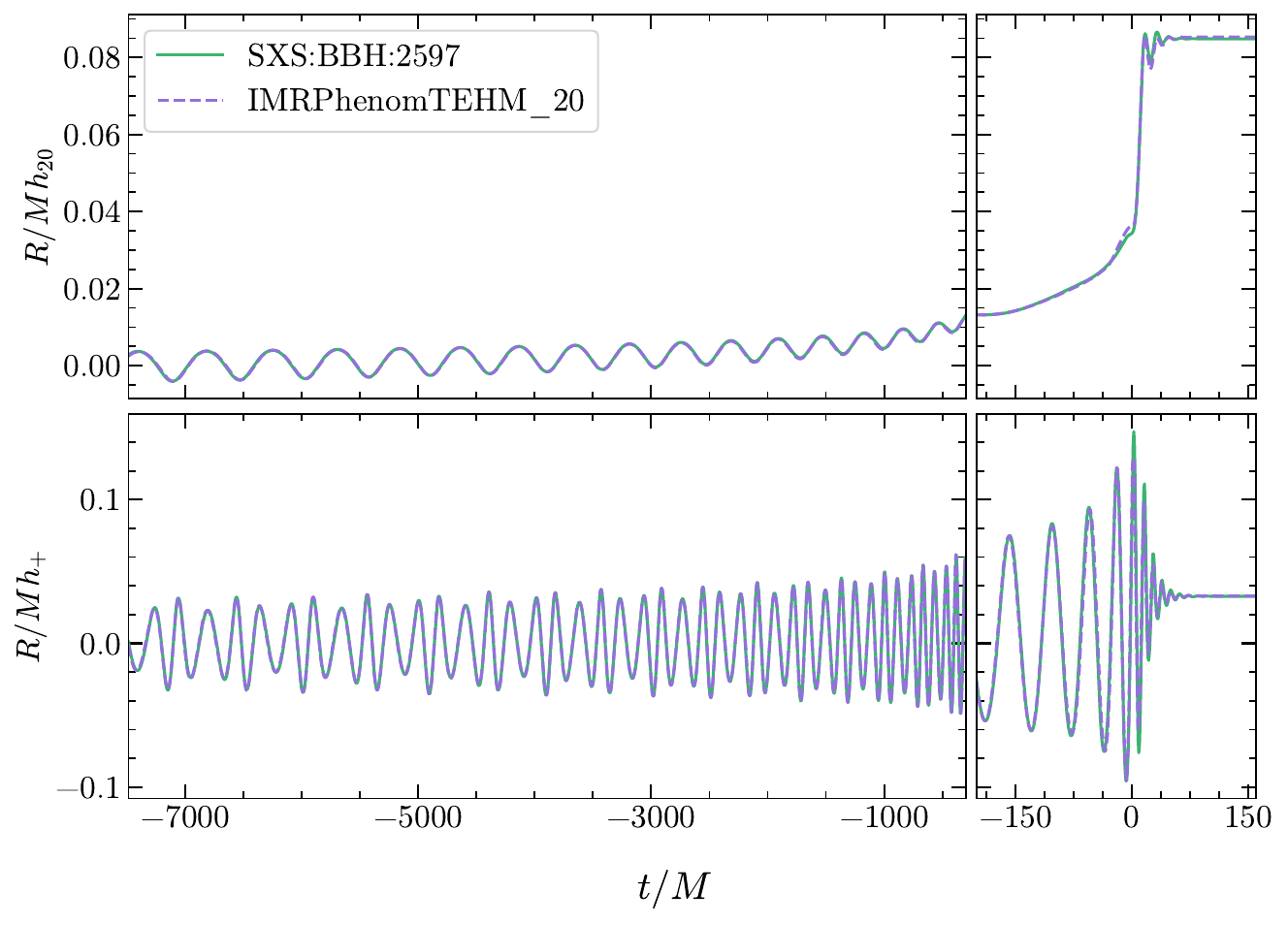}
    \caption{Comparison of the full $(2,0)$ mode (top panel) and the plus polarization at $\iota=\pi/2$ (bottom panel) between the NR waveform SXS:BBH:2597 (green, solid curve), a nonspinning, equal-mass simulation ($q=1$, $\chi_{1z}=\chi_{2z}=0$) with eccentricity $e^{\rm NR}_0=0.21$ and mean anomaly $l^{\rm NR}_0=2.15$ at its reference time, and the best-fit {\tt IMRPhenomTEHM\_20} waveform (purple, dashed curve). The model waveforms are obtained by minimizing the mismatch with the NR waveform at $M=20\,M_\odot$ over the eccentricity $e_0$ and mean anomaly $l_0$ of the model, together with the time shift (and, for the strain, the phase shift). See Sec.~\ref{sec:accuracy} for the details on the optimizations. The right panels show a zoom into the merger--ringdown stage. Both waveforms are shown in the convention of the SXS waveforms, in which the memory of the $(2,0)$ mode is positive.} 
    \label{fig:waveform20strain}
\end{figure}

Figure~\ref{fig:waveform20strain} shows the comparison of the model with an SXS simulation with $e_0^{\rm NR}=0.21$ and $l_0^{\rm NR}=2.15$, SXS:BBH:2597. In the top panel, the $(2,0)$ mode alone is compared, including all its contributions present in the model. In the bottom panel, we compare the plus polarization of the strain. Both for the SXS waveform and for the model, the strain is constructed with the mode content present in the model, i.e., $\{(2,\pm2),(2,\pm1),(2,0),(3,\pm3),(4,\pm4),(5,\pm5)\}$. We observe good agreement in both panels: at $M=20\,M_\odot$, the mass at which the eccentricity and mean anomaly of the model are fitted, the mismatches are $1.8\times10^{-3}$ for the $(2,0)$ mode and $2.5\times10^{-3}$ for the strain, typical of the simulations with similar eccentricity in Figs.~\ref{fig:mismatch_only20} and~\ref{fig:mismatch_strain}. The main difference is a small loss of accuracy in the amplitude of the strain just after the time of the merger ($t=0$). 

\subsubsection{Oscillatory memory contribution}
We have also assessed the impact of the oscillatory memory contributions in all the multipoles of {\tt IMRPhenomTEHM\_20} by repeating the mismatch calculations with and without them. As can be seen in Fig.~\ref{fig:h20_pn}, the oscillatory memory is the smallest contribution entering the $(2,0)$ mode (accounting for the factor $\times10$ used in those plots), so we do not expect a big impact on the results when neglecting this contribution in the multipoles of the model. 

For the $(2,0)$ mode, we optimize the eccentricity and mean anomaly with the oscillatory memory excluded. The best fit eccentricity changes by less than $10^{-3}$, and the median mismatch over all simulations is unchanged to within $0.1\%$ of its value at all total masses. The mismatch of individual simulations changes by less than $\sim2\%$ of its value in $90\%$ of the cases, and by at most $\sim4\%$. Including the oscillatory memory terms slightly worsens the mismatch in about $60$--$70\%$ of the simulations, mostly at moderate and high eccentricities, but by amounts that are negligible compared to the mismatch itself. For the strain, the effect is even smaller: at fixed eccentricity and mean anomaly, the mismatches change by less than $3\times10^{-4}$ of their value. The oscillatory memory is therefore a subdominant contribution to both the $(2,0)$ mode and the strain, and its inclusion does not affect any of the conclusions drawn from Figs.~\ref{fig:mismatch_only20} and~\ref{fig:mismatch_strain}.

\section{Computational efficiency}
\label{sec:benchmarks}
In this section we first describe the optimized implementation of {\tt IMRPhenomTHM} and {\tt IMRPhenomTEHM} in {\tt phenomxpy}~\cite{Garcia-Quiros:2025usi}, which applies to all the multipoles of the models, including the $(2,0)$ mode (Sec.~\ref{sec:optimizations}). We then quantify its computational cost and the extra cost of the $(2,0)$ mode (Sec.~\ref{sec:timings}).

\subsection{Optimized implementation}
\label{sec:optimizations}
All operations on the output time samples are just-in-time compiled with Numba~\cite{Lam:2015numba} and run serially on a single CPU core. Each requested mode and each eccentric harmonic is evaluated over the whole waveform, and no mode or harmonic is dropped. The optimizations fall into three classes: (i)~reformulations that evaluate the model in a few fused passes over the samples, which are exact up to round-off (relative differences $\lesssim10^{-11}$); (ii)~a reduction of the per-waveform setup cost; and (iii)~one controlled approximation, time domain multibanding, whose error is bounded in mismatch.

\paragraph{Fused evaluation of the modes.}
The polarizations are $h_+-ih_\times=\sum_{\ell m}h_{\ell m}(t)\,{}_{-2}Y_{\ell m}(\iota,\varphi)$, with eccentric modes of the form
\begin{equation}
\begin{split}
h_{\ell m} &= \left[A_{\ell m}\,e^{-i\phi_{\ell m}}
 + A^{\rm ecc}_{\ell m}\,e^{-i\frac{m}{2}\phi_{\rm orb}}\right] e^{-imW},\\
A^{\rm ecc}_{\ell m} & \propto x\sum_{n} H^{\ell m}_n\,e^{inl}
 - x_{\rm qc} H^{\ell m}(e=0),
\end{split}
\label{eq:hlm_ecc}
\end{equation}
where $\phi_{\rm orb}=2\lambda$ up to a constant offset, so that $\tfrac{m}{2}\phi_{\rm orb}=m\lambda$, $l$ is the mean anomaly and $W=\sum_k W_k\sin kl$ is the periodic part of the orbital phase. During the inspiral, $\phi_{\ell m}=\tfrac{m}{2}\phi_{22}+c_{\ell m}$, with $c_{\ell m}$ a constant. Defining the two phasors $u=e^{-i\phi_{22}/2}$ and $w=e^{-iW}$, every mode then follows from integer powers,
\begin{equation}
e^{-i\phi_{\ell m}} = u^{m}\,e^{-ic_{\ell m}}, \qquad e^{-imW} = w^{m}.
\label{eq:phasors}
\end{equation}
For the five modes $(2,2),(2,1),(3,3),(4,4),(5,5)$ this replaces 15 evaluations of $\cos$/$\sin$ per sample by two. Only the merger--ringdown samples of the higher modes evaluate their own phase.

The coefficients $H_n^{\ell m}$ and $W_k$ are cubic splines on a coarse grid of the secular dynamics. A single compiled pass evaluates, for each output sample: the splines; the table $e^{inl}$, $n\le 6$, shared by all modes; the harmonic sums by Horner's rule, with real and imaginary parts accumulated separately so that the loop vectorizes; the window and the products of Eq.~(\ref{eq:hlm_ecc}).

The PN inspiral amplitudes of all modes share $\sqrt{x}$, the powers of $x$ and $\log 16x$. Each mode is projected directly onto $h_+$ and $h_\times$, so no array of complex modes is stored. For a GW170817-like signal from $10\,$Hz ($4.7\times10^{6}$ samples), the peak memory usage (RAM) of {\tt IMRPhenomTEHM} falls from $5.0$ to $2.0\,$GB.

\paragraph{Setup.}
The secular equations for $(x,e,l,\lambda)$ are integrated by a compiled eighth-order Dormand--Prince (DOP853) integrator with $r_{\rm tol}=a_{\rm tol}=10^{-12}$. Its compiled right-hand side uses the analytic $\dot\omega_{22}$ of the inspiral ansatz. Between the $\sim100$ adaptive steps, the dynamics are read from the integrator's seventh-order dense output, which matches that of {\tt scipy}~\cite{2020SciPy-NMeth} to $3\times10^{-16}$. This makes the waveform insensitive to where the steps fall. The coarse-grid splines (a tridiagonal solve) and the $3\times3$ and $4\times4$ amplitude collocation systems are solved by compiled routines. The higher modes reuse the inspiral-phase coefficients of the $(2,2)$ mode.

\paragraph{Time domain multibanding.}
The cost of a time domain model scales with the number of samples of the output grid, which is set by the sampling rate and the waveform duration. However, during most of the inspiral, the modes vary on timescales much longer than the sampling interval. We exploit this with time domain multibanding~\cite{Vinciguerra:2017ngf,Garcia-Quiros:2020qlt}: the modes are evaluated on a sparse, nonuniform subset of the output grid and interpolated back onto it. The output grid is unchanged, so the multibanding is transparent to the user. It is only used for uniform grids of at least $2^{14}$ samples ($4$\,s at $4096$\,Hz), since for shorter waveforms the overhead of planning the nodes outweighs the savings.

The local spacing of the nodes is $\Delta t_j=2^{k_j}\Delta t$, with $\Delta t$ the sampling interval, and it can change between consecutive blocks. The modes are interpolated back with four-point Lagrange stencils. For a signal $\mathcal{A}e^{-i\Psi}$, the local interpolation error is $\delta_j\lesssim C\,(\Delta t_j R)^4$, with $R\simeq|\dot\Psi|+|\dot{\mathcal{A}}/\mathcal{A}|$. The stride $k_j$ is chosen so that, measured against the local amplitude, the mismatch induced by the interpolation stays below a tolerance $\epsilon$, with default value $\epsilon=10^{-4}$. For eccentric modes, each harmonic is weighted by its relative amplitude, $\rho_n=x|H^{\ell m}_n|/\left(x_{\rm qc}|H^{\ell m}(e=0)|\right)$, which gives the effective rate
\begin{equation}
\begin{split}
R_{\ell m}^4 &= b^4 + \sum_{n\neq0}\rho_n\left(b+|n||\dot l|\right)^4, \\
b &= \tfrac{m}{2}\omega_{22} + |\dot A_{\ell m}/A_{\ell m}| + \max\!\left(\tfrac{m}{2},1\right)|\dot W| .
\end{split}
\label{eq:mb_rate}
\end{equation}
This needs 2.4 times fewer nodes than sizing every mode for its highest harmonic at full amplitude. The merger--ringdown and the switch points of the $(2,0)$ ansatz are always sampled densely. Since projection and interpolation are both linear, the modes are summed at the nodes and only $h_+-ih_\times$ is interpolated, once.

\begin{figure}[htp]
\includegraphics[width=\columnwidth]{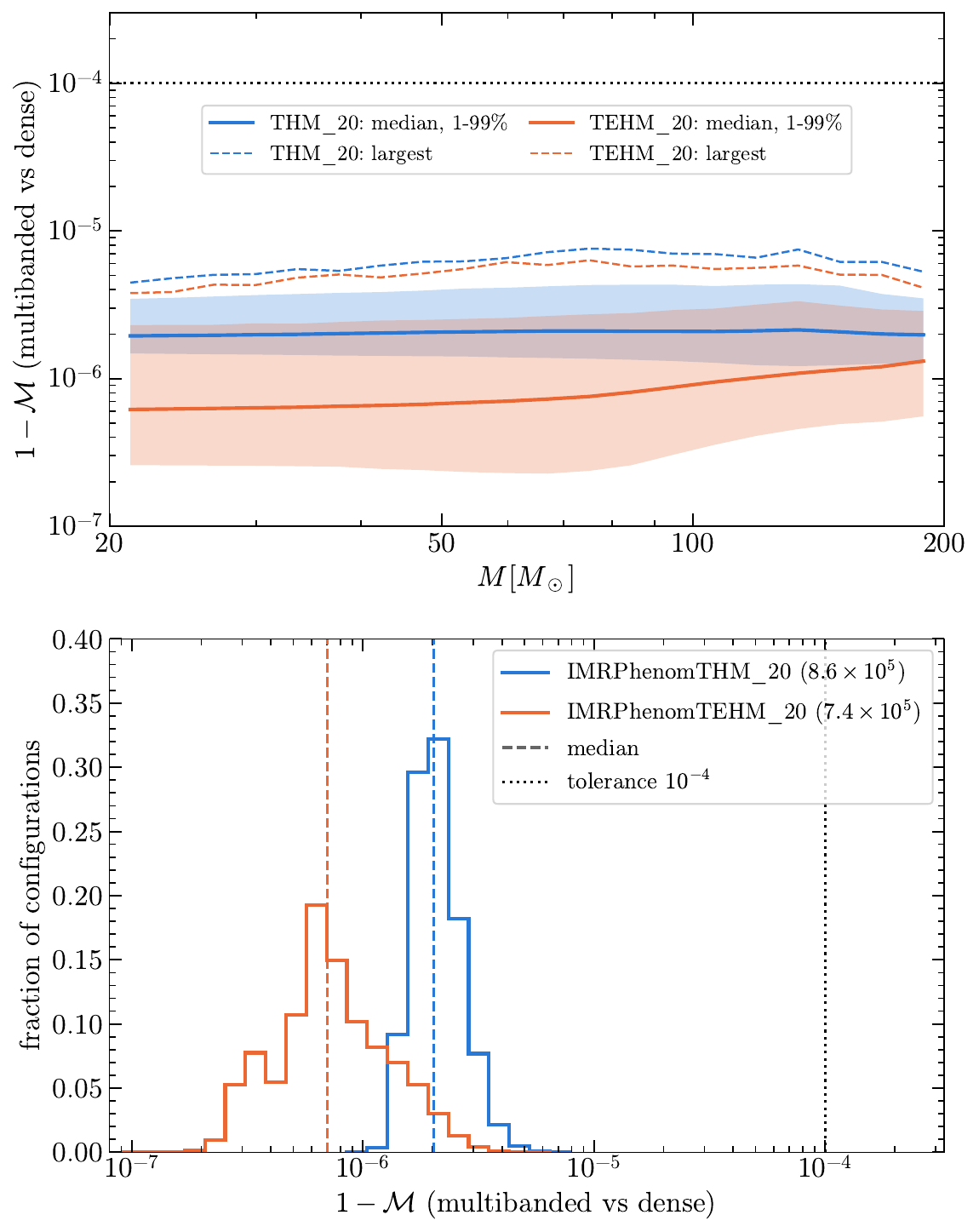}
    \caption{Mismatch between the polarizations of {\tt IMRPhenomTHM\_20} (blue) and {\tt IMRPhenomTEHM\_20} (orange) computed with time domain multibanding at the default tolerance $\epsilon=10^{-4}$ (dotted line) and without it, for $10^6$ random configurations of each model with the $(2,0)$ mode. Only the multibanded configurations are shown; the rest are identical to the dense evaluation. Top: median (solid line), $1$--$99\%$ range (band) and largest value (dashed line) of the mismatch in bins of total mass. Bottom: distribution of the mismatches, with their median values (dashed lines).}
    \label{fig:multiband_mismatch}
\end{figure}

To validate the multibanding, we compare the polarizations computed with and without it for $10^6$ random configurations of each of {\tt IMRPhenomTHM\_20} and {\tt IMRPhenomTEHM\_20}, choosing for the $(2,0)$ mode one of its three options randomly. The total mass is drawn log-uniformly in $[20,200]\,M_\odot$, the mass ratio uniformly in $[1,8]$, the aligned spins in $[-0.9,0.9]$, the inclination uniformly in $\cos\iota$ and the reference phase in $[0,2\pi)$. For {\tt IMRPhenomTEHM\_20}, also $e_{\rm 10Hz}\in[0,0.50]$ and a random mean anomaly. We use $f_{\rm min}=f_{\rm ref}=10$\,Hz and a sampling rate of $4096$\,Hz, and compute the mismatch of the frequency domain polarizations with the aLIGO PSD between $10$ and $1024$\,Hz, maximized over time and phase. Figure~\ref{fig:multiband_mismatch} shows the larger of the $h_+$ and $h_\times$ mismatches. All the mismatches lie more than an order of magnitude below the tolerance: the median is $2\times10^{-6}$ for {\tt IMRPhenomTHM\_20} and $7\times10^{-7}$ for {\tt IMRPhenomTEHM\_20}, and the largest values are $7.6\times10^{-6}$ and $6.3\times10^{-6}$, respectively. They depend only weakly on the total mass (see below for {\tt IMRPhenomTEHM\_20}) and are the same for the three options of the $(2,0)$ mode. The multibanding evaluates the modes on $\sim18$ ({\tt IMRPhenomTHM\_20}) and $\sim12$ ({\tt IMRPhenomTEHM\_20}) times fewer samples in the median. The remaining $14\%$ and $26\%$ of the configurations, respectively, have waveforms shorter than $2^{14}$ samples, so they are not multibanded and are identical to the dense evaluation.

The smaller fraction of multibanded {\tt IMRPhenomTEHM\_20} configurations is due to the shorter duration of eccentric signals from the same starting frequency, which places more of them below the $2^{14}$ sample threshold. The smaller mismatches of {\tt IMRPhenomTEHM\_20} have a related origin: the error comes from the interpolation between the nodes, and the oscillations that the eccentricity introduces in the amplitude and frequency of the modes require denser nodes than in the QC case, through the harmonic terms of Eq.~(\ref{eq:mb_rate}). This explains both the smaller sample reduction ($\sim12$ against $\sim18$) and the smaller error. The effect grows with the eccentricity: for $e_{10{\rm Hz}}<0.02$ the median sample reduction is $\sim19$ and the median mismatch $\sim2\times10^{-6}$, as for {\tt IMRPhenomTHM\_20}, while for $e_{\rm 10Hz}>0.20$ they are $\sim10$ and $\sim6\times10^{-7}$. This also explains why the median mismatch of {\tt IMRPhenomTEHM\_20} increases over the mass range: at high masses the most eccentric signals are often too short to be multibanded, so the multibanded configurations are dominated by low eccentricities. The gain in evaluation time is shown in Sec.~\ref{sec:timings}.

\paragraph{Phasor recurrence in the QC inspiral.}
For {\tt IMRPhenomTHM}, the multibanding has a second level in the inspiral. The phase $\phi_{22}$ and the mode amplitudes are smooth functions of time there. They are computed on a coarse subset of the nodes, with spacing $\Delta t_{\rm c}$ chosen so that the four-point interpolation error $|\phi_{22}^{(4)}|\,\Delta t_{\rm c}^4/24$ stays below $10^{-6}\,$rad, and are carried to the other nodes by Lagrange interpolation. On each coarse interval, $\phi_{22}$ is therefore a cubic polynomial. Along a run of nodes with constant spacing, its forward differences obey
\begin{equation}
\begin{split}
&\phi_{k+1} = \phi_k + \Delta^{(1)}_k,\qquad
\Delta^{(1)}_{k+1} = \Delta^{(1)}_k + \Delta^{(2)}_k,\\
&\Delta^{(2)}_{k+1} = \Delta^{(2)}_k + \Delta^{(3)},
\end{split}
\label{eq:fwd_diff}
\end{equation}
with $\Delta^{(3)}$ constant. The half-phasor $u_k=e^{-i\phi_k/2}$ then follows from complex products alone,
\begin{equation}
u_{k+1} = u_k\,r_k,\qquad r_{k+1} = r_k\,s_k,\qquad s_{k+1} = s_k\,\tau,
\label{eq:phasor_rec}
\end{equation}
where $r_k=e^{-i\Delta^{(1)}_k/2}$, $s_k=e^{-i\Delta^{(2)}_k/2}$ and $\tau=e^{-i\Delta^{(3)}/2}$. Each node then costs three complex multiplications instead of one evaluation of $\cos$ and $\sin$. Every mode is obtained from the shared phasor as $u_k^{m}$. The differences are computed from the polynomial coefficients, never by differencing phase values of order $10^{5}\,$rad, which would lose all significant digits to cancellation. The recurrence restarts at every coarse interval, at every change of stride, and after at most 64 nodes. The waveform then agrees with the direct evaluation to $9\times10^{-12}$ of its peak.

\paragraph{The $(2,0)$ mode.}
The eccentric oscillatory memory of the $(2,0)$ mode is a real sum $\sum_{k=-6}^{6}c_k e^{ikl}$, with $c_{-k}=c_k^*$. Only $k=0,\dots,6$ are evaluated, in one compiled pass that reuses $e^{il}$ and $x(t)$ from the $(2,2)$ mode. The DC memory, Eq.~(\ref{eq:memory_BMS}), is integrated on the multibanding nodes. The derivatives of the modes come from five-point (fourth-order) stencils, and each interval is integrated exactly for the cubic integrand. This is $3.3$ times faster at $M=20\,M_\odot$ than the second-order quadrature on the dense grid, and closer to the converged result.

\paragraph{Conditioning.}
The order-8 Butterworth zero-phase high-pass filter of the {\tt LALSimulation} conditioning~\cite{lalsuite} is applied to $h_+$ and $h_\times$ in a single compiled pass, in place, inside the zero-padded FFT buffer, with the filter design cached. Transforms of $2^{20}$--$2^{21}$ samples use one radix-2 step around {\tt pocketfft}. Both changes agree with the reference implementation to $\lesssim 5\times10^{-16}$ of the peak.

\subsection{Benchmarks}
\label{sec:timings}
Table~\ref{tab:timings} lists the evaluation times on a single core of the original and optimized implementations. The speed-up reaches $\sim10$ for {\tt IMRPhenomTHM} and $\sim50$--$70$ for {\tt IMRPhenomTEHM} at low masses. 

\begin{table}[t]
\centering
\begin{tabular}{lrrrr}
\hline\hline
 & \multicolumn{2}{c}{{\tt IMRPhenomTHM} (ms)} & \multicolumn{2}{c}{{\tt IMRPhenomTEHM} (ms)} \\
$M\,[M_\odot]$ & original & optimized & original & optimized \\
\hline
100 & 2.98 & 2.44 & 24.7 & 9.1 \\
10  & 161  & 15.3 & 1315 & 27.3 \\
BNS & 1567 & 133  & 11460 & 162 \\
\hline\hline
\end{tabular}
\caption{Single-core evaluation time of the time domain polarizations, in milliseconds, for a binary with $\eta=0.2$, $\chi_{1z}=0.30$, $\chi_{2z}=-0.20$, $\iota=1$, $e_0=0.10$, $f_{\min}=10\,$Hz, $4096\,$Hz sampling, and all modes in the models. The binary neutron star (BNS) row is a GW170817-like system ($M=2.73\,M_\odot$) from $10\,$Hz. Timings are single-threaded, on one core of an AMD Ryzen 7 PRO 7840U (Zen 4, up to 5.1 GHz), with Numba and BLAS restricted to one thread.} 
\label{tab:timings}
\end{table}

We now quantify the computational cost of the three options available for the $(2,0)$ mode in {\tt IMRPhenomTEHM\_20}: the full mode, its oscillatory contribution and its DC memory contribution. In practice, for example in Bayesian parameter estimation, the $(2,0)$ mode is always generated together with the rest of the modes of the model. We therefore measure its cost relative to the model without it.

\begin{figure}[htp]
\includegraphics[width=\columnwidth]{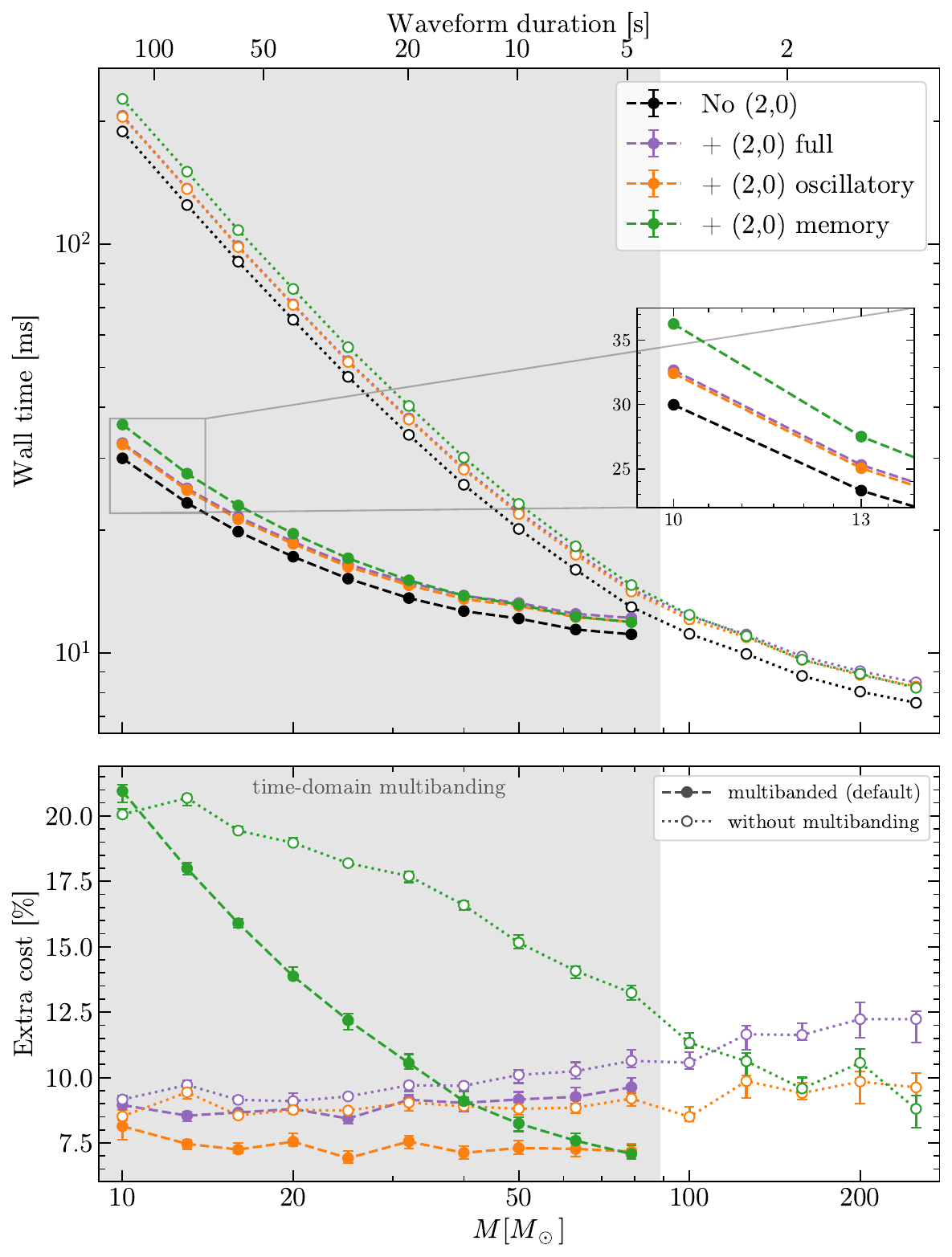}
    \caption{Computational cost of the $(2,0)$ mode options of {\tt IMRPhenomTEHM\_20} as a function of the total mass, with the waveform duration on the top axis for a BBH with $q=3$, $\chi_{1z}=0.40$, $\chi_{2z}=0.30$, $e_{10\rm Hz}=0.20$ and $l_{10\,\rm Hz}=1.2$, setting $f_{\rm min}=f_{\rm ref}=10$\,Hz and a sampling rate of $4096$\,Hz. Top panel: wall time to compute the polarizations without the $(2,0)$ mode and with each of its options, the inset zooms into the lowest masses. Bottom panel: extra cost of each option relative to the model without the $(2,0)$ mode. The shaded region marks the masses for which the default evaluation uses time domain multibanding (dashed lines, filled markers). Dotted lines with open markers show the evaluation without multibanding. Points and error bars show the median and the $68\%$ interval over 200 evaluations. Timings are obtained on a laptop with an Apple M3 Pro processor.}
    \label{fig:benchmarks}
\end{figure}

We consider a BBH with $q=3$, $\chi_{1z}=0.40$, $\chi_{2z}=0.30$, $e_{10\rm Hz}=0.20$ and $l_{10\,\rm Hz}=1.2$, with $f_{\rm min}=f_{\rm ref}=10$\,Hz and a sampling rate of $4096$\,Hz. We vary the total mass between $10$ and $250\,M_\odot$, which gives waveform durations between $\sim140$ and $\sim1$\,s. For each mass, we time the computation of the two polarizations with the modes $(\ell,|m|)=\{(2,2),(2,1),(3,3),(4,4),(5,5)\}$. We do this once without the $(2,0)$ mode and once with each of its three options. The oscillatory memory contributions of all modes are included in every configuration. The default evaluation uses time domain multibanding for $M\lesssim80\,M_\odot$, where the waveforms have at least $2^{14}$ samples, and for these masses we also report the timings without it. Each value is the median of 200 evaluations. The results are shown in Fig.~\ref{fig:benchmarks}.

As expected, the evaluation time grows with the waveform duration. Without the $(2,0)$ mode, it ranges from $\sim8$\,ms for the shortest waveform to $\sim30$\,ms for the longest one with multibanding, and $\sim190$\,ms without it. The full $(2,0)$ mode and its oscillatory contribution are both computed from closed form expressions, and they add to the cost $\sim10\%$, with little dependence on the total mass or on the use of multibanding (see bottom panel). The DC memory contribution behaves differently, because it requires the numerical integration of Eq.~(\ref{eq:memory_BMS}) over the $(2,\pm2)$, $(2,\pm1)$ and $(4,\pm4)$ modes. These modes are already computed for the polarizations, so the extra cost comes from the integration alone. Its relative weight grows with the waveform duration. For waveforms shorter than $\sim4$\,s the overhead is $\sim9$--$11\%$, comparable to the other two options, and it rises to $\sim20\%$ for the longest waveform. With multibanding, the integral is evaluated on the nodes, which for $16\,M_\odot\lesssim M\lesssim80\,M_\odot$ lowers the overhead from $13$--$20\%$ to $7$--$16\%$. For the longest waveform, both evaluations give $\sim20\%$.

In summary, for typical ground-based detector settings, adding the $(2,0)$ mode increases the evaluation cost of the model by $\lesssim12\%$ for the full mode and by up to $\sim20\%$ for the DC memory alone. With the default settings, the total cost stays below $\sim40$\,ms per waveform for all the masses considered. The absolute times depend on the hardware and software setup, but the relative costs shown in the bottom panel should depend much less on them.

\section{Parameter estimation studies}
\label{sec:PE}
In this section we assess the impact of the $(2,0)$ mode on the inference of the source parameters of eccentric BBHs. We compare the recovery of the parameters with four versions of {\tt IMRPhenomT} models: 
\begin{itemize}
    \item[a)] the QC {\tt IMRPhenomTHM} model,
    \item[b)] the QC  {\tt IMRPhenomTHM\_20} model, 
    \item[c)] the eccentric {\tt IMRPhenomTEHM} model,
    \item[d)] the eccentric {\tt IMRPhenomTEHM\_20} model with the oscillatory memory in all multipoles. 
\end{itemize}
We perform three different analyses: zero-noise model injections with the most physically complete version of the model {\tt IMRPhenomTEHM\_20} (Sec.~\ref{sec:modelinjections}), zero-noise injections of eccentric NR waveforms from the public SXS Catalog (Sec.~\ref{sec:NRinjections}), and the analysis of three GW events from GWTC-4.0 (Sec.~\ref{sec:realevents}).

All analyses use the {\tt Bilby} Bayesian inference library~\cite{bilby} through {\tt bilby\_pipe} \cite{bilby_pipe_paper}, with the two LIGO detectors, Hanford (H1) and Livingston (L1), with the likelihood analytically marginalized over the luminosity distance. 
The posterior is sampled with the nested sampler algorithm {\tt dynesty}~\cite{dynesty}  using the {\tt acceptance-walk} method, and each analysis combines two 
runs with independent random seeds. All runs use 1000 live points and 60 accepted steps per Markov chain. The eccentricity $e_{10\rm Hz}$ and mean anomaly $l_{10\rm Hz}$ of the eccentric models are defined at a reference frequency $f_{\rm ref}=10\,$Hz. 
We sample in chirp mass
$\mathcal{M}$, mass ratio $Q=m_2/m_1\le1$, aligned spins $\chi_{1z},\chi_{2z}$, 
luminosity distance $d_L$, inclination $\iota$, polarization angle $\psi$, phase $\phi$, sky position $(\alpha,\delta)$ and coalescence time, and, for the eccentric models, $e_{10\rm Hz}$ and $l_{10\rm Hz}$. For both the model and the NR injections we use the A+ design sensitivity~\cite{Sensitivitycurves}, since the $(2,0)$ mode is subdominant and it only becomes measurable at the high SNRs expected with this sensitivity.


We quantify the preference of one model over another with the Bayes factor, the ratio of their Bayesian evidences,
\begin{equation}
\label{eq:BF}
    \log_{10} \mathcal{B}^{\rm model_1}_{\rm model_2}=\log_{10} Z_{\rm model_1}-\log_{10} Z_{\rm model_2}.
\end{equation}
The evidence of a model, $Z=\int \mathcal{L}(d\,|\,\boldsymbol{\theta})\,\pi(\boldsymbol{\theta})\,d\boldsymbol{\theta}$, is the probability of the data $d$ under that model, i.e., its likelihood $\mathcal{L}$ averaged over the prior $\pi$ of its parameters $\boldsymbol{\theta}$. The Bayes factor therefore states how many times more probable the data are under model$_1$ than under model$_2$ and, if both models are assumed equally probable a priori, it equals their posterior odds. Positive values of $\log_{10}\mathcal{B}$ favor model$_1$ and negative values favor model$_2$. For example, $\log_{10}\mathcal{B}=2$ means that the data are 100 times more probable under model$_1$, which we take as the threshold for decisive evidence on the Jeffreys scale~\cite{Jeffreys1998}. Since the likelihood is averaged over the prior, the evidence also penalizes additional freedom: the eccentric models have two more parameters (eccentricity and mean anomaly) and are only favored if the improvement in the fit outweighs the larger prior volume. The models with and without the $(2,0)$ mode have the same parameters, so the Bayes factor between them directly measures whether the $(2,0)$ mode improves the fit to the data.

We compute the evidences with the nested sampler {\tt dynesty}~\cite{dynesty}. Nested sampling estimates $\ln Z$ from a finite number of live points, so the estimate has a statistical uncertainty: repeating the run with a different random seed would give a slightly different value. {\tt dynesty} provides the standard deviation of this estimate, $\sigma[\ln Z]$, which decreases as the number of live points increases. The evidences of the two models come from independent runs, so their variances, the squares of the standard deviations, add, and the uncertainty on the Bayes factor is
\begin{equation}
\sigma\!\left[\log_{10} \mathcal{B}^{\rm model_1}_{\rm model_2}\right] 
= \sqrt{\sigma^2\!\left[\log_{10} Z_{\rm model_1}\right] 
+ \sigma^2\!\left[\log_{10} Z_{\rm model_2}\right]},
\label{eq:BFerr}
\end{equation}
with $\sigma[\log_{10}Z]=\sigma[\ln Z]/\ln 10$. This uncertainty only accounts for the stochastic evaluation of the evidence, not for systematic errors such as inaccuracies of the waveform models. A Bayes factor comparable to its uncertainty is consistent with zero and indicates no preference between the two models.

\subsection{
Model injections}
\label{sec:modelinjections}
We first perform two zero-noise injection-recovery analyses in which the signal is generated with
{\tt IMRPhenomTEHM\_20}, i.e.,\ including the $(2,0)$ mode and the oscillatory memory, and recovered with 
versions a), b), c) and d). The two 
injected signals share all parameters except the eccentricity and the distance, and are chosen so that the $(2,0)$ mode is easier to measure. The binaries are observed edge-on, $\iota=\pi/2$, where the $(2,0)$ mode is largest, since it vanishes for face-on systems. They have nearly equal masses, for which the radiated energy, and hence the DC memory, is largest. Their total detector-frame mass of $100\,M_\odot$ places the merger and ringdown, where most of the $(2,0)$ mode builds up, in the most sensitive band of the detectors. Injection 1 has a high eccentricity, $e_{10\rm Hz}=0.40$, and Injection 2 a moderate one, $e_{10\rm Hz}=0.20$. Even edge-on, the $(2,0)$ mode carries only a few percent of the SNR. We therefore inject the signals in the two LIGO detectors (H1 and L1) with network optimal SNRs of $103$ and $195$, respectively, at which we expect the mode to become measurable. These values are above the SNR of GW250114\_082203, the loudest event observed so far~\cite{LIGOScientific:2025rid}, and will be reached more often by future detectors~\cite{Abac:2025saz,CE}. Table~\ref{tab:injections} lists all the parameters of the signals.
Since the recovery model {\tt IMRPhenomTEHM\_20} is the injected model, these analyses test the 
measurement of source properties in the absence of waveform systematics, and how much the eccentricity and the $(2,0)$ mode may 
bias 
both QC models and models without the $(2,0)$ mode.

The data have a duration of $8\,$s, are sampled at $4096\,$Hz and 
analyzed between $20$ and $2048\,$Hz, with the templates starting at $10\,$Hz in order to have the mode content up to the $\ell=4$ multipole in band at the likelihood integration frequency, 20 Hz. We also set $10$ Hz as 
the reference frequency of $e_{10\rm Hz}$ and $l_{10\rm Hz}$. 
For these injections, the prior is uniform in chirp mass for $\mathcal{M}\in[35,100]\,M_\odot$. For the mass ratio, $Q\in[0.125,1]$, we use the distribution that a prior uniform in component masses gives at fixed $\mathcal{M}$. Both component masses are restricted to $m_{1,2}\in[40,100]\,M_\odot$. The prior on $d_L\in[20,1000]\,$Mpc is uniform in comoving volume and source-frame time. Each aligned spin component $\chi_{1z,2z}$ is distributed as the projection along the orbital angular momentum of an isotropically oriented spin with magnitude uniform in $[0,0.99]$. For the eccentric models, the prior is uniform in $e_{10\rm Hz}\in[0,0.50]$ and $l_{10\rm Hz}\in[0,2\pi)$.

\begin{table}[ht]
\centering
\begin{tabular}{lcccc}
\hline \hline
 & \multicolumn{2}{c}{\textit{Model injections}} & \multicolumn{2}{c}{\textit{NR injections}} \\
\cline{2-3} \cline{4-5}
Parameter & Injection 1 & Injection 2 & SXS:BBH:1355 & SXS:BBH:1359 \\
\hline
$m_1\,[M_{\odot}]$       & 50.8       & 50.8       & 40.0       & 40.0       \\
$m_2\,[M_{\odot}]$       & 49.2       & 49.2       & 40.0       & 40.0       \\
$Q$                      & 0.97      & 0.97      & 1.0      & 1.0      \\
$\mathcal{M}\,[M_{\odot}]$ & 43.5     & 43.5       & 34.8       & 34.8       \\
$e_{\mathrm{10Hz}}$      & 0.40      & 0.20      & --         & --         \\
$l_{\mathrm{10Hz}}$      & 1.34       & 1.34       & --         & --         \\
$e_{\rm gw}^{\rm 20 Hz}$   & --         & --         & 0.06      & 0.11      \\
$l_{\rm gw}^{\rm 20 Hz}$   & --         & --         & 5.60       & 3.89       \\
$\chi_{1z}$              & -0.30     & -0.30     & 0.00      & 0.00      \\
$\chi_{2z}$              & -0.40     & -0.40     & 0.00      & 0.00      \\
$d_L\,[\mathrm{Mpc}]$    & 414        & 208        & 1216       & 1206       \\
$\iota\,[\mathrm{rad}]$ & $\pi/2$ & $\pi/2$ & $\pi/2$ & $\pi/2$ \\
$\phi\,[\mathrm{rad}]$   & 5.43       & 5.43       & 0.60      & 0.60      \\
$\psi\,[\mathrm{rad}]$   & 2.71       & 2.71       & 2.01       & 2.01       \\
$\alpha\,[\mathrm{rad}]$ & 2.77       & 2.77       & 4.06       & 4.06       \\
$\delta\,[\mathrm{rad}]$ & -0.49     & -0.49     & -0.69     & -0.69     \\
$\mathrm{SNR}_{\mathrm{net}}$    & 103      & 195      & 40      & 40      \\
\hline \hline
\end{tabular}
\caption{Injected parameters of the zero-noise injections: individual masses, mass ratio, chirp mass, eccentricity and mean anomaly, individual spin $z$ components, luminosity distance, inclination angle, 
reference phase, polarization angle, right ascension, declination and network optimal SNR. $e_{\mathrm{10Hz}}$ and $l_{\mathrm{10Hz}}$ are the model's eccentricity and mean anomaly at 10\,Hz. Since the NR waveforms start above 10\,Hz at this mass, their eccentricity and mean anomaly are given as the gauge-independent $e_{\mathrm{gw}}$ and $l_{\mathrm{gw}}$ of the $(2,2)$ mode at 20\,Hz.} 
\label{tab:injections}
\end{table}

\begin{figure*}[htp]
\includegraphics[width=0.9\textwidth]{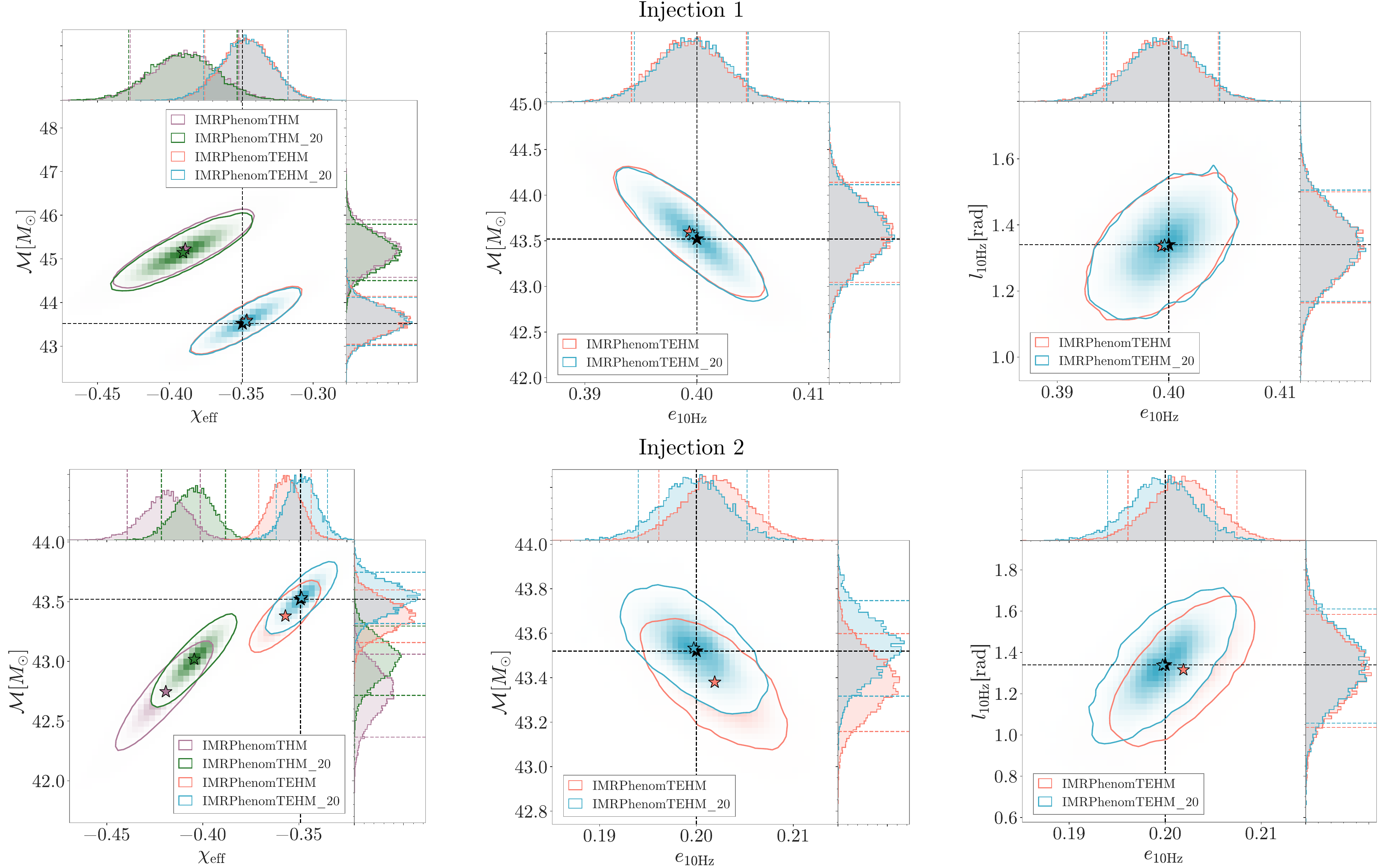}
\caption{Posterior distributions for the two zero-noise model injections with {\tt IMRPhenomTHM}, {\tt IMRPhenomTHM\_20}, {\tt IMRPhenomTEHM} and {\tt IMRPhenomTEHM\_20}. Both signals are generated with {\tt IMRPhenomTEHM\_20}. Top row: $e_{10\rm Hz}=0.40$ at $d_L=414$\,Mpc (network SNR $\simeq 103$). Bottom row: $e_{10\rm Hz}=0.20$ at $d_L=208$\,Mpc (network SNR $\simeq 195$). From left to right, the panels show the two-dimensional posteriors of $\chi_{\rm eff}$--$\mathcal{M}$ for the four models, and of $e_{10\rm Hz}$--$\mathcal{M}$ and $e_{10\rm Hz}$--$l_{10\,\rm Hz}$ for the eccentric models only. Contours enclose the 90\% credible regions, and the colored stars mark the medians. 
The black dashed lines and black star show the injected values.}
    \label{fig:model_injections}
\end{figure*}

Figure~\ref{fig:model_injections} shows the posterior distributions of the chirp mass, the effective spin, and the eccentricity and mean anomaly at $10\,$Hz for both injections. When the recovery model is the injected one, {\tt IMRPhenomTEHM\_20}, all parameters are recovered without biases. The QC models cannot reproduce the morphology of the eccentric signals and compensate for it with biased intrinsic parameters, especially through the degeneracy between eccentricity, chirp mass and effective spin. For Injection~1, {\tt IMRPhenomTHM} and {\tt IMRPhenomTHM\_20} overestimate the chirp mass by $1.6$--$1.7\,M_\odot$, excluding the injected value from the 90\% credible interval, and the injected effective spin lies just outside it. For Injection~2, whose higher SNR reduces the statistical uncertainty, both models underestimate the chirp mass and the effective spin, with the injected values well outside the 90\% credible intervals. Including the $(2,0)$ mode in the QC model reduces these biases from $0.77$ to $0.50\,M_\odot$ in the chirp mass and from $0.070$ to $0.055$ in the effective spin, but does not remove the bias caused by neglecting eccentricity. For Injection~1, it leaves the QC posteriors almost unchanged.

The eccentric model without the $(2,0)$ mode and the oscillatory memory, {\tt IMRPhenomTEHM}, recovers Injection~1 as well as {\tt IMRPhenomTEHM\_20}, with nearly identical posteriors. For Injection~2, its chirp mass and effective spin posteriors are shifted by about one standard deviation, still inside the 90\% credible intervals but close to their edges. The eccentricity is recovered with a median of $0.202$, only $0.002$ above the injected value. At network SNRs of $\sim200$, neglecting the $(2,0)$ mode therefore starts to shift the intrinsic parameters even when eccentricity is modeled.

The Bayes factors between the four models are listed in Table~\ref{tab:bayes_factors}. The eccentric models are overwhelmingly preferred for both injections, with $\log_{10}\mathcal{B}^{\rm TEHM}_{\rm THM}>240$, consistent with the large biases of the QC recoveries. When eccentricity is modeled, the $(2,0)$ mode is also identified. For Injection~2, $\log_{10}\mathcal{B}^{\rm TEHM\_20}_{\rm TEHM}=5.01\pm0.16$ is well above the threshold $\log_{10}\mathcal{B}=2$ for decisive evidence on the Jeffreys scale~\cite{Jeffreys1998}. For Injection~1, the $(2,0)$ mode has half the SNR of Injection~2 ($3.7$ against $7.4$), and $\log_{10}\mathcal{B}^{\rm TEHM\_20}_{\rm TEHM}=1.50\pm0.15$ still corresponds to strong evidence, even though neglecting the $(2,0)$ mode causes no visible bias in the parameters. The QC models identify the $(2,0)$ mode only for Injection~2, with $\log_{10}\mathcal{B}^{\rm THM\_20}_{\rm THM}=3.64\pm0.15$. For Injection~1, the $(2,0)$ mode of the QC templates does not improve the fit of the more eccentric signal, and $\log_{10}\mathcal{B}^{\rm THM\_20}_{\rm THM}=-0.23\pm0.13$.

\subsection{
Numerical relativity injections}
\label{sec:NRinjections}
To test the models against signals that they do not describe exactly, we inject two eccentric NR simulations of the SXS Catalog~\cite{Scheel:2025jct,Boyle:2019kee}, SXS:BBH:1355 and SXS:BBH:1359. They are equal-mass, nonspinning binaries with eccentricities $e_{\rm gw}^{\rm 20 Hz}=0.06$ and $e_{\rm gw}^{\rm 20 Hz}=0.11$, respectively, which we scale to a total detector-frame mass $M=80\,M_\odot$. We use the waveforms extrapolated to future null infinity with order $N=2$ and include all modes with $2\le\ell\le8$, $-\ell\le m\le\ell$, among them the $m=0$ modes, which contain the GW memory. The simulations in the latest version of this catalog include the memory contributions, which are added to the extrapolated waveforms using the BMS balance laws, as explained in~\cite{Mitman:2020bjf}. At $M=80\,M_\odot$ the $(2,2)$ mode of the simulations starts at about $18$ and $16\,$Hz, respectively. The signals are injected in zero noise with a network SNR of 40, computed in the frequency band of the analysis described below. The injected parameters are listed in Table~\ref{tab:injections}.


We inject the signals with inclination $\iota=\pi/2$ since, from the angular dependence of $^{-2}Y_{20}(\iota)$ (see Eq.~(\ref{Y20})), this is the most favorable configuration to measure the $(2,0)$ mode. Even so, the $(2,0)$ mode of both simulations has an SNR of only $1.2$, so we expect the memory not to be measurable, as for most current detections. These injections therefore test the recovery of the eccentric models for signals that they reproduce only approximately and in which the memory is too weak to be measured. In general, waveform models reproduce NR simulations more accurately for face-on 
rather than for edge-on systems, because the higher order modes, which are modeled less accurately than the dominant $(2,2)$ mode, are suppressed close to face-on.

Since the NR simulations are short, we start the likelihood integration at a higher frequency than for the model injections. The templates start at $10\,$Hz and therefore contain inspiral cycles from before the start of the simulations, which the injected signals lack. The data have a duration of $8\,$s, are sampled at $4096\,$Hz and are analyzed between $35$ and $2048\,$Hz, with the templates starting at $10\,$Hz. The priors are uniform in component masses with $\mathcal{M}\in[15,80]\,M_\odot$ and $Q\in[0.125,1]$, uniform in comoving volume and source-frame time with $d_L\in[50,5000]\,$Mpc, and uniform in $e_{10\rm Hz}\in[0,0.65]$ 
and $l_{10\rm Hz}\in[0,2\pi)$ for the eccentric models. The upper limit in eccentricity is higher than the one used for the model injections. There, the injected eccentricities lie well inside the restricted prior to avoid the high eccentricity region, where the model is less reliable. For the NR injections and the real events, the value of $e_{10\rm Hz}$ is not known in advance. For the NR simulations, the eccentricity is not defined in the same way as the model parameter and the NR waveforms do not extend down to $10\,$Hz. In our previous analysis of the real events~\cite{Xu:2025ajj}, the posteriors were railing against the upper limit of eccentricity. We therefore extend the prior to $0.65$ in both cases. We do not go beyond this value because the small-eccentricity expansions on which the model relies are not expected to be valid at higher eccentricities~\cite{Henry:2023tka,Ebersold:2019kdc}.


The eccentricity and mean anomaly of the model are not directly comparable to those of the NR simulations, since they are defined differently. We therefore compare them through the waveform defined eccentricity $e_{\rm gw}$ and mean anomaly $l_{\rm gw}$, computed with the {\tt gw\_eccentricity} package~\cite{Shaikh:2023ypz,Ramos-Buades:2022lgf} 
from the amplitude of the $(2,2)$ mode with the {\tt AmplitudeFits} method. 

\begin{figure*}[htp]
\includegraphics[width=0.9\textwidth]{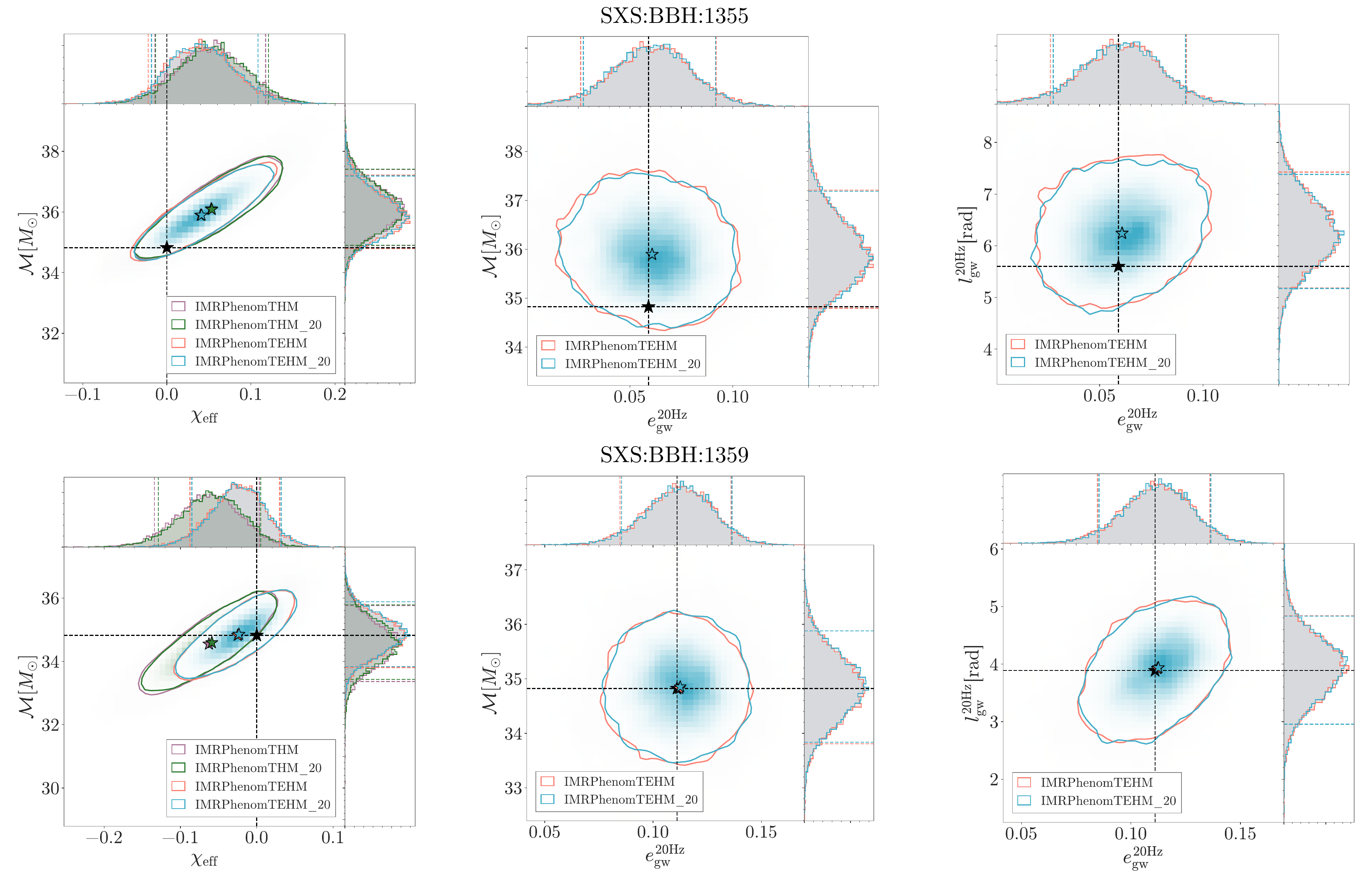}
\caption{Posterior distributions for the zero-noise injections of SXS:BBH:1355 (top) and SXS:BBH:1359 (bottom) at a network SNR of 40 with {\tt IMRPhenomTHM}, {\tt IMRPhenomTHM\_20}, {\tt IMRPhenomTEHM} and {\tt IMRPhenomTEHM\_20}. From left to right, the panels show the two-dimensional posteriors of $\chi_{\rm eff}$--$\mathcal{M}$ for the four models, $e_{\rm gw}$--$\mathcal{M}$ and $e_{\rm gw}$--$l_{\rm gw}$ at $20\,$Hz for the eccentric models. 
Since the mean anomaly is an angle, $l_{\rm gw}^{20\,{\rm Hz}}$ is shown on the $2\pi$-wide interval centered on the circular mean of its samples, so values above $2\pi$ are equivalent to $l_{\rm gw}^{20\,{\rm Hz}} - 2\pi$. Contours enclose the 90\% credible region and the colored stars mark the medians. The black dashed lines and black star show the injected values.}
\label{fig:NRinjections}
\end{figure*}

Figure~\ref{fig:NRinjections} shows the posteriors for these two injections, and Table~\ref{tab:bayes_factors} lists the corresponding $\log_{10}$ Bayes factors. All four models recover the injected chirp mass and effective spin of SXS:BBH:1359 within their 90\% credible intervals. For SXS:BBH:1355, the injected chirp mass lies at the lower edge of the 90\% credible intervals of all four models. The QC models show the same offset, so it is not related to eccentricity and most likely reflects residual differences between the models and the NR waveform. At this SNR, the eccentricity of the signals causes only small shifts in the QC recoveries. Compared to {\tt IMRPhenomTEHM\_20}, the QC chirp-mass posteriors move by $0.2$--$0.3\,M_\odot$, and the effective-spin posteriors by $0.01$ for SXS:BBH:1355 and $0.04$ for SXS:BBH:1359, at most about one standard deviation. The evidence, however, favors the eccentric models over the QC ones, and the preference grows with the eccentricity of the simulation, from $\log_{10}\mathcal{B}^{\rm TEHM}_{\rm THM}=0.84\pm0.12$ for SXS:BBH:1355 to $\log_{10}\mathcal{B}^{\rm TEHM}_{\rm THM}=6.19\pm0.12$ for SXS:BBH:1359. 

The eccentric models also recover the eccentricity of both simulations. For SXS:BBH:1355, {\tt IMRPhenomTEHM\_20} gives $e_{\rm gw}^{\rm 20 Hz}=0.060^{+0.030}_{-0.032}$, against the NR value $0.059$,
and $l_{\rm gw}^{20\,{\rm Hz}} = 6.24^{+1.14}_{-1.07}$ (modulo $2\pi$), against the NR value 5.60, so the mean anomaly is only loosely constrained at this small eccentricity. For SXS:BBH:1359, whose eccentricity is almost twice as large, it gives $e_{\rm gw}^{\rm 20 Hz}=0.113^{+0.024}_{-0.027}$ and $l_{\rm gw}^{\rm 20 Hz}=3.94^{+0.90}_{-0.98}$, against the NR values $0.111$ and $3.89$. {\tt IMRPhenomTEHM} gives nearly identical results, and for both simulations the injected values lie close to the medians of the eccentric posteriors.

Consistently with the literature~\cite{Lasky:2016knh,Hubner:2019sly,Boersma:2020gxx,Hubner:2021amk,Grant:2022bla}, at this SNR the $(2,0)$ mode and the oscillatory memory have no measurable impact. The Bayes factors between the models with and without the $(2,0)$ mode are $\log_{10}\mathcal{B}^{\rm TEHM\_20}_{\rm TEHM}=0.17\pm0.12$ and $0.29\pm0.13$ for the eccentric models, and $\log_{10}\mathcal{B}^{\rm THM\_20}_{\rm THM}=0.09\pm0.12$ and $0.21\pm0.12$ for the QC models, for SXS:BBH:1355 and SXS:BBH:1359, respectively. None of them clearly favors the presence of the $(2,0)$ mode, and the posteriors of the models with and without it are indistinguishable, with medians that differ by at most $0.04\,M_\odot$ in the chirp mass and $0.002$ in the eccentricity.

\subsection{Analysis of GWTC-4.0 events}
\label{sec:realevents}

We analyze three BBH events observed by the LIGO detectors during the first part of the fourth observing run (O4a) and published in the GWTC-4.0 catalog~\cite{LIGOScientific:2025hdt,LIGOScientific:2025zdk,LIGOScientific:2025slb,ligo_scientific_collaboration_and_virgo_2025_17014085,LIGO:2024kkz}: GW230712\_090405, GW231123\_135430~\cite{LIGOScientific:2025rsn} and GW231224\_024321. We select these events because previous analyses identified them as eccentric candidates and, for GW231224\_024321, also found some support for the $(2,0)$ mode. In the reanalysis of GWTC-4.0 with phenomenological models including eccentricity and spin precession of Ref.~\cite{Xu:2025ajj}, these three events favored the aligned-spin eccentric model {\tt IMRPhenomTEHM} over its QC counterpart {\tt IMRPhenomTHM}. 
\begin{itemize}
    \item GW230712\_090405 had the largest recovered eccentricity, $e_{10\rm Hz}=0.62^{+0.03}_{-0.39}$, with $\log_{10}\mathcal{B}^{\rm TEHM}_{\rm THM}=0.76\pm0.10$, and the eccentric analysis removed the bimodality of its QC chirp mass posterior. 
    \item GW231123\_135430 showed the highest preference for eccentricity in the catalog, $\log_{10}\mathcal{B}^{\rm TEHM}_{\rm THM}=2.60\pm0.15$ with $e_{10\rm Hz}=0.57^{+0.03}_{-0.05}$, although, as we discuss below, these values were affected by an issue in the conditioning of the eccentric waveforms. 
    \item GW231224\_024321 showed a moderate eccentricity, $e_{10\rm Hz}=0.20^{+0.07}_{-0.14}$, and was the only one of the three in which the eccentric model was also favored over the QC precessing model {\tt IMRPhenomTPHM}, with $\log_{10}\mathcal{B}^{\rm TEHM}_{\rm THM}=0.30\pm0.11$ and $\log_{10}\mathcal{B}^{\rm TEHM}_{\rm TPHM}=0.43\pm0.11$. In the cumulative search for the $(2,0)$ mode over GWTC-4.0~\cite{Rossello-Sastre:2026gah}, GW231224\_024321 was also among the events with a positive Bayes factor for the $(2,0)$ mode, $\log_{10}\mathcal{B}^{\rm THM\_20}_{\rm THM}=0.13\pm0.10$. 
\end{itemize}
None of this evidence is conclusive: for GW231123\_135430 the preference for eccentricity disappears against the precessing hypothesis, the eccentricity of GW230712\_090405 depends on the reference frequency, and a single event $(2,0)$ Bayes factor of this size is not significant. Still, these are the most promising candidates in GWTC-4.0 to test whether a model that includes both eccentricity and the $(2,0)$ mode, {\tt IMRPhenomTEHM\_20}, changes these conclusions.

We analyze the three events with {\tt IMRPhenomTEHM\_20} and compare the results with those of the other aligned-spin, time domain phenomenological models {\tt IMRPhenomTHM}, {\tt IMRPhenomTHM\_20} and {\tt IMRPhenomTEHM}.
We use the strain data from the Gravitational Wave Open Science Center (GWOSC)~\cite{LIGOScientific:2025snk} with the same settings as \cite{Xu:2025ajj,Rossello-Sastre:2026gah}. 
For GW230712\_090405 we analyze $16\,$s of data sampled at $4096\,$Hz between $20$ and $1792\,$Hz; for GW231123\_135430, $8\,$s sampled at $1024\,$Hz between $20$ and $448\,$Hz; and for GW231224\_024321, $32\,$s sampled at $4096\,$Hz up to $1792\,$Hz, from $20\,$Hz in LIGO Livingston and from $40\,$Hz in LIGO Hanford. The eccentric waveforms are generated from $10\,$Hz with a reference frequency of $10\,$Hz, with uniform priors $e_{10\rm Hz}\in[0,0.65]$ and $l_{10\rm Hz}\in[0,2\pi)$, and the sampler settings are those of the NR injections.

\begin{table*}
\centering
\begin{tabular}{llcccc}
\hline\hline
 & & $\log_{10}\mathcal{B}^{{\rm TEHM\_20}}_{{\rm TEHM}}$ & $\log_{10}\mathcal{B}^{{\rm TEHM}}_{{\rm THM}}$ & $\log_{10}\mathcal{B}^{{\rm TEHM\_20}}_{{\rm THM\_20}}$ & $\log_{10}\mathcal{B}^{{\rm THM\_20}}_{{\rm THM}}$ \\
\hline
\multirow{2}{*}{\textit{Model injections}}
 & Injection 1 & $1.50 \pm 0.15$ & $341.97 \pm 0.14$ & $343.71 \pm 0.14$ & $-0.23 \pm 0.13$ \\
 & Injection 2 & $5.01 \pm 0.16$ & $241.89 \pm 0.16$ & $243.26 \pm 0.16$ & $3.64 \pm 0.15$ \\
\hline
\multirow{2}{*}{\textit{NR injections}}
 & SXS:BBH:1355 & $0.17 \pm 0.12$ & $0.84 \pm 0.12$ & $0.92 \pm 0.12$ & $0.09 \pm 0.12$ \\
 & SXS:BBH:1359 & $0.29 \pm 0.13$ & $6.19 \pm 0.12$ & $6.27 \pm 0.12$ & $0.21 \pm 0.12$ \\
\hline
\multirow{3}{*}{\textit{GWTC-4.0 events}}
 & GW230712\_090405 & $0.05 \pm 0.10$ & $0.76 \pm 0.10$ & $0.78 \pm 0.10$ & $0.02 \pm 0.09$ \\
 & GW231123\_135430 & $0.10 \pm 0.11$ & $1.26 \pm 0.11$ & $1.39 \pm 0.11$ & $-0.04 \pm 0.10$ \\
 & GW231224\_024321  & $-0.33 \pm 0.10$ & $0.46 \pm 0.11$ & $0.00 \pm 0.10$ & $0.13 \pm 0.10$ \\
\hline\hline
\end{tabular}
\caption{
Bayes factors between the four recovery models for the zero-noise model injections, the zero-noise NR injections at network SNR 40 and three GWTC-4.0 events. All quoted values are $\log_{10}\mathcal{B}^{\rm model_1}_{\rm model_2}$, as defined in Eq.~(\ref{eq:BF}). Positive values favor the model in the numerator. Uncertainties are the nested sampling evidence errors added in quadrature as defined in Eq.~(\ref{eq:BFerr}).}
\label{tab:bayes_factors}
\end{table*}

\begin{figure*}[htp]
\includegraphics[width=0.9\textwidth]{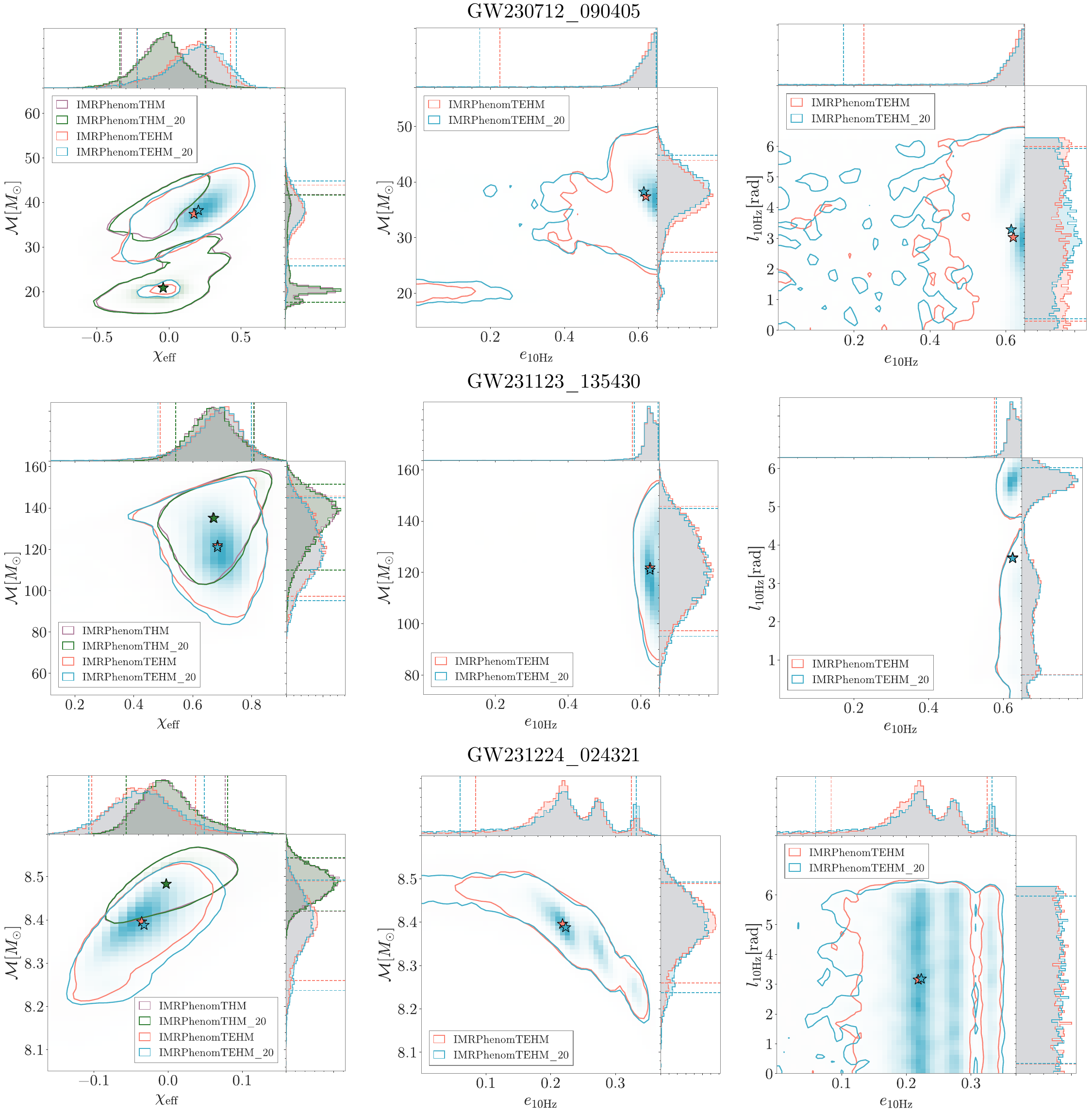}
\caption{Posterior distributions for GW230712\_090405 (top), GW231123\_135430 (middle) and GW231224\_024321 (bottom) with {\tt IMRPhenomTHM}, {\tt IMRPhenomTHM\_20}, {\tt IMRPhenomTEHM} and {\tt IMRPhenomTEHM\_20}. From left to right, the panels show the two-dimensional posteriors of $\chi_{\rm eff}$--$\mathcal{M}$ for the four models, and $e_{10\rm Hz}$--$\mathcal{M}$ and $e_{10\rm Hz}$--$l_{10\rm Hz}$ for the eccentric models, where $e_{10\rm Hz}$ and $l_{10\rm Hz}$ are the eccentricity and mean anomaly of the model at the reference frequency of $10\,$Hz. Contours enclose the 90\% credible region and the colored stars mark the medians.}
\label{fig:GWevents}
\end{figure*}

In Table~\ref{tab:bayes_factors} we show the Bayes factors and Fig.~\ref{fig:GWevents} shows the posterior distributions. None of the three events shows evidence for the $(2,0)$ mode and the posteriors obtained with and without this mode are practically indistinguishable for all the events. This is expected: the network matched-filter SNRs of these events,  $\sim9$, $20$ and $13$ for GW230712\_090405, GW231123\_135430 and  GW231224\_024321, respectively, 
are well below the SNR of the NR injections of Sec.~\ref{sec:NRinjections}, for which $\log_{10}\mathcal{B}^{\rm TEHM\_20}_{\rm TEHM}\leq0.29$ already. In particular, the small preference of GW231224\_024321 for the $(2,0)$ mode found with the QC models is not reproduced once eccentricity is included. Including the $(2,0)$ mode does not change the conclusions on eccentricity: GW230712\_090405 and GW231123\_135430 favor the eccentric models both with and without the mode, while GW231224\_024321 shows no significant preference in either case. For two of the events, $\log_{10}\mathcal{B}^{\rm TEHM}_{\rm THM}$ differs from the value in Ref.~\cite{Xu:2025ajj}. For GW231123\_135430, the difference comes from an issue, since corrected, in the conditioning of the time domain waveforms. Before the Fourier transform, the start of the waveform is tapered in two stages: a Hann window whose length is set by the QC estimate of the inspiral time below $f_{\rm min}$, followed by a taper over one cycle at $f_{\rm min}$. Both are meant to act only on the part of the waveform below $f_{\rm min}$. Eccentric inspirals are, however, much shorter than the QC estimate, so for high eccentricities and high total masses both tapers extended into the analyzed frequency band. For GW231123\_135430 ($e_{10\rm Hz}\simeq 0.6$, detector-frame total mass $\sim 350\,M_\odot$), each taper was longer than the whole template above $10\,$Hz, so most of the eccentric inspiral was suppressed. The resulting posteriors were biased (e.g., toward lower luminosity distances), and the evidence for the eccentric models was overestimated, since a down-weighted inspiral is barely penalized when it disagrees with the data. In this work, both tapers act only on the part of the waveform below $f_{\rm min}$, which reduces $\log_{10}\mathcal{B}^{\rm TEHM}_{\rm THM}$ from $2.60$ to $1.26$. This issue only affects signals that combine high eccentricity with high total mass. We have checked its impact on the {\tt IMRPhenomTEHM} analyses of all the events of Ref.~\cite{Xu:2025ajj} by comparing, for samples of their posteriors, the waveforms obtained with the original and with the corrected conditioning. No other event is affected as strongly as GW231123\_135430: for most events the two templates only differ in the high-eccentricity tail of the posterior. Since repeating all these analyses is beyond the scope of this project, we leave it as future work. For GW231224\_024321, the difference arises because we evaluate the evidences of all models on their common prior range, which accounts for the wider priors of the eccentric analyses.

For GW230712\_090405, the QC posteriors of the detector-frame chirp mass are bimodal, with modes at $\mathcal{M}\approx20\,M_\odot$ and $\approx37\,M_\odot$. Both eccentric models strongly suppress the low-mass mode and find $\mathcal{M}=37.4^{+6.5}_{-10.0}\,M_\odot$ ({\tt IMRPhenomTEHM}) and $38.2^{+6.6}_{-12.4}\,M_\odot$ ({\tt IMRPhenomTEHM\_20}), together with a positive median value of the effective spin, $\chi_{\rm eff}=0.17^{+0.25}_{-0.40}$ and $0.20^{+0.26}_{-0.42}$. The eccentricity posteriors peak close to the upper edge of the prior, $e_{10\rm Hz}=0.62^{+0.03}_{-0.39}$ and $0.61^{+0.03}_{-0.44}$, with a long tail toward low eccentricities, and the mean anomaly is unconstrained. At a network SNR of $\approx9$, these results are consistent with a QC signal.

For GW231123\_135430, the eccentric posteriors obtained with the corrected waveform conditioning are much closer to the QC ones than those of Ref.~\cite{Xu:2025ajj}. The detector-frame total mass, $M\approx350\,M_\odot$, the effective spin, $\chi_{\rm eff}=0.68^{+0.12}_{-0.19}$ (against $0.67^{+0.14}_{-0.13}$ for {\tt IMRPhenomTHM}), and the luminosity distance, $d_L=3.4^{+1.8}_{-1.5}\,$Gpc (against $4.1^{+1.9}_{-1.6}\,$Gpc), all agree with the QC values, while the chirp mass is lower, $\mathcal{M}=122^{+24}_{-25}\,M_\odot$ against $135^{+16}_{-25}\,M_\odot$, with more unequal masses. Both eccentric models give $e_{10\rm Hz}=0.62^{+0.02}_{-0.05}$, piling up against the upper edge of the prior, and a bimodal mean anomaly. For such a massive system only a few cycles before merger are in band. In this regime the PN description of the eccentric inspiral is expected to break down, and so are the small-eccentricity expansions the model relies on: the eccentric corrections to the mode amplitudes are truncated at $\mathcal{O}(e^6)$. We therefore do not interpret this value as a measurement of the eccentricity. Rather, it indicates that the extra freedom of the eccentric templates helps to fit a very short signal. 

For GW231224\_024321, both eccentric models find a moderate eccentricity, $e_{10\rm Hz}=0.22^{+0.11}_{-0.13}$ ({\tt IMRPhenomTEHM}) and $0.22^{+0.11}_{-0.16}$ ({\tt IMRPhenomTEHM\_20}), with a multimodal posterior and an unconstrained mean anomaly. The eccentricity is anticorrelated with the chirp mass, which shifts from $8.48^{+0.06}_{-0.06}\,M_\odot$ in the QC analyses to $8.40^{+0.09}_{-0.14}\,M_\odot$, and the effective spin moves slightly to negative values, $\chi_{\rm eff}=-0.04^{+0.07}_{-0.07}$ against $0.00^{+0.08}_{-0.05}$. 

In summary, {\tt IMRPhenomTEHM\_20} finds no evidence for the $(2,0)$ mode in any of the three events, and the inclusion of this mode leaves the parameter estimates and the conclusions on eccentricity unchanged. None of the events shows decisive evidence for eccentricity.

To identify which part of the $(2,0)$ mode drives these Bayes factors across all the injections and real events analyses, we compare {\tt IMRPhenomTEHM\_20} with variants of the model in which the $(2,0)$ mode contains only one of its contributions: the DC memory, the oscillatory contribution, which is concentrated in the merger--ringdown, or the eccentric post-Newtonian corrections. Instead of performing new analyses, we compute the Bayes factors of these variants by reweighting posterior samples. We use $2000$ samples of the {\tt IMRPhenomTEHM\_20} runs and of the {\tt IMRPhenomTEHM} runs, with the same data as in the analyses. As a check, reweighting the {\tt IMRPhenomTEHM\_20} posteriors to {\tt IMRPhenomTEHM} reproduces the Bayes factors of Table~\ref{tab:bayes_factors}. Against {\tt IMRPhenomTEHM}, the oscillatory contribution alone gives $\log_{10}\mathcal{B}=1.36$ and $4.39$ for injections~1 and 2, and the DC memory alone $0.64$ and $2.02$, compared with $1.50$ and $5.01$ for the full $(2,0)$ mode. For SXS:BBH:1355 and SXS:BBH:1359, the oscillatory contribution alone gives $0.13$ and $0.23$, and the DC memory alone $0.06$ in both cases, compared with $0.17$ and $0.29$ for the full mode. Most of the evidence for the $(2,0)$ mode therefore comes from its oscillatory merger--ringdown contribution rather than from the DC memory. Although its amplitude is smaller than that of the final memory, it oscillates at the ringdown frequencies, where the detectors are most sensitive, while the DC memory builds up mostly at low frequencies. The contributions are not additive, since they partly carry the same information and are partly degenerate with the other source parameters. The eccentric corrections do not contribute measurably in any of our analyses ($|\log_{10}\mathcal{B}|\leq0.01$), and for the three GWTC-4.0 events all the contributions are negligible.

\subsection{Computational cost}
\label{sec:pe_cost}

In Table~\ref{tab:pe_cost} we present the wall time that each run takes with the optimized version of {\tt phenomxpy}\footnote{Commit {\tt fda94eda}. The implementation of the {\tt IMRPhenomTEHM\_20} model will be made publicly available soon in {\tt phenomxpy.}} 
on one node of the Talaia supercomputer~\cite{talaia}, 
with 192 cores. With the QC models, the analyses take between $\sim2$ and $\sim18\,$h, and with the eccentric models between $\sim5\,$h and $\sim2.5$ days. The eccentric models are 2.2--3.4 times more expensive than their QC counterparts. Each likelihood evaluation costs 1.4--2.3 times more, since the eccentric dynamics has to be solved for every template. 
Furthermore, the sampler needs 8--56\% more likelihood evaluations for the eccentric models: the two additional eccentric parameters increase the number of nested-sampling iterations, and the more complicated likelihood structure lengthens the MCMC chains used to draw each new live point. For GW231224\_024321 the eccentric runs need 2.2--2.5 times more evaluations, because of the strong anticorrelation between chirp mass and eccentricity in their posteriors.  Including the $(2,0)$ mode increases the wall time by at most $\sim25\%$. GW231224\_024321 is the most expensive event, with a detector-frame total mass of $\sim20\,M_\odot$, and its eccentric analyses take $\sim2.5$ days. 
All the analyses in this work can therefore be performed on a single node per run, in around a day for the injections and the more massive events, and in a few days for long, low mass signals demonstrating the computational efficiency of the {\tt IMRPhenomTEHM\_20} model. 

\begin{table*}
\centering
\begin{tabular}{llcccc}
\hline\hline
 & & {\tt IMRPhenomTHM} & {\tt IMRPhenomTHM\_20} & {\tt IMRPhenomTEHM} & {\tt IMRPhenomTEHM\_20} \\
\hline
\multirow{2}{*}{\textit{Model injections}}
 & Injection 1 & 11\,h\,08\,min & 13\,h\,02\,min & 27\,h\,51\,min & 28\,h\,42\,min \\
 & Injection 2 & 13\,h\,44\,min & 16\,h\,50\,min & 32\,h\,45\,min & 36\,h\,21\,min \\
\hline
\multirow{2}{*}{\textit{NR injections}}
 & SXS:BBH:1355 & 8\,h\,43\,min & 9\,h\,36\,min & 20\,h\,38\,min & 22\,h\,52\,min \\
 & SXS:BBH:1359 & 8\,h\,17\,min & 9\,h\,58\,min & 22\,h\,09\,min & 24\,h\,22\,min \\
\hline
\multirow{3}{*}{\textit{GWTC-4.0 events}}
 & GW230712\_090405 & 5\,h\,26\,min & 6\,h\,52\,min & 14\,h\,29\,min & 17\,h\,06\,min \\
 & GW231123\_135430 & 2\,h\,14\,min & 2\,h\,09\,min & 5\,h\,18\,min & 6\,h\,05\,min \\
 & GW231224\_024321 & 17\,h\,23\,min & 17\,h\,30\,min & 56\,h\,34\,min & 59\,h\,08\,min \\
\hline\hline
\end{tabular}

\caption{Wall time of the PE runs with the {\tt fda94eda} version of {\tt phenomxpy} on one node of the Talaia supercomputer (two AMD EPYC 9655 processors, 192 cores).}
\label{tab:pe_cost}
\end{table*}

\section{Conclusions}
\label{sec:conclusions}
We have presented {\tt IMRPhenomTEHM\_20}, an extension of the eccentric, aligned-spin, time domain model {\tt IMRPhenomTEHM} that includes the $(\ell=2,m=0)$ 
spin-weighted spherical harmonic mode. The model builds on the QC $(2,0)$ mode of {\tt IMRPhenomTHM\_20}, to which we add eccentric PN corrections for the instantaneous, tail and oscillatory memory contributions during the inspiral, while the merger--ringdown is described by the QC baseline. 
The DC memory contribution is computed from the BMS balance laws, instead of PN expressions restrictive in parameter space, by integration of the eccentric multipoles in the {\tt IMRPhenomTEHM} model. As in the QC model, the $(2,0)$ mode can be generated in full, or with only its oscillatory, or only its DC memory contribution.

In the QC limit, the full mode and its oscillatory contribution agree well with {\tt IMRPhenomTHM\_20}, and the DC memory reaches mismatches of $\lesssim10^{-4}$ for mass ratios up to $q=10$ and any value of the individual spin components. 
Against 186 eccentric, nonprecessing SXS simulations, the median mismatch of the $(2,0)$ mode stays below $0.5\%$ between $20$ and $200\,M_\odot$, and 
for the edge-on strain at $0.3$--$0.5\%$. The largest mismatches appear for unequal mass binaries with $e_0^{\rm NR}\gtrsim0.40$, beyond the region where {\tt IMRPhenomTEHM} is valid, and, at high masses, for nearly QC systems with large aligned spins, where the error is dominated by the QC merger--ringdown of the $(2,0)$ mode. The oscillatory memory contributions are negligible both for the $(2,0)$ mode and for the strain. The main limitation of the DC memory is the absence of the $(3,\pm2)$ mode in the model: through its cross term with the $(2,\pm2)$ mode in the balance law, its omission underestimates the final memory by $\sim10\%$ for typical configurations of the SXS set, from $\sim3\%$ for unequal mass binaries with anti-aligned spins to $\sim18\%$ for comparable mass binaries with large aligned spins, which form rapidly spinning remnants. The eccentric modes of {\tt IMRPhenomTEHM} capture most of the eccentricity dependence of the memory, which the QC modes miss for $e_0^{\rm NR}\gtrsim0.40$.

We have also presented an optimized implementation of {\tt IMRPhenomTHM} and {\tt IMRPhenomTEHM} in {\tt phenomxpy}, which evaluates all the modes and eccentric harmonics in a few fused, compiled passes over the samples, reduces the per-waveform setup cost, and applies time domain multibanding to all the multipoles. The reformulations are exact up to round-off, while the multibanding reduces the number of samples at which the modes are evaluated by factors of $\sim12$--$18$, with mismatches with respect to the dense evaluation below $10^{-5}$. As a result, the single-core evaluation of {\tt IMRPhenomTEHM} is $\sim50$--$70$ times faster than the original implementation at low masses, and that of {\tt IMRPhenomTHM} $\sim10$ times faster. Adding the full $(2,0)$ mode increases the cost of the waveform by $\lesssim12\%$, and its DC memory contribution alone, which requires a numerical integration, by up to $\sim20\%$, with a total cost below $\sim40\,$ms per waveform with the default settings. {\tt IMRPhenomTEHM\_20} is therefore well suited for parameter estimation of eccentric signals with memory: with the optimized implementation, the eccentric analyses of this work take between $\sim5\,$h and $\sim2.5\,$days per run on a single node with 192 cores.

Our parameter estimation studies 
illustrate when the $(2,0)$ mode matters for eccentric signals. In zero-noise injections of {\tt IMRPhenomTEHM\_20} at network SNRs of $\sim100$ and $\sim200$, it is identified, with $\log_{10}\mathcal{B}^{\rm TEHM\_20}_{\rm TEHM}=1.50$ and $5.01$, even when neglecting it causes no visible bias. At the higher SNR, however, the eccentric model without it already shifts the intrinsic parameters, so the $(2,0)$ mode becomes relevant for PE and not only for the detection of the memory. 
In both injections, the QC models compensate for the missing eccentricity through its degeneracy with the chirp mass and the effective spin, and both parameters are biased, with the injected values outside the $90\%$ credible intervals: the chirp mass is overestimated by $\sim1.7\,M_\odot$ for Injection 1 and underestimated by $\sim0.5$--$0.8\,M_\odot$ for Injection 2, and the effective spin is underestimated by $\sim0.04$ and $\sim0.06$--$0.07$, respectively. The mass ratio, distance and inclination are recovered within the $90\%$ credible intervals. Including the $(2,0)$ mode does not remove these biases. For eccentric NR signals at a network SNR of 40, injected edge-on, which is the most favorable configuration for the $(2,0)$ mode, the $(2,0)$ mode has no measurable impact. The eccentric models are decisively favored for the more eccentric simulation, but only mildly for the less eccentric one. For both simulations, the injected eccentricity and mean anomaly lie within the $90\%$ credible intervals, with the eccentricity recovered close to the posterior median.

Finally, we analyzed three GWTC-4.0 events previously identified as eccentric candidates, GW230712\_090405, GW231123\_135430 and GW231224\_024321. None shows evidence for the $(2,0)$ mode, and the posteriors are practically indistinguishable, as expected from network SNRs of $\approx9$--$20$, well below those at which the mode becomes measurable in our injections. In particular, the small preference for the $(2,0)$ mode of GW231224\_024321 in the QC analysis is not reproduced once eccentricity is included. The eccentric models are favored over the QC ones for GW230712\_090405 and GW231123\_135430, with $\log_{10}\mathcal{B}^{\rm ecc}_{\rm QC}=0.76$--$0.78$ and $1.26$--$1.39$, respectively, with and without the $(2,0)$ mode. For GW231224\_024321, the preference is marginal without the mode ($\log_{10}\mathcal{B}^{\rm TEHM}_{\rm THM}=0.46\pm0.11$) and vanishes with it ($\log_{10}\mathcal{B}^{\rm TEHM\_20}_{\rm THM\_20}=0.00\pm0.11$). None of the events reaches decisive evidence ($\log_{10}\mathcal{B}\geq2$). 
For GW231123\_135430, we identified an issue in the conditioning of the time domain eccentric waveforms: the start tapers, sized with QC estimates, suppressed most of the inspiral of these short, highly eccentric, high-mass signals. With the corrected conditioning, the eccentric posteriors move closer to the QC ones, and the Bayes factor in favor of eccentricity drops from $\log_{10}\mathcal{B}^{\rm TEHM}_{\rm THM}\simeq2.60$ to $1.26$. For GW230712\_090405 and GW231123\_135430 the eccentricity posteriors pile up close to the upper edge of the prior, at values beyond those where the model has been validated, so these measurements should be interpreted with caution.

Several extensions follow naturally from this work. Including the $(3,\pm2)$ mode in the time domain phenomenological model {\tt IMRPhenomTHM} would remove the main source of error of the DC memory. Adding the $(2,0)$ mode to the eccentric, precessing model {\tt IMRPhenomTEPHM}~\cite{IMRPhenomTEPHM} would allow analyses that consider eccentricity, spin precession and memory simultaneously, which is relevant for events such as GW231123\_135430. For such massive systems, however, mostly the late inspiral, merger and ringdown are in band. Since these models fall back to the QC baseline by the time of the merger, robust conclusions about eccentricity will also require an eccentric description of the merger and ringdown. 
Finally, while the $(2,0)$ mode is not measurable in individual events at current sensitivities, {\tt IMRPhenomTEHM\_20} provides the waveform needed to include eccentricity in searches for the memory that combine many events, and in the analysis of the louder signals expected from future detectors. Its computational efficiency and its coverage of the eccentric, aligned-spin parameter space also make large-scale studies feasible. These include studies of waveform systematics and of memory detectability, both for current and future ground-based detectors and for space-based detectors such as LISA.

\section*{Acknowledgements}
The authors gratefully thank Maria de Lluc Planas for her help in the initial stages of this project, Quentin Henry for helpful discussions about the PN information included in this work and Shubhanshu Tiwari for the LSC Publication \& Presentation Committee review of this manuscript.

We thankfully acknowledge the computer resources (MN5 Supercomputer), technical expertise and assistance provided by Barcelona Supercomputing Center (BSC)  through funding from the Red Española de Supercomputación (RES) (AECT-2024-3-0027); and the computer resources (Picasso Supercomputer), technical expertise and assistance provided by the SCBI (Supercomputing and Bioinformatics) center of the University of Málaga (AECT-2025-1-0035, AECT-2025-3-0015, AECT-2026-1-0004). 
The authors gratefully acknowledge the computer resources and technical support provided by the Balearic Islands Center for Supercomputing and Artificial Intelligence (BSAI) at the Universitat de les Illes Balears (UIB) through the TalaIA supercomputer.

This research has made use of data or software obtained from the Gravitational Wave Open Science Center (gwosc.org), a service of the LIGO Scientific Collaboration, the Virgo Collaboration, and KAGRA. This material is based upon work supported by NSF's LIGO Laboratory which is a major facility fully funded by the National Science Foundation, as well as the Science and Technology Facilities Council (STFC) of the United Kingdom, the Max-Planck-Society (MPS), and the State of Niedersachsen/Germany for support of the construction of Advanced LIGO and construction and operation of the GEO600 detector. Additional support for Advanced LIGO was provided by the Australian Research Council. Virgo is funded, through the European Gravitational Observatory (EGO), by the French Centre National de Recherche Scientifique (CNRS), the Italian Istituto Nazionale di Fisica Nucleare (INFN) and the Dutch Nikhef, with contributions by institutions from Belgium, Germany, Greece, Hungary, Ireland, Japan, Monaco, Poland, Portugal, Spain. KAGRA is supported by Ministry of Education, Culture, Sports, Science and Technology (MEXT), Japan Society for the Promotion of Science (JSPS) in Japan; National Research Foundation (NRF) and Ministry of Science and ICT (MSIT) in Korea; Academia Sinica (AS) and National Science and Technology Council (NSTC) in Taiwan.

Maria Rosselló-Sastre is supported by the Spanish Ministry of Universities via an FPU doctoral Grant (FPU21/05009).
%
Antoni Ramos-Buades is supported by the Veni research programme which is (partly) financed by the Dutch Research Council (NWO) under the grant VI.Veni.222.396; acknowledges support from the Spanish Agencia Estatal de Investigación grant PID2024-157460NA-I00 funded by MICIU/AEI/10.13039/501100011033 and the ERDF/EU; is supported by the Spanish Ministerio de Ciencia, Innovación y Universidades (Beatriz Galindo, BG23/00056) and co-financed by UIB.

This work was supported by the Universitat de les Illes Balears (UIB); the Spanish Agencia Estatal de Investigación grants PID2022-138626NB-I00, PID2019-106416GB-I00, RED2022-134204-E, RED2022-134411-T, funded by MCIN/AEI/10.13039/501100011033; the MCIN with funding from the European Union NextGenerationEU/PRTR (PRTR-C17.I1); Comunitat Autònoma de les Illes Balears through the Direcció General de Recerca, Innovació I Transformació Digital with funds from the Tourist Stay Tax Law (PDR2020/11 - ITS2017-006), the Conselleria d’Economia, Hisenda i Innovació grant numbers SINCO2022/18146 and SINCO2022/6719, co-financed by the European Union and FEDER Operational Program 2021-2027 of the Balearic Islands; the “ERDF A way of making Europe”.

During the preparation of this work the authors used Claude solely to assist with language editing of the manuscript and with the post-processing of the analysis results into figures and their formatting. The scientific content, analyses and results are entirely produced by the authors; all AI-assisted output was reviewed and edited by the authors, who take full responsibility for the content of this publication.

\let\c\Originalcdefinition %
\let\d\Originalddefinition %
\let\i\Originalidefinition

\bibliography{bib}

\end{document}

%% file: UsePackages.tex
\usepackage[T3,T1]{fontenc}
\usepackage{mathrsfs} 
\usepackage{bm} 
\makeatletter
\@ifclassloaded{beamer}
  { 
    \typeout{UsePackages: Detected beamer}
    \usepackage{tgheros}
    
  }
  { 
    \typeout{UsePackages: Did not detect beamer}
    \ifx\asybeamer\undefined 
    \typeout{UsePackages: Detected article}
    \usepackage[varg]{txfonts} 
    \usepackage{tgtermes} 
    \else 
    \typeout{Fonts: Detected asy for beamer}
    \usepackage{tgheros}
    
    \fi
  }
\usepackage{microtype} 
\def\MT@register@subst@font{
  \MT@exp@one@n\MT@in@clist\font@name\MT@font@list
  \ifMT@inlist@\else\xdef\MT@font@list{\MT@font@list\font@name,}\fi}
\makeatother

\usepackage{graphicx} %
\usepackage[x11names,svgnames,rgb]{xcolor} %
\usepackage{xspace}
\usepackage{braket}
\usepackage{accents}
\usepackage{siunitx}
\usepackage{mathtools}
\DeclareSymbolFontAlphabet{\mathrm}{operators}

\definecolor{CiteColor}{rgb}{0.18039, 0.18824, 0.57255}
\definecolor{UrlColor} {rgb}{0.741, 0.173, 0.000}
\definecolor{DarkUrlColor} {rgb}{0.500, 0.110, 0.000}
\definecolor{LinkColor}{rgb}{0.25098, 0.47843, 0.04706}

\makeatletter %
\newcommand{\ShowFont}{%
  \typeout{The main font is \f@encoding \space \f@family \space %
    \f@series \space \f@shape \space at \f@size pt.}%
  \typeout{The math font sizes are \tf@size pt (main), \sf@size pt %
    (script), and \ssf@size pt (scriptscript).}%
  \typeout{The linewidth is \the\linewidth}} %
\makeatother %

\usepackage{xargs}


%% file: bib.bib
@article{Valencia:2024zhi,
    author = "Valencia, Jorge and Tenorio, Rodrigo and Rossell{\'o}-Sastre, Maria and Husa, Sascha",
    title = "{Frequency-domain analysis of gravitational-wave memory waveforms}",
    eprint = "2406.16636",
    archivePrefix = "arXiv",
    primaryClass = "gr-qc",
    reportNumber = "LIGO-P2400263",
    doi = "10.1103/PhysRevD.110.124026",
    journal = "Phys. Rev. D",
    volume = "110",
    number = "12",
    pages = "124026",
    year = "2024"
}

@article{Henry:2023tka,
    author = "Henry, Quentin and Khalil, Mohammed",
    title = "{Spin effects in gravitational waveforms and fluxes for binaries on eccentric orbits to the third post-Newtonian order}",
    eprint = "2308.13606",
    archivePrefix = "arXiv",
    primaryClass = "gr-qc",
    doi = "10.1103/PhysRevD.108.104016",
    journal = "Phys. Rev. D",
    volume = "108",
    number = "10",
    pages = "104016",
    year = "2023"
}

@article{Ebersold:2019kdc,
    author = "Ebersold, Michael and Boetzel, Yannick and Faye, Guillaume and Mishra, Chandra Kant and Iyer, Bala R. and Jetzer, Philippe",
    title = "{Gravitational-wave amplitudes for compact binaries in eccentric orbits at the third post-Newtonian order: Memory contributions}",
    eprint = "1906.06263",
    archivePrefix = "arXiv",
    primaryClass = "gr-qc",
    doi = "10.1103/PhysRevD.100.084043",
    journal = "Phys. Rev. D",
    volume = "100",
    number = "8",
    pages = "084043",
    year = "2019"
}

@article{Planas:2025feq,
    author = "Planas, Maria de Lluc and Ramos-Buades, Antoni and Garc{\'i}a-Quir{\'o}s, Cecilio and Estell{\'e}s, H{\'e}ctor and Husa, Sascha and Haney, Maria",
    title = "{Time-domain phenomenological multipolar waveforms for aligned-spin binary black holes in elliptical orbits}",
    eprint = "2503.13062",
    archivePrefix = "arXiv",
    primaryClass = "gr-qc",
    doi = "10.1103/wz3v-b151",
    journal = "Phys. Rev. D",
    volume = "113",
    number = "2",
    pages = "024006",
    year = "2026"
}

@article{Rossello-Sastre:2024zlr,
    author = "Rossell{\'o}-Sastre, Maria and Husa, Sascha and Bera, Sayantani",
    title = "{Waveform model for the missing quadrupole mode from black hole coalescence: Memory effect and ringdown of the ({\ensuremath{\ell}}=2,m=0) spherical harmonic}",
    eprint = "2405.17302",
    archivePrefix = "arXiv",
    primaryClass = "gr-qc",
    reportNumber = "LIGO-P2400208",
    doi = "10.1103/PhysRevD.110.084074",
    journal = "Phys. Rev. D",
    volume = "110",
    number = "8",
    pages = "084074",
    year = "2024"
}

@article{Rossello-Sastre:2025dep,
    author = "Rossell{\'o}-Sastre, Maria and Husa, Sascha",
    title = "{Waveform model for the ({\ensuremath{\ell}}=2,m=0) spherical harmonic and the displacement memory contribution from precessing binary black holes}",
    eprint = "2506.08888",
    archivePrefix = "arXiv",
    primaryClass = "gr-qc",
    doi = "10.1103/pqcz-tqnn",
    journal = "Phys. Rev. D",
    volume = "112",
    number = "12",
    pages = "124059",
    year = "2025"
}

@article{Scheel:2025jct,
    author = "Scheel, Mark A. and others",
    title = "{The SXS collaboration{\textquoteright}s third catalog of binary black hole simulations}",
    eprint = "2505.13378",
    archivePrefix = "arXiv",
    primaryClass = "gr-qc",
    doi = "10.1088/1361-6382/adfd34",
    journal = "Class. Quant. Grav.",
    volume = "42",
    number = "19",
    pages = "195017",
    year = "2025"
}

@article{Gamboa:2024hli,
    author = "Gamboa, Aldo and others",
    title = "{Accurate waveforms for eccentric, aligned-spin binary black holes: The multipolar effective-one-body model seobnrv5ehm}",
    eprint = "2412.12823",
    archivePrefix = "arXiv",
    primaryClass = "gr-qc",
    doi = "10.1103/jxrc-z298",
    journal = "Phys. Rev. D",
    volume = "112",
    number = "4",
    pages = "044038",
    year = "2025"
}

@article{Nagar:2024dzj,
    author = "Nagar, Alessandro and Gamba, Rossella and Rettegno, Piero and Fantini, Veronica and Bernuzzi, Sebastiano",
    title = "{Effective-one-body waveform model for noncircularized, planar, coalescing black hole binaries: The importance of radiation reaction}",
    eprint = "2404.05288",
    archivePrefix = "arXiv",
    primaryClass = "gr-qc",
    doi = "10.1103/PhysRevD.110.084001",
    journal = "Phys. Rev. D",
    volume = "110",
    number = "8",
    pages = "084001",
    year = "2024"
}

@article{Paul:2024ujx,
    author = "Paul, Kaushik and Maurya, Akash and Henry, Quentin and Sharma, Kartikey and Satheesh, Pranav and Divyajyoti and Kumar, Prayush and Mishra, Chandra Kant",
    title = "{Eccentric, spinning, inspiral-merger-ringdown waveform model with higher modes for the detection and characterization of binary black holes}",
    eprint = "2409.13866",
    archivePrefix = "arXiv",
    primaryClass = "gr-qc",
    doi = "10.1103/PhysRevD.111.084074",
    journal = "Phys. Rev. D",
    volume = "111",
    number = "8",
    pages = "084074",
    year = "2025"
}

@article{Ramos-Buades:2026kbq,
    author = "Ramos-Buades, Antoni and Henry, Quentin and Haney, Maria",
    title = "{Fast frequency-domain phenomenological modeling of eccentric aligned-spin binary black holes}",
    journal = "",
    eprint = "2601.03340",
    archivePrefix = "arXiv",
    primaryClass = "gr-qc",
    month = "1",
    year = "2026"
}

@article{Morras:2025nlp,
    author = "Morras, Gonzalo and Pratten, Geraint and Schmidt, Patricia",
    title = "{Improved post-Newtonian waveform model for inspiralling precessing-eccentric compact binaries}",
    eprint = "2502.03929",
    archivePrefix = "arXiv",
    primaryClass = "gr-qc",
    reportNumber = "IFT-UAM/CSIC-25-12",
    doi = "10.1103/PhysRevD.111.084052",
    journal = "Phys. Rev. D",
    volume = "111",
    number = "8",
    pages = "084052",
    year = "2025"
}

@article{Nee:2025nmh,
    author = "Nee, Peter James and others",
    title = "{Eccentric binary black holes: A new framework for numerical relativity waveform surrogates}",
    journal = "",
    eprint = "2510.00106",
    archivePrefix = "arXiv",
    primaryClass = "gr-qc",
    month = "9",
    year = "2025"
}

@article{Bruegmann:2007bri,
    author = "Bruegmann, Bernd and Gonzalez, Jose A. and Hannam, Mark and Husa, Sascha and Sperhake, Ulrich",
    title = "{Exploring black hole superkicks}",
    eprint = "0707.0135",
    archivePrefix = "arXiv",
    primaryClass = "gr-qc",
    doi = "10.1103/PhysRevD.77.124047",
    journal = "Phys. Rev. D",
    volume = "77",
    pages = "124047",
    year = "2008"
}

@ARTICLE{2020SciPy-NMeth,
  author  = {Virtanen, Pauli and others},
  title   = {{{SciPy} 1.0: Fundamental Algorithms for Scientific
            Computing in Python}},
  journal = {Nature Methods},
  year    = {2020},
  volume  = {17},
  pages   = {261--272},
  adsurl  = {https://rdcu.be/b08Wh},
  doi     = {10.1038/s41592-019-0686-2},
}

@misc{Sensitivitycurves,
  author = "{M. Evans, R. Sturani, S. Vitale, E. Hall}",
  title = "{Unofficial sensitivity curves (ASD) for aLIGO, Kagra, Virgo, Voyager, Cosmic Explorer, and Einstein Telescope}",
  howpublished = "\url{https://dcc.ligo.org/LIGO-T1500293/public}",
  year = "2023"
}

@article{Romero-Shaw:2019itr,
    author = "Romero-Shaw, Isobel M. and Lasky, Paul D. and Thrane, Eric",
    title = "{Searching for Eccentricity: Signatures of Dynamical Formation in the First Gravitational-Wave Transient Catalogue of LIGO and Virgo}",
    eprint = "1909.05466",
    archivePrefix = "arXiv",
    primaryClass = "astro-ph.HE",
    doi = "10.1093/mnras/stz2996",
    journal = "Mon. Not. Roy. Astron. Soc.",
    volume = "490",
    number = "4",
    pages = "5210--5216",
    year = "2019"
}

@article{CE,
    author = "Reitze, David and others",
    title = "{Cosmic Explorer: The U.S. Contribution to Gravitational-Wave Astronomy beyond LIGO}",
    eprint = "1907.04833",
    archivePrefix = "arXiv",
    primaryClass = "astro-ph.IM",
    reportNumber = "LIGO-P1900316",
    journal = "Bull. Am. Astron. Soc.",
    volume = "51",
    number = "7",
    pages = "035",
    year = "2019"
}

@article{Peters:1964zz,
    author = "Peters, P. C.",
    title = "{Gravitational Radiation and the Motion of Two Point Masses}",
    doi = "10.1103/PhysRev.136.B1224",
    journal = "Phys. Rev.",
    volume = "136",
    pages = "B1224--B1232",
    year = "1964"
}

@article{Peters:1963ux,
    author = "Peters, P. C. and Mathews, J.",
    title = "{Gravitational radiation from point masses in a Keplerian orbit}",
    doi = "10.1103/PhysRev.131.435",
    journal = "Phys. Rev.",
    volume = "131",
    pages = "435--439",
    year = "1963"
}

@article{Abac:2025saz,
    author = "Abac, Adrian and others",
    title = "{The Science of the Einstein Telescope}",
    journal = "",
    eprint = "2503.12263",
    archivePrefix = "arXiv",
    primaryClass = "gr-qc",
    reportNumber = "ET-0036C-25",
    month = "3",
    year = "2025"
}

@misc{SpECwebsite,
  title        = {{The Spectral Einstein Code}},
  howpublished = {\url{https://www.black-holes.org/code/SpEC.html}},
  url          = {https://www.black-holes.org/code/SpEC.html}
}

@misc{talaia,
  title        = {{Balearic Islands Center for Supercomputing and Artificial Intelligence (BSAI)}},
  howpublished = {\url{https://bsai.uib.eu/inici}},
  url          = {https://bsai.uib.eu/inici}
}

@article{Romero-Shaw:2020thy,
    author = "Romero-Shaw, Isobel M. and Lasky, Paul D. and Thrane, Eric and Bustillo, Juan Calderon",
    title = "{GW190521: orbital eccentricity and signatures of dynamical formation in a binary black hole merger signal}",
    eprint = "2009.04771",
    archivePrefix = "arXiv",
    primaryClass = "astro-ph.HE",
    doi = "10.3847/2041-8213/abbe26",
    journal = "Astrophys. J. Lett.",
    volume = "903",
    number = "1",
    pages = "L5",
    year = "2020"
}

@article{Romero-Shaw:2022xko,
    author = "Romero-Shaw, Isobel M. and Lasky, Paul D. and Thrane, Eric",
    title = "{Four Eccentric Mergers Increase the Evidence that LIGO{\textendash}Virgo{\textendash}KAGRA{\textquoteright}s Binary Black Holes Form Dynamically}",
    eprint = "2206.14695",
    archivePrefix = "arXiv",
    primaryClass = "astro-ph.HE",
    doi = "10.3847/1538-4357/ac9798",
    journal = "Astrophys. J.",
    volume = "940",
    number = "2",
    pages = "171",
    year = "2022"
}

@article{Gupte:2024jfe,
    author = "Gupte, Nihar and others",
    title = "{Evidence for eccentricity in the population of binary black holes observed by LIGO-Virgo-KAGRA}",
    eprint = "2404.14286",
    archivePrefix = "arXiv",
    primaryClass = "gr-qc",
    doi = "10.1103/vpyp-nvfp",
    journal = "Phys. Rev. D",
    volume = "112",
    number = "10",
    pages = "104045",
    year = "2025"
}

@article{Morras:2025xfu,
    author = "Morras, Gonzalo and Pratten, Geraint and Schmidt, Patricia",
    title = "{Orbital eccentricity in a neutron star - black hole binary merger}",
    eprint = "2503.15393",
    journal = "",
    archivePrefix = "arXiv",
    primaryClass = "astro-ph.HE",
    reportNumber = "LIGO-DCC P2500105",
    month = "3",
    year = "2025"
}

@article{Planas:2025jny,
    author = "Planas, Maria de Lluc and Ramos-Buades, Antoni and García-Quirós, Cecilio and Estellés, Héctor and Husa, Sascha and Haney, Maria",
    title = "{Reanalysis of binary black hole gravitational wave events for orbital eccentricity signatures}",
    eprint = "2504.15833",
    archivePrefix = "arXiv",
    primaryClass = "gr-qc",
    doi = "10.1103/cv75-y8dr",
    journal = "Phys. Rev. D",
    volume = "112",
    number = "12",
    pages = "123004",
    year = "2025"
}

@article{Planas:2025plq,
    author = "Planas, Maria de Lluc and Husa, Sascha and Ramos-Buades, Antoni and Valencia, Jorge",
    title = "{First Eccentric Inspiral{\textendash}Merger{\textendash}Ringdown Analysis of Neutron Star{\textendash}Black Hole Mergers}",
    eprint = "2506.01760",
    archivePrefix = "arXiv",
    primaryClass = "astro-ph.HE",
    doi = "10.3847/1538-4357/ae1d7d",
    journal = "Astrophys. J.",
    volume = "995",
    number = "1",
    pages = "47",
    year = "2025"
}

@article{Jan:2025fps,
    author = "Jan, Aasim and Tsao, Bing-Jyun and O'Shaughnessy, Richard and Shoemaker, Deirdre and Laguna, Pablo",
    title = "{GW200105: A detailed study of eccentricity in the neutron star-black hole binary}",
    eprint = "2508.12460",
    archivePrefix = "arXiv",
    primaryClass = "gr-qc",
    doi = "10.1103/zjmc-117s",
    journal = "Phys. Rev. D",
    volume = "113",
    number = "2",
    pages = "024018",
    year = "2026"
}

@article{Kacanja:2025kpr,
    author = "Kacanja, Keisi and Soni, Kanchan and Nitz, Alexander Harvey",
    title = "{Eccentricity signatures in LIGO-Virgo-KAGRA{\textquoteright}s binary neutron star and neutron-star black holes}",
    eprint = "2508.00179",
    archivePrefix = "arXiv",
    primaryClass = "gr-qc",
    doi = "10.1103/jnsc-783p",
    journal = "Phys. Rev. D",
    volume = "112",
    number = "12",
    pages = "122007",
    year = "2025"
}

@article{Xu:2025ajj,
    author = "Xu, Yumeng and others",
    title = "{Parameter estimation for the GWTC-4.0 catalog with phenomenological waveform models that include orbital eccentricity and an updated description of spin precession}",
    eprint = "2512.19513",
    archivePrefix = "arXiv",
    primaryClass = "gr-qc",
    reportNumber = "LIGO-P2500737",
    doi = "10.1103/w6vy-v8vz",
    journal = "Phys. Rev. D",
    volume = "113",
    number = "8",
    pages = "083001",
    year = "2026"
}

@article{LIGOScientific:2025rid,
    author = "Abac, A. G. and others",
    collaboration = "LIGO Scientific, Virgo, KAGRA",
    title = "{GW250114: Testing Hawking{\textquoteright}s Area Law and the Kerr Nature of Black Holes}",
    eprint = "2509.08054",
    archivePrefix = "arXiv",
    primaryClass = "gr-qc",
    reportNumber = "LIGO-P2500421",
    doi = "10.1103/kw5g-d732",
    journal = "Phys. Rev. Lett.",
    volume = "135",
    number = "11",
    pages = "111403",
    year = "2025"
}

@article{Aasi_2015,
doi = {10.1088/0264-9381/32/7/074001},
url = {https://dx.doi.org/10.1088/0264-9381/32/7/074001},
year = {2015},
month = {mar},
publisher = {IOP Publishing},
volume = {32},
number = {7},
pages = {074001},
author = "{The LIGO Scientific Collaboration}",
title = {Advanced LIGO},
journal = {Classical and Quantum Gravity}
}

@article{Acernese_2015,
doi = {10.1088/0264-9381/32/2/024001},
url = {https://dx.doi.org/10.1088/0264-9381/32/2/024001},
year = {2015},
month = {dec},
publisher = {IOP Publishing},
volume = {32},
number = {2},
pages = {024001},
author = "{Virgo Collaboration}",
title = {Advanced Virgo: a second-generation interferometric gravitational wave detector},
journal = {Classical and Quantum Gravity}
}

@article{kagra_2021,
    author = "{KAGRA Collaboration}",
    title = {Overview of KAGRA: Detector design and construction history},
    journal = {Progress of Theoretical and Experimental Physics},
    volume = {2021},
    number = {5},
    pages = {05A101},
    year = {2021},
    month = {08},
    issn = {2050-3911},
    doi = {10.1093/ptep/ptaa125},
    url = {https://doi.org/10.1093/ptep/ptaa125},
}

@article{LIGOScientific:2025hdt,
    author = "Abac, A. G. and others",
    collaboration = "LIGO Scientific, KAGRA, VIRGO",
    title = "{GWTC-4.0: An Introduction to Version 4.0 of the Gravitational-Wave Transient Catalog}",
    eprint = "2508.18080",
    archivePrefix = "arXiv",
    primaryClass = "gr-qc",
    reportNumber = "LIGO-P2400293",
    doi = "10.3847/2041-8213/ae0c06",
    journal = "Astrophys. J. Lett.",
    volume = "995",
    number = "1",
    pages = "L18",
    year = "2025"
}

@article{LIGOScientific:2025slb,
    author = "Abac, A. G. and others",
    collaboration = "LIGO Scientific, VIRGO, KAGRA",
    title = "{GWTC-4.0: Updating the Gravitational-Wave Transient Catalog with Observations from the First Part of the Fourth LIGO-Virgo-KAGRA Observing Run}",
    eprint = "2508.18082",
    archivePrefix = "arXiv",
    primaryClass = "gr-qc",
    reportNumber = "LIGO-P2400386",
    doi = "10.3847/2041-8213/ae2c74",
    journal = "Astrophys. J. Lett.",
    volume = "1004",
    number = "2",
    pages = "L22",
    year = "2026"
}

@article{LIGOScientific:2025zdk,
    author = "Abac, A. G. and others",
    collaboration = "LIGO Scientific, VIRGO, KAGRA",
    title = "{GWTC-4.0: Methods for Identifying and Characterizing Gravitational-wave Transients}",
    eprint = "2508.18081",
    archivePrefix = "arXiv",
    primaryClass = "gr-qc",
    reportNumber = "LIGO-P2400300",
    doi = "10.3847/2041-8213/ae447b",
    journal = "Astrophys. J. Lett.",
    volume = "1004",
    number = "2",
    pages = "L21",
    year = "2026"
}

@dataset{ligo_scientific_collaboration_and_virgo_2025_17014085,
  author       = {{LIGO Scientific Collaboration} and {Virgo Collaboration} and {KAGRA Collaboration}},
  title        = {GWTC-4.0: Parameter estimation data release},
  month        = aug,
  year         = 2025,
  publisher    = {Zenodo},
  doi          = {10.5281/zenodo.17014085},
  url          = {https://doi.org/10.5281/zenodo.17014085},
}

@article{LIGO:2024kkz,
    author = "Soni, S. and others",
    collaboration = "LIGO",
    title = "{LIGO Detector Characterization in the first half of the fourth Observing run}",
    eprint = "2409.02831",
    archivePrefix = "arXiv",
    primaryClass = "astro-ph.IM",
    doi = "10.1088/1361-6382/adc4b6",
    journal = "Class. Quant. Grav.",
    volume = "42",
    number = "8",
    pages = "085016",
    year = "2025"
}

@article{Xu:2024ybt,
    author = "Xu, Yumeng and Rosselló-Sastre, Maria and Tiwari, Shubhanshu and Ebersold, Michael and Hamilton, Eleanor Z. and García-Quirós, Cecilio and Estellés, Héctor and Husa, Sascha",
    title = "{Enhancing gravitational wave parameter estimation with nonlinear memory: Breaking the distance-inclination degeneracy}",
    eprint = "2403.00441",
    archivePrefix = "arXiv",
    primaryClass = "gr-qc",
    doi = "10.1103/PhysRevD.109.123034",
    journal = "Phys. Rev. D",
    volume = "109",
    number = "12",
    pages = "123034",
    year = "2024"
}

@article{Rossello-Sastre:2025gtq,
    author = "Rosselló-Sastre, Maria and Husa, Sascha and Bera, Sayantani and Xu, Yumeng",
    title = "{Impact of the ({\ensuremath{\ell}}=2,{\,}m=0) spherical harmonic mode with memory on parameter estimation for ground-based detectors}",
    eprint = "2506.05859",
    archivePrefix = "arXiv",
    primaryClass = "gr-qc",
    doi = "10.1103/wfb1-rx27",
    journal = "Phys. Rev. D",
    volume = "112",
    number = "8",
    pages = "084021",
    year = "2025"
}

@article{Lasky:2016knh,
    author = "Lasky, Paul D. and Thrane, Eric and Levin, Yuri and Blackman, Jonathan and Chen, Yanbei",
    title = "{Detecting gravitational-wave memory with LIGO: implications of GW150914}",
    eprint = "1605.01415",
    archivePrefix = "arXiv",
    primaryClass = "astro-ph.HE",
    doi = "10.1103/PhysRevLett.117.061102",
    journal = "Phys. Rev. Lett.",
    volume = "117",
    number = "6",
    pages = "061102",
    year = "2016"
}

@article{Boersma:2020gxx,
    author = "Boersma, Oliver M. and Nichols, David A. and Schmidt, Patricia",
    title = "{Forecasts for detecting the gravitational-wave memory effect with Advanced LIGO and Virgo}",
    eprint = "2002.01821",
    archivePrefix = "arXiv",
    primaryClass = "astro-ph.HE",
    doi = "10.1103/PhysRevD.101.083026",
    journal = "Phys. Rev. D",
    volume = "101",
    number = "8",
    pages = "083026",
    year = "2020"
}

@article{Grant:2022bla,
    author = "Grant, Alexander M. and Nichols, David A.",
    title = "{Outlook for detecting the gravitational-wave displacement and spin memory effects with current and future gravitational-wave detectors}",
    eprint = "2210.16266",
    archivePrefix = "arXiv",
    primaryClass = "gr-qc",
    doi = "10.1103/PhysRevD.107.064056",
    journal = "Phys. Rev. D",
    volume = "107",
    number = "6",
    pages = "064056",
    year = "2023",
    note = "[Erratum: Phys.Rev.D 108, 029901 (2023)]"
}

@article{Chen:2024ieh,
    author = "Chen, Yitian and others",
    title = "{Improved frequency spectra of gravitational waves with memory in a binary-black-hole simulation}",
    eprint = "2405.06197",
    archivePrefix = "arXiv",
    primaryClass = "gr-qc",
    doi = "10.1103/PhysRevD.110.064049",
    journal = "Phys. Rev. D",
    volume = "110",
    number = "6",
    pages = "064049",
    year = "2024"
}

@article{Favata:2009ii,
    author = "Favata, Marc",
    title = "{Nonlinear gravitational-wave memory from binary black hole mergers}",
    eprint = "0902.3660",
    archivePrefix = "arXiv",
    primaryClass = "astro-ph.SR",
    doi = "10.1088/0004-637X/696/2/L159",
    journal = "Astrophys. J. Lett.",
    volume = "696",
    pages = "L159--L162",
    year = "2009"
}

@article{Favata:2010zu,
    author = "Favata, Marc",
    editor = "Marka, Zsuzsa and Marka, Szabolcs",
    title = "{The gravitational-wave memory effect}",
    eprint = "1003.3486",
    archivePrefix = "arXiv",
    primaryClass = "gr-qc",
    doi = "10.1088/0264-9381/27/8/084036",
    journal = "Class. Quant. Grav.",
    volume = "27",
    pages = "084036",
    year = "2010"
}

@article{Cogez:2026frh,
    author = "Cogez, Adrien and Gasparotto, Silvia and Zosso, Jann and Inchausp{\'e}, Henri and Pitte, Chantal and Maga{\~n}a Zertuche, Lorena and Petiteau, Antoine and Besancon, Marc",
    title = "{Detectability of Gravitational-Wave Memory with LISA: A Bayesian Approach}",
    journal = "",
    eprint = "2601.23230",
    archivePrefix = "arXiv",
    primaryClass = "gr-qc",
    month = "1",
    year = "2026"
}

@article{Zosso:2026czc,
    author = "Zosso, Jann and Maga{\~n}a Zertuche, Lorena and Gasparotto, Silvia and Cogez, Adrien and Inchausp{\'e}, Henri and Jacobs, Milo",
    title = "{Towards Claiming a Detection of Gravitational Memory}",
    eprint = "2601.23019",
    journal = "",
    archivePrefix = "arXiv",
    primaryClass = "gr-qc",
    month = "1",
    year = "2026"
}

@article{Inchauspe:2024ibs,
    author = "Inchausp{\'e}, Henri and Gasparotto, Silvia and Blas, Diego and Heisenberg, Lavinia and Zosso, Jann and Tiwari, Shubhanshu",
    title = "{Measuring gravitational wave memory with LISA}",
    eprint = "2406.09228",
    archivePrefix = "arXiv",
    primaryClass = "gr-qc",
    doi = "10.1103/PhysRevD.111.044044",
    journal = "Phys. Rev. D",
    volume = "111",
    number = "4",
    pages = "044044",
    year = "2025"
}

@article{Ramos-Buades:2022lgf,
    author = {Ramos-Buades, Antoni and van de Meent, Maarten and Pfeiffer, Harald P. and R{\"u}ter, Hannes R. and Scheel, Mark A. and Boyle, Michael and Kidder, Lawrence E.},
    title = "{Eccentric binary black holes: Comparing numerical relativity and small mass-ratio perturbation theory}",
    eprint = "2209.03390",
    archivePrefix = "arXiv",
    primaryClass = "gr-qc",
    doi = "10.1103/PhysRevD.106.124040",
    journal = "Phys. Rev. D",
    volume = "106",
    number = "12",
    pages = "124040",
    year = "2022"
}

@article{Hinder:2017sxy,
    author = "Hinder, Ian and Kidder, Lawrence E. and Pfeiffer, Harald P.",
    title = "{Eccentric binary black hole inspiral-merger-ringdown gravitational waveform model from numerical relativity and post-Newtonian theory}",
    eprint = "1709.02007",
    archivePrefix = "arXiv",
    primaryClass = "gr-qc",
    doi = "10.1103/PhysRevD.98.044015",
    journal = "Phys. Rev. D",
    volume = "98",
    number = "4",
    pages = "044015",
    year = "2018"
}

@article{Islam:2021mha,
    author = "Islam, Tousif and Varma, Vijay and Lodman, Jackie and Field, Scott E. and Khanna, Gaurav and Scheel, Mark A. and Pfeiffer, Harald P. and Gerosa, Davide and Kidder, Lawrence E.",
    title = "{Eccentric binary black hole surrogate models for the gravitational waveform and remnant properties: comparable mass, nonspinning case}",
    eprint = "2101.11798",
    archivePrefix = "arXiv",
    primaryClass = "gr-qc",
    doi = "10.1103/PhysRevD.103.064022",
    journal = "Phys. Rev. D",
    volume = "103",
    number = "6",
    pages = "064022",
    year = "2021"
}

@article{Boyle:2019kee,
    author = "Boyle, Michael and others",
    title = "{The SXS Collaboration catalog of binary black hole simulations}",
    eprint = "1904.04831",
    archivePrefix = "arXiv",
    primaryClass = "gr-qc",
    doi = "10.1088/1361-6382/ab34e2",
    journal = "Class. Quant. Grav.",
    volume = "36",
    number = "19",
    pages = "195006",
    year = "2019"
}

@article{Shaikh:2023ypz,
    author = "Shaikh, Md Arif and Varma, Vijay and Pfeiffer, Harald P. and Ramos-Buades, Antoni and van de Meent, Maarten",
    title = "{Defining eccentricity for gravitational wave astronomy}",
    eprint = "2302.11257",
    archivePrefix = "arXiv",
    primaryClass = "gr-qc",
    doi = "10.1103/PhysRevD.108.104007",
    journal = "Phys. Rev. D",
    volume = "108",
    number = "10",
    pages = "104007",
    year = "2023"
}

@article{Berti:2014fga,
    author = "Berti, Emanuele and Klein, Antoine",
    title = "{Mixing of spherical and spheroidal modes in perturbed Kerr black holes}",
    eprint = "1408.1860",
    archivePrefix = "arXiv",
    primaryClass = "gr-qc",
    doi = "10.1103/PhysRevD.90.064012",
    journal = "Phys. Rev. D",
    volume = "90",
    number = "6",
    pages = "064012",
    year = "2014"
}

@article{Blanchet:2008je,
    author = "Blanchet, Luc and Faye, Guillaume and Iyer, Bala R. and Sinha, Siddhartha",
    title = "{The Third post-Newtonian gravitational wave polarisations and associated spherical harmonic modes for inspiralling compact binaries in quasi-circular orbits}",
    eprint = "0802.1249",
    archivePrefix = "arXiv",
    primaryClass = "gr-qc",
    doi = "10.1088/0264-9381/25/16/165003",
    journal = "Class. Quant. Grav.",
    volume = "25",
    pages = "165003",
    year = "2008",
    note = "[Erratum: Class.Quant.Grav. 29, 239501 (2012)]"
}

@article{Kidder:2007rt,
    author = "Kidder, Lawrence E.",
    title = "{Using full information when computing modes of post-Newtonian waveforms from inspiralling compact binaries in circular orbit}",
    eprint = "0710.0614",
    archivePrefix = "arXiv",
    primaryClass = "gr-qc",
    doi = "10.1103/PhysRevD.77.044016",
    journal = "Phys. Rev. D",
    volume = "77",
    pages = "044016",
    year = "2008"
}

@article{Blanchet:2023sbv,
    author = "Blanchet, Luc and Faye, Guillaume and Henry, Quentin and Larrouturou, Fran{\c{c}}ois and Trestini, David",
    title = "{Gravitational-wave flux and quadrupole modes from quasicircular nonspinning compact binaries to the fourth post-Newtonian order}",
    eprint = "2304.11186",
    archivePrefix = "arXiv",
    primaryClass = "gr-qc",
    reportNumber = "DESY-23-044",
    doi = "10.1103/PhysRevD.108.064041",
    journal = "Phys. Rev. D",
    volume = "108",
    number = "6",
    pages = "064041",
    year = "2023"
}

@article{Vinciguerra:2017ngf,
    author = "Vinciguerra, Serena and Veitch, John and Mandel, Ilya",
    title = "{Accelerating gravitational wave parameter estimation with multi-band template interpolation}",
    eprint = "1703.02062",
    archivePrefix = "arXiv",
    primaryClass = "gr-qc",
    doi = "10.1088/1361-6382/aa6d44",
    journal = "Class. Quant. Grav.",
    volume = "34",
    number = "11",
    pages = "115006",
    year = "2017"
}

@article{Garcia-Quiros:2020qlt,
    author = "García-Quirós, Cecilio and Husa, Sascha and Mateu-Lucena, Maite and Borchers, Angela",
    title = "{Accelerating the evaluation of inspiral{\textendash}merger{\textendash}ringdown waveforms with adapted grids}",
    eprint = "2001.10897",
    archivePrefix = "arXiv",
    primaryClass = "gr-qc",
    doi = "10.1088/1361-6382/abc36e",
    journal = "Class. Quant. Grav.",
    volume = "38",
    number = "1",
    pages = "015006",
    year = "2021"
}

@article{bilby,
    author = "Ashton, Gregory and others",
    title = "{BILBY: A user-friendly Bayesian inference library for gravitational-wave astronomy}",
    eprint = "1811.02042",
    archivePrefix = "arXiv",
    primaryClass = "astro-ph.IM",
    doi = "10.3847/1538-4365/ab06fc",
    journal = "Astrophys. J. Suppl.",
    volume = "241",
    number = "2",
    pages = "27",
    year = "2019"
}

@article{bilby_pipe_paper,
    author = "Romero-Shaw, I. M. and others",
    title = "{Bayesian inference for compact binary coalescences with bilby: validation and application to the first LIGO\textendash{}Virgo gravitational-wave transient catalogue}",
    eprint = "2006.00714",
    archivePrefix = "arXiv",
    primaryClass = "astro-ph.IM",
    doi = "10.1093/mnras/staa2850",
    journal = "Mon. Not. Roy. Astron. Soc.",
    volume = "499",
    number = "3",
    pages = "3295--3319",
    year = "2020"
}

@article{dynesty,
    author = {Speagle, Joshua S},
    title = "{dynesty: a dynamic nested sampling package for estimating Bayesian posteriors and evidences}",
    journal = {Mon. Not. Roy. Astron. Soc.},
    volume = {493},
    number = {3},
    pages = {3132-3158},
    year = {2020},
    month = {02},
    issn = {0035-8711},
    doi = {10.1093/mnras/staa278},
    url = {https://doi.org/10.1093/mnras/staa278},
}

@article{LIGOScientific:2025snk,
    author = "Abac, A. G. and others",
    collaboration = "LIGO Scientific, Virgo, KAGRA",
    title = "{Open Data from LIGO, Virgo, and KAGRA through the First Part of the Fourth Observing Run}",
    eprint = "2508.18079",
    archivePrefix = "arXiv",
    primaryClass = "gr-qc",
    reportNumber = "LIGO-P2500167",
    doi = "10.3847/1538-4357/ae211e",
    journal = "Astrophys. J.",
    volume = "1004",
    number = "2",
    pages = "232",
    year = "2026"
}

@article{LIGOScientific:2025rsn,
    author = "Abac, A. G. and others",
    collaboration = "LIGO Scientific, VIRGO, KAGRA",
    title = "{GW231123: A Binary Black Hole Merger with Total Mass 190{\textendash}265 M$_{⊙}$}",
    eprint = "2507.08219",
    archivePrefix = "arXiv",
    primaryClass = "astro-ph.HE",
    reportNumber = "DCC: P2500026-v6, DCC: P2500026-v8",
    doi = "10.3847/2041-8213/ae0c9c",
    journal = "Astrophys. J. Lett.",
    volume = "993",
    number = "1",
    pages = "L25",
    year = "2025"
}

@article{Rossello-Sastre:2026gah,
    author = "Rossell{\'o}-Sastre, Maria and Husa, Sascha and Xu, Yumeng and Valencia, Jorge and Llobera-Querol, Joan and Ramos-Buades, Antoni",
    title = "{Stepping stone toward detecting gravitational wave memory: A cumulative analysis with the full ({\ensuremath{\ell}}=2,m=0) spherical harmonic using events from GWTC-4.0 and GWTC-5.0}",
    eprint = "2607.04909",
    archivePrefix = "arXiv",
    primaryClass = "gr-qc",
    doi = "10.1103/brrl-jsb2",
    journal = "Phys. Rev. D",
    volume = "114",
    number = "8",
    pages = "084037",
    year = "2026"
}

@book{Jeffreys1998,
  author    = {Harold Jeffreys},
  title     = {The Theory of Probability},
  publisher = {Oxford University Press},
  address   = {Oxford},
  year      = {1998},
  isbn      = {9780191589676}
}

@article{Mitman:2020bjf,
    author = "Mitman, Keefe and others",
    title = "{Adding gravitational memory to waveform catalogs using BMS balance laws}",
    eprint = "2011.01309",
    archivePrefix = "arXiv",
    primaryClass = "gr-qc",
    doi = "10.1103/PhysRevD.103.024031",
    journal = "Phys. Rev. D",
    volume = "103",
    number = "2",
    pages = "024031",
    year = "2021"
}

@article{Christodoulou:1991cr,
    author = "Christodoulou, D.",
    title = "{Nonlinear nature of gravitation and gravitational wave experiments}",
    doi = "10.1103/PhysRevLett.67.1486",
    journal = "Phys. Rev. Lett.",
    volume = "67",
    pages = "1486--1489",
    year = "1991"
}

@article{Blanchet:1992br,
    author = "Blanchet, Luc and Damour, Thibault",
    title = "{Hereditary effects in gravitational radiation}",
    reportNumber = "IHES-P-92-42",
    doi = "10.1103/PhysRevD.46.4304",
    journal = "Phys. Rev. D",
    volume = "46",
    pages = "4304--4319",
    year = "1992"
}

@article{Thorne:1992sdb,
    author = "Thorne, Kip S.",
    title = "{Gravitational-wave bursts with memory: The Christodoulou effect}",
    doi = "10.1103/PhysRevD.45.520",
    journal = "Phys. Rev. D",
    volume = "45",
    number = "2",
    pages = "520--524",
    year = "1992"
}

@article{Mitman:2024uss,
    author = "Mitman, Keefe and others",
    title = "{A review of gravitational memory and BMS frame fixing in numerical relativity}",
    eprint = "2405.08868",
    archivePrefix = "arXiv",
    primaryClass = "gr-qc",
    doi = "10.1088/1361-6382/ad83c2",
    journal = "Class. Quant. Grav.",
    volume = "41",
    number = "22",
    pages = "223001",
    year = "2024"
}

@article{Cao_2016,
doi = {10.1088/0264-9381/33/15/155011},
url = {https://doi.org/10.1088/0264-9381/33/15/155011},
year = {2016},
month = {7},
publisher = {IOP Publishing},
volume = {33},
number = {15},
pages = {155011},
author = {Cao, Zhoujian and Han, Wen-Biao},
title = {Inspiral-merger-ringdown (2, 0) mode waveforms for aligned-spin black-hole binaries},
journal = {Classical and Quantum Gravity},
}

@article{Elhashash:2025hqi,
    author = "Elhashash, Arwa and Nichols, David A.",
    title = "{Waveform models for the gravitational-wave memory effect. II. Time-domain and frequency-domain models for nonspinning binaries}",
    eprint = "2504.18635",
    archivePrefix = "arXiv",
    primaryClass = "gr-qc",
    doi = "10.1103/wzqk-62wc",
    journal = "Phys. Rev. D",
    volume = "112",
    number = "6",
    pages = "064014",
    year = "2025"
}

@article{Elhashash:2024thm,
    author = "Elhashash, Arwa and Nichols, David A.",
    title = "{Waveform models for the gravitational-wave memory effect: Extreme mass-ratio limit and final memory offset}",
    eprint = "2407.19017",
    archivePrefix = "arXiv",
    primaryClass = "gr-qc",
    doi = "10.1103/PhysRevD.111.044052",
    journal = "Phys. Rev. D",
    volume = "111",
    number = "4",
    pages = "044052",
    year = "2025"
}

@article{Yoo:2023spi,
    author = "Yoo, Jooheon and others",
    title = "{Numerical relativity surrogate model with memory effects and post-Newtonian hybridization}",
    eprint = "2306.03148",
    archivePrefix = "arXiv",
    primaryClass = "gr-qc",
    doi = "10.1103/PhysRevD.108.064027",
    journal = "Phys. Rev. D",
    volume = "108",
    number = "6",
    pages = "064027",
    year = "2023"
}

@article{Grilli:2024lfh,
    author = "Grilli, Elisa and Placidi, Andrea and Albanesi, Simone and Grignani, Gianluca and Orselli, Marta",
    title = "{Direct current memory effects in effective-one-body waveform models}",
    eprint = "2410.05386",
    archivePrefix = "arXiv",
    primaryClass = "gr-qc",
    doi = "10.1103/PhysRevD.111.044045",
    journal = "Phys. Rev. D",
    volume = "111",
    number = "4",
    pages = "044045",
    year = "2025"
}

@article{Albanesi:2024fts,
    author = "Albanesi, Simone",
    title = "{Real modes and null memory contributions in effective-one-body models}",
    eprint = "2411.04024",
    archivePrefix = "arXiv",
    primaryClass = "gr-qc",
    doi = "10.1103/PhysRevD.111.L121501",
    journal = "Phys. Rev. D",
    volume = "111",
    number = "12",
    pages = "L121501",
    year = "2025"
}

@article{Estelles:2020twz,
    author = "Estellés, Héctor and Husa, Sascha and Colleoni, Marta and Keitel, David and Mateu-Lucena, Maite and García-Quirós, Cecilio and Ramos-Buades, Antoni and Borchers, Angela",
    title = "{Time-domain phenomenological model of gravitational-wave subdominant harmonics for quasicircular nonprecessing binary black hole coalescences}",
    eprint = "2012.11923",
    archivePrefix = "arXiv",
    primaryClass = "gr-qc",
    doi = "10.1103/PhysRevD.105.084039",
    journal = "Phys. Rev. D",
    volume = "105",
    number = "8",
    pages = "084039",
    year = "2022"
}

@article{Estelles:2021gvs,
    author = "Estellés, Héctor and Colleoni, Marta and García-Quirós, Cecilio and Husa, Sascha and Keitel, David and Mateu-Lucena, Maite and Planas, Maria de Lluc and Ramos-Buades, Antoni",
    title = "{New twists in compact binary waveform modeling: A fast time-domain model for precession}",
    eprint = "2105.05872",
    archivePrefix = "arXiv",
    primaryClass = "gr-qc",
    reportNumber = "LIGO-P2100136",
    doi = "10.1103/PhysRevD.105.084040",
    journal = "Phys. Rev. D",
    volume = "105",
    number = "8",
    pages = "084040",
    year = "2022"
}

@article{Garcia-Quiros:2025usi,
    author = "García-Quirós, Cecilio and Tiwari, Shubhanshu and Babak, Stanislav",
    title = "{GPU-accelerated LISA parameter estimation with full time-domain response}",
    eprint = "2501.08261",
    archivePrefix = "arXiv",
    primaryClass = "gr-qc",
    doi = "10.1103/79kn-53nt",
    journal = "Phys. Rev. D",
    volume = "112",
    number = "6",
    pages = "064017",
    year = "2025"
}

@ARTICLE{Damour:1985,
       author = {{Damour}, T. and {Deruelle}, N.},
        title = "{General relativistic celestial mechanics of binary systems. I. The post-Newtonian motion.}",
      journal = {Annales de L'Institut Henri Poincare Section (A) Physique Theorique},
         year = 1985,
        month = jan,
       volume = {43},
       number = {1},
        pages = {107-132},
       adsurl = {https://scixplorer.org/abs/1985AIHPA..43..107D}
}

@ARTICLE{Damour:1988,
       author = {{Damour}, T. and {Schafer}, G.},
        title = "{Higher-order relativistic periastron advances and binary pulsars.}",
      journal = {Nuovo Cimento B Serie},
         year = 1988,
        month = jan,
       volume = {101B},
       number = {2},
        pages = {127-176},
          doi = {10.1007/BF02828697},
       adsurl = {https://scixplorer.org/abs/1988NCimB.101..127D}
}

@ARTICLE{Schafer:1993,
       author = {{Sch{\"a}fer}, Gerhard and {Wex}, Norbert},
        title = "{Second post-Newtonian motion of compact binaries}",
      journal = {Physics Letters A},
         year = 1993,
        month = mar,
       volume = {174},
       number = {3},
        pages = {196-205},
          doi = {10.1016/0375-9601(93)90758-R},
       adsurl = {https://scixplorer.org/abs/1993PhLA..174..196S}
}

@article{Arun:2009mc,
    author = "Arun, K. G. and Blanchet, Luc and Iyer, Bala R. and Sinha, Siddhartha",
    title = "{Third post-Newtonian angular momentum flux and the secular evolution of orbital elements for inspiralling compact binaries in quasi-elliptical orbits}",
    eprint = "0908.3854",
    archivePrefix = "arXiv",
    primaryClass = "gr-qc",
    doi = "10.1103/PhysRevD.80.124018",
    journal = "Phys. Rev. D",
    volume = "80",
    pages = "124018",
    year = "2009"
}

@article{Gamboa:2024imd,
    author = "Gamboa, Aldo and Khalil, Mohammed and Buonanno, Alessandra",
    title = "{Third post-Newtonian dynamics for eccentric orbits and aligned spins in the effective-one-body waveform model seobnrv5ehm}",
    eprint = "2412.12831",
    archivePrefix = "arXiv",
    primaryClass = "gr-qc",
    doi = "10.1103/rb1c-nx5f",
    journal = "Phys. Rev. D",
    volume = "112",
    number = "4",
    pages = "044037",
    year = "2025"
}

@inproceedings{Lam:2015numba,
  author    = {Lam, Siu Kwan and Pitrou, Antoine and Seibert, Stanley},
  title     = {Numba: A LLVM-based Python JIT Compiler},
  booktitle = {Proceedings of the Second Workshop on the LLVM Compiler Infrastructure in HPC},
  series    = {LLVM '15},
  articleno = {7},
  pages     = {1--6},
  year      = {2015},
  publisher = {ACM},
  doi       = {10.1145/2833157.2833162}
}

@article{LISA:2024hlh,
    author = "Colpi, Monica and others",
    collaboration = "LISA",
    journal = "",
    title = "{LISA Definition Study Report}",
    eprint = "2402.07571",
    archivePrefix = "arXiv",
    primaryClass = "astro-ph.CO",
    month = "2",
    year = "2024"
}

@article{Hubner:2019sly,
    author = {H{\"u}bner, Moritz and Talbot, Colm and Lasky, Paul D. and Thrane, Eric},
    title = "{Measuring gravitational-wave memory in the first LIGO/Virgo gravitational-wave transient catalog}",
    eprint = "1911.12496",
    archivePrefix = "arXiv",
    primaryClass = "astro-ph.HE",
    doi = "10.1103/PhysRevD.101.023011",
    journal = "Phys. Rev. D",
    volume = "101",
    number = "2",
    pages = "023011",
    year = "2020"
}

@article{Hubner:2021amk,
    author = {H{\"u}bner, Moritz and Lasky, Paul and Thrane, Eric},
    title = "{Memory remains undetected: Updates from the second LIGO/Virgo gravitational-wave transient catalog}",
    eprint = "2105.02879",
    archivePrefix = "arXiv",
    primaryClass = "gr-qc",
    doi = "10.1103/PhysRevD.104.023004",
    journal = "Phys. Rev. D",
    volume = "104",
    number = "2",
    pages = "023004",
    year = "2021"
}

@article{LIGOScientific:2025pvj,
    author = "Abac, A. G. and others",
    collaboration = "LIGO Scientific, VIRGO, KAGRA",
    title = "{GWTC-4.0: Population Properties of Merging Compact Binaries}",
    eprint = "2508.18083",
    archivePrefix = "arXiv",
    primaryClass = "astro-ph.HE",
    reportNumber = "LIGO-P2400004",
    doi = "10.3847/2041-8213/ae771e",
    journal = "Astrophys. J. Lett.",
    volume = "1005",
    number = "2",
    pages = "L51",
    year = "2026"
}

@article{LIGOScientific:2026qni,
    author = "Abac, A. G. and others",
    collaboration = "LIGO Scientific, VIRGO, KAGRA",
    title = "{GWTC-4.0: Tests of General Relativity. I. Overview and General Tests}",
    journal = "",
    eprint = "2603.19019",
    archivePrefix = "arXiv",
    primaryClass = "gr-qc",
    reportNumber = "LIGO-P2500065",
    month = "3",
    year = "2026"
}

@article{LIGOScientific:2026fcf,
    author = "Abac, A. G. and others",
    collaboration = "LIGO Scientific, VIRGO, KAGRA",
    title = "{GWTC-4.0: Tests of General Relativity. II. Parameterized Tests}",
    journal = "",
    eprint = "2603.19020",
    archivePrefix = "arXiv",
    primaryClass = "gr-qc",
    reportNumber = "LIGO-P2500066",
    month = "3",
    year = "2026"
}

@article{LIGOScientific:2026wpt,
    author = "Abac, A. G. and others",
    collaboration = "LIGO Scientific, VIRGO, KAGRA",
    title = "{GWTC-4.0: Tests of General Relativity. III. Tests of the Remnants}",
    journal = "",
    eprint = "2603.19021",
    archivePrefix = "arXiv",
    primaryClass = "gr-qc",
    reportNumber = "LIGO-P2500067",
    month = "3",
    year = "2026"
}

@article{Samsing:2017xmd,
    author = "Samsing, Johan",
    title = "{Eccentric Black Hole Mergers Forming in Globular Clusters}",
    eprint = "1711.07452",
    archivePrefix = "arXiv",
    primaryClass = "astro-ph.HE",
    doi = "10.1103/PhysRevD.97.103014",
    journal = "Phys. Rev. D",
    volume = "97",
    number = "10",
    pages = "103014",
    year = "2018"
}

@article{Rodriguez:2017pec,
    author = "Rodriguez, Carl L. and Amaro-Seoane, Pau and Chatterjee, Sourav and Rasio, Frederic A.",
    title = "{Post-Newtonian Dynamics in Dense Star Clusters: Highly-Eccentric, Highly-Spinning, and Repeated Binary Black Hole Mergers}",
    eprint = "1712.04937",
    archivePrefix = "arXiv",
    primaryClass = "astro-ph.HE",
    doi = "10.1103/PhysRevLett.120.151101",
    journal = "Phys. Rev. Lett.",
    volume = "120",
    number = "15",
    pages = "151101",
    year = "2018"
}

@article{Samsing:2020tda,
    author = "Samsing, J. and Bartos, I. and D'Orazio, D. J. and Haiman, Z. and Kocsis, B. and Leigh, N. W. C. and Liu, B. and Pessah, M. E. and Tagawa, H.",
    title = "{AGN as potential factories for eccentric black hole mergers}",
    eprint = "2010.09765",
    archivePrefix = "arXiv",
    primaryClass = "astro-ph.HE",
    doi = "10.1038/s41586-021-04333-1",
    journal = "Nature",
    volume = "603",
    number = "7900",
    pages = "237--240",
    year = "2022"
}

@article{Antonini:2017ash,
    author = "Antonini, Fabio and Toonen, Silvia and Hamers, Adrian S.",
    title = "{Binary black hole mergers from field triples: properties, rates and the impact of stellar evolution}",
    eprint = "1703.06614",
    archivePrefix = "arXiv",
    primaryClass = "astro-ph.GA",
    doi = "10.3847/1538-4357/aa6f5e",
    journal = "Astrophys. J.",
    volume = "841",
    number = "2",
    pages = "77",
    year = "2017"
}

@article{Zevin:2021rtf,
    author = "Zevin, Michael and Romero-Shaw, Isobel M. and Kremer, Kyle and Thrane, Eric and Lasky, Paul D.",
    title = "{Implications of Eccentric Observations on Binary Black Hole Formation Channels}",
    eprint = "2106.09042",
    archivePrefix = "arXiv",
    primaryClass = "astro-ph.HE",
    doi = "10.3847/2041-8213/ac32dc",
    journal = "Astrophys. J. Lett.",
    volume = "921",
    number = "2",
    pages = "L43",
    year = "2021"
}

@article{Favata:2013rwa,
    author = "Favata, Marc",
    title = "{Systematic parameter errors in inspiraling neutron star binaries}",
    eprint = "1310.8288",
    archivePrefix = "arXiv",
    primaryClass = "gr-qc",
    reportNumber = "LIGO-P1300191",
    doi = "10.1103/PhysRevLett.112.101101",
    journal = "Phys. Rev. Lett.",
    volume = "112",
    pages = "101101",
    year = "2014"
}

@article{Ramos-Buades:2019uvh,
    author = "Ramos-Buades, Antoni and Husa, Sascha and Pratten, Geraint and Estellés, Héctor and García-Quirós, Cecilio and Mateu-Lucena, Maite and Colleoni, Marta and Jaume, Rafel",
    title = "{First survey of spinning eccentric black hole mergers: Numerical relativity simulations, hybrid waveforms, and parameter estimation}",
    eprint = "1909.11011",
    archivePrefix = "arXiv",
    primaryClass = "gr-qc",
    doi = "10.1103/PhysRevD.101.083015",
    journal = "Phys. Rev. D",
    volume = "101",
    number = "8",
    pages = "083015",
    year = "2020"
}

@article{OShea:2021faf,
    author = "O'Shea, Eamonn and Kumar, Prayush",
    title = "{Correlations in gravitational-wave reconstructions from eccentric binaries: A case study with GW151226 and GW170608}",
    eprint = "2107.07981",
    archivePrefix = "arXiv",
    primaryClass = "astro-ph.HE",
    doi = "10.1103/PhysRevD.108.104018",
    journal = "Phys. Rev. D",
    volume = "108",
    number = "10",
    pages = "104018",
    year = "2023"
}

@article{Divyajyoti:2023rht,
    author = "Divyajyoti and Kumar, Sumit and Tibrewal, Snehal and Romero-Shaw, Isobel M. and Mishra, Chandra Kant",
    title = "{Blind spots and biases: The dangers of ignoring eccentricity in gravitational-wave signals from binary black holes}",
    eprint = "2309.16638",
    archivePrefix = "arXiv",
    primaryClass = "gr-qc",
    doi = "10.1103/PhysRevD.109.043037",
    journal = "Phys. Rev. D",
    volume = "109",
    number = "4",
    pages = "043037",
    year = "2024"
}

@article{Saini:2022igm,
    author = "Saini, Pankaj and Favata, Marc and Arun, K. G.",
    title = "{Systematic bias on parametrized tests of general relativity due to neglect of orbital eccentricity}",
    eprint = "2203.04634",
    archivePrefix = "arXiv",
    primaryClass = "gr-qc",
    reportNumber = "LIGO Preprint No. P2200073",
    doi = "10.1103/PhysRevD.106.084031",
    journal = "Phys. Rev. D",
    volume = "106",
    number = "8",
    pages = "084031",
    year = "2022"
}

@article{Bhat:2022amc,
    author = "Bhat, Sajad A. and Saini, Pankaj and Favata, Marc and Arun, K. G.",
    title = "{Systematic bias on the inspiral-merger-ringdown consistency test due to neglect of orbital eccentricity}",
    eprint = "2207.13761",
    archivePrefix = "arXiv",
    primaryClass = "gr-qc",
    reportNumber = "LIGO Preprint No. P2200216",
    doi = "10.1103/PhysRevD.107.024009",
    journal = "Phys. Rev. D",
    volume = "107",
    number = "2",
    pages = "024009",
    year = "2023"
}

@article{Narayan:2023vhm,
    author = "Narayan, Purnima and Johnson-McDaniel, Nathan K. and Gupta, Anuradha",
    title = "{Effect of ignoring eccentricity in testing general relativity with gravitational waves}",
    eprint = "2306.04068",
    archivePrefix = "arXiv",
    primaryClass = "gr-qc",
    doi = "10.1103/PhysRevD.108.064003",
    journal = "Phys. Rev. D",
    volume = "108",
    number = "6",
    pages = "064003",
    year = "2023"
}

@article{Romero-Shaw:2021ual,
    author = "Romero-Shaw, Isobel M. and Lasky, Paul D. and Thrane, Eric",
    title = "{Signs of Eccentricity in Two Gravitational-wave Signals May Indicate a Subpopulation of Dynamically Assembled Binary Black Holes}",
    eprint = "2108.01284",
    archivePrefix = "arXiv",
    primaryClass = "astro-ph.HE",
    doi = "10.3847/2041-8213/ac3138",
    journal = "Astrophys. J. Lett.",
    volume = "921",
    number = "2",
    pages = "L31",
    year = "2021"
}

@misc{lalsuite,
    author         = "{LIGO Scientific Collaboration}
                      and {Virgo Collaboration}
                      and {KAGRA Collaboration}",
    title          = "{LVK} {A}lgorithm {L}ibrary - {LALS}uite",
    howpublished   = "Free software (GPL)",
    doi            = "10.7935/GT1W-FZ16",
    year           = "2018"
}

@unpublished{IMRPhenomTEPHM,
  author = {J. Valencia and others},
  note = {In preparation},
  title = {},
  year = {2026}
}

@article{Favata:2008yd,
    author = "Favata, Marc",
    title = "{Post-Newtonian corrections to the gravitational-wave memory for quasi-circular, inspiralling compact binaries}",
    eprint = "0812.0069",
    archivePrefix = "arXiv",
    primaryClass = "gr-qc",
    doi = "10.1103/PhysRevD.80.024002",
    journal = "Phys. Rev. D",
    volume = "80",
    pages = "024002",
    year = "2009"
}

@article{Boetzel:2019nfw,
    author = "Boetzel, Yannick and Mishra, Chandra Kant and Faye, Guillaume and Gopakumar, Achamveedu and Iyer, Bala R.",
    title = "{Gravitational-wave amplitudes for compact binaries in eccentric orbits at the third post-Newtonian order: Tail contributions and postadiabatic corrections}",
    eprint = "1904.11814",
    archivePrefix = "arXiv",
    primaryClass = "gr-qc",
    doi = "10.1103/PhysRevD.100.044018",
    journal = "Phys. Rev. D",
    volume = "100",
    number = "4",
    pages = "044018",
    year = "2019"
}

@article{Garcia-Quiros:2020qpx,
    author = "García-Quirós, Cecilio and Colleoni, Marta and Husa, Sascha and Estellés, Héctor and Pratten, Geraint and Ramos-Buades, Antoni and Mateu-Lucena, Maite and Jaume, Rafel",
    title = "{Multimode frequency-domain model for the gravitational wave signal from nonprecessing black-hole binaries}",
    eprint = "2001.10914",
    archivePrefix = "arXiv",
    primaryClass = "gr-qc",
    doi = "10.1103/PhysRevD.102.064002",
    journal = "Phys. Rev. D",
    volume = "102",
    number = "6",
    pages = "064002",
    year = "2020"
}

@article{Maurya:2025shc,
 author = {Maurya, Akash and Kumar, Prayush and Field, Scott E. and Mishra, Chandra Kant and Nee, Peter James and Paul, Kaushik and Pfeiffer, Harald P. and Ravichandran, Adhrit and Varma, Vijay},
 title = {{Chase Orbits, not Time: A Scalable Paradigm for Long-Duration Eccentric Gravitational-Wave Surrogates}},
 eprint = {2510.00116},
 archiveprefix = {arXiv},
 primaryclass = {gr-qc},
 reportnumber = {LIGO-P2500585},
 doi = {10.1103/1thz-h7zt},
 journal = {Phys. Rev. Lett.},
 volume = {137},
 number = {4},
 pages = {041401},
 year = {2026},
}

@article{Maurya:2026wly,
 author = {Maurya, Akash and Mishra, Anuj and Paul, Kaushik and Kumar, Prayush and Mukherjee, Samanwaya and Mishra, Chandra Kant},
 title = {{Uncovering Orbital Eccentricity in GWTC-3 with IMRESIGMAHM: New Evidence from GW191204{\_}171526}},
 eprint = {2612.06852},
 archiveprefix = {arXiv},
 primaryclass = {gr-qc},
 reportnumber = {LIGO-P2600649},
 month = {12},
 year = {2026},
 journal = {},
}
